\documentclass[10pt]{article}
\input{glyphtounicode}
\usepackage[T1]{fontenc}
\usepackage[utf8]{inputenc}
\usepackage[a4paper,textwidth=132mm,hmarginratio=1:1,top=26mm,bottom=30mm,footskip=14mm]{geometry}

\usepackage[lining]{PlayfairDisplay}
\usepackage[semibold,lining,proportional]{sourceserifpro}
\usepackage[semibold,lining,proportional]{sourcesanspro}
\usepackage[scale=0.86]{sourcecodepro}

\makeatletter
\renewcommand{\normalsize}{\@setfontsize\normalsize{10.4}{12}\abovedisplayskip 9\p@ plus2\p@ minus4\p@\abovedisplayshortskip \z@ plus2\p@\belowdisplayshortskip 5\p@ plus2\p@ minus2\p@\belowdisplayskip \abovedisplayskip}
\makeatother
\AtBeginDocument{\normalsize}
\usepackage{amsmath,amssymb}
\usepackage{newtxmath}
\usepackage[activate={true,nocompatibility},final,tracking=false,factor=1100,stretch=12,shrink=12]{microtype}

\usepackage{xcolor}
\definecolor{ink}{HTML}{13235A}
\definecolor{cobalt}{HTML}{2548BC}
\definecolor{coral}{HTML}{D9553A}
\definecolor{turq}{HTML}{159A8C}
\definecolor{muted}{HTML}{5C6585}
\definecolor{hair}{HTML}{D5D8E3}
\definecolor{paper}{HTML}{F4F1EA}
\definecolor{wash}{HTML}{EEF1FB}

\usepackage{graphicx}
\usepackage{booktabs,array,colortbl,tabularx}
\usepackage{alltt}
\usepackage{enumitem}
\usepackage{etoolbox}
\usepackage{titlesec}
\usepackage{fancyhdr}
\usepackage[hang,flushmargin,bottom]{footmisc}
\usepackage[labelfont={bf,color=cobalt},textfont={color=ink},font={footnotesize,sf},labelsep=quad,justification=raggedright,singlelinecheck=false,skip=6pt]{caption}
\usepackage[most]{tcolorbox}
\usepackage{xurl}
\usepackage[round,sort,authoryear]{natbib}
\usepackage{hyperref}
\hypersetup{colorlinks=true,linkcolor=cobalt,citecolor=cobalt,urlcolor=cobalt,pdfborder={0 0 0},
  pdfdisplaydoctitle=true,bookmarksnumbered=true}

\setlist{leftmargin=1.25em,itemsep=0.28em,topsep=0.3em,parsep=0pt,partopsep=0pt}
\setlist[itemize]{label={\color{cobalt}\textbullet}}
\setlist[enumerate]{label={\color{cobalt}\sffamily\bfseries\arabic*.}}
\titleformat{\section}{\sffamily\fontsize{15.5}{19}\selectfont\bfseries\color{ink}}{\llap{\textcolor{cobalt}{\thesection}\hspace{3.2mm}}}{0pt}{\phantomsection}
\titleformat{\subsection}{\sffamily\fontsize{11}{14}\selectfont\bfseries\color{ink}}{\llap{\textcolor{muted}{\mdseries\small\thesubsection}\hspace{3.2mm}}}{0pt}{\phantomsection}
\titleformat{\paragraph}[runin]{\sffamily\normalsize\bfseries\color{ink}}{}{0pt}{}[\enspace]
\titlespacing*{\section}{0pt}{2.1em plus 0.3em minus 0.2em}{0.55em}
\titlespacing*{\subsection}{0pt}{1.25em plus 0.2em minus 0.1em}{0.28em}
\titlespacing*{\paragraph}{0pt}{0.75em}{0pt}

\newcommand{\standfirst}[1]{{\par\nobreak\sffamily\fontsize{11}{14.6}\selectfont\interlinepenalty=10000\leavevmode\color{ink}#1\par\vspace{0.5em}}}

\fancypagestyle{plain}{\fancyhf{}\fancyfoot[R]{\sffamily\scriptsize\color{muted}\thepage}}

\newlength{\figwidth}
\newcommand{\widefig}[2][\figwidth]{\makebox[\textwidth][c]{\includegraphics[width=#1]{figures/#2}}}
\newcommand{\us}{\rowcolor{wash}}

\arrayrulecolor{hair}
\newcolumntype{R}{>{\raggedleft\arraybackslash}p}
\newcolumntype{L}{>{\raggedright\arraybackslash}X}
\newcommand{\tabfont}{\sffamily\footnotesize\color{ink}}
\newcommand{\thd}[1]{{\color{muted}#1}}
\newcommand{\toprl}{\arrayrulecolor{ink}\toprule\arrayrulecolor{hair}}
\newcommand{\botrl}{\arrayrulecolor{ink}\bottomrule\arrayrulecolor{hair}}

\newtcolorbox{lesson}{enhanced,frame hidden,boxrule=0pt,sharp corners,colback=paper,left=9pt,right=9pt,top=6pt,bottom=7pt,
  borderline west={1.6pt}{0pt}{cobalt},before skip=0.9em,after skip=0.9em,fontupper=\sffamily\small\color{ink},parbox=false,before upper={\setlength{\parskip}{0.4em}}}

\newtcolorbox{terms}{enhanced,frame hidden,boxrule=0pt,sharp corners,colback=wash,left=9pt,right=9pt,top=7pt,bottom=7pt,before skip=1em,after skip=1em,fontupper=\sffamily\footnotesize\color{ink}}

\newtcolorbox{codeblock}{enhanced,frame hidden,boxrule=0pt,sharp corners,colback=paper,left=8pt,right=8pt,top=5pt,bottom=5pt,before skip=0.6em,after skip=0.8em,fontupper=\ttfamily\footnotesize\color{ink}}
\newcommand{\code}[1]{{\ttfamily\small #1}}
\newcommand{\longcode}[1]{{\ttfamily\small\nolinkurl{#1}}}

\providecommand{\doi}{}
\renewcommand*{\doi}{\begingroup\catcode`\_=12\relax\doiaux}
\newcommand*{\doiaux}[1]{doi:\,\href{https://doi.org/#1}{\nolinkurl{#1}}\endgroup}

\newcommand{\statnum}[1]{{\sffamily\fontsize{15.5}{18}\selectfont\color{ink}#1}}
\newcommand{\statlab}[1]{{\sffamily\scriptsize\color{muted}#1}}

\hypersetup{
  pdftitle={Spero-1: An open-weight English text-to-speech system with zero-MOS post-training, defect-gated synthesis, and lossless Triton serving},
  pdfauthor={Sezgin Saygili, Emre Kaplaner, Oncel Ozgul, Fikri San Koktas},
  pdfsubject={Text-to-speech},
  pdfkeywords={text-to-speech, English, reinforcement learning, DPO, GRPO, WiSE-FT, Triton, CUDA graphs, streaming TTS, synthetic speech detection, text normalization},
  pdflang={en}
}

\begin{document}
% First-page masthead: title, subtitle, authors, headline stat ribbon, and open-release links.
\thispagestyle{plain}
\begingroup
\setlength{\parskip}{0pt}
{\sffamily\scriptsize\color{muted}\textls[70]{\MakeUppercase{Technical report}}\hfill\textls[40]{December 2026}\par}
\vspace{3.5mm}
{\playfairLF\fontsize{32}{35}\selectfont\color{ink}Spero-\textit{\color{cobalt}1}\par}
\vspace{1.8mm}
{\sffamily\fontsize{12.5}{15.8}\selectfont\color{ink}An open-weight English text-to-speech system: zero-MOS\\ post-training, defect-gated synthesis, and lossless Triton serving\par}
\vspace{3.0mm}
{\sffamily\small\bfseries\color{ink}Sezgin Saygili\hspace{1.05em}Emre Kaplaner\hspace{1.05em}Oncel Ozgul\hspace{1.05em}Fikri San Koktas\par}
\vspace{0.7mm}
{\sffamily\footnotesize\color{muted}PatientDesk AI\hspace{1em}\href{mailto:sezgin@patientdesk.ai}{\color{muted}sezgin@patientdesk.ai}\hspace{1em}\href{https://spero.audio}{\color{muted}spero.audio}\par}
\vspace{2.4mm}
{\color{hair}\rule{\textwidth}{0.4pt}\par}
\vspace{1.6mm}
\noindent\begin{tabular*}{\textwidth}{@{}l@{\extracolsep{\fill}}l@{\extracolsep{\fill}}l@{\extracolsep{\fill}}l@{\extracolsep{\fill}}l@{}}
\statnum{1.7B+38.5M}&\statnum{1,437}&\statnum{24\,kHz}&\statnum{152\,ms}&\statnum{Apache-2.0}\\[0.5mm]
\statlab{base + LoRA/voice}&\statlab{\#1 Realism Elo (Dec 4)}&\statlab{12.5\,Hz, 16-cb}&\statlab{TTFA, Blackwell}&\statlab{weights \& stack}
\end{tabular*}\par
\vspace{1.4mm}
{\color{hair}\rule{\textwidth}{0.4pt}\par}
\vspace{1.3mm}
{\sffamily\scriptsize\color{muted}\href{https://huggingface.co/cloud0day3/spero-1}{Weights (Hugging Face)}\hspace{1.15em}\href{https://github.com/0daycloud/spero-1}{Code (GitHub)}\hspace{1.15em}\href{https://huggingface.co/cloud0day3/tts-contamination-detector}{Contamination detector}\hspace{1.15em}\href{https://huggingface.co/datasets/cloud0day3/emilia-yodas-tts-contamination}{Emilia audit dataset}\hspace{1.15em}\href{https://spero.audio}{API and playground}\par}
\vspace{2.4mm}
\endgroup

% Front page: abstract (kept under arXiv's 1,920-character cap) and Figure 1 hero.

\begin{tcolorbox}[enhanced,frame hidden,boxrule=0pt,sharp corners,colback=paper,
  left=10pt,right=10pt,top=6pt,bottom=6pt,before skip=0.1em,after skip=0.6em,
  fontupper=\sffamily\footnotesize\linespread{1.09}\selectfont\color{ink},parbox=false,
  before upper={\setlength{\parskip}{0.32em}}]
{\scriptsize\bfseries\color{cobalt}\textls[60]{ABSTRACT}}\par\vspace{0.15em}
Spero-1 is an open-weight English text-to-speech system released under Apache-2.0 with its full serving stack. It pairs \longcode{Qwen3-TTS-12Hz-1.7B-Base} with 38.5M-parameter rank-32 LoRA adapters and 2,048-d speaker tags for two US English voices, \code{spero-f1} and \code{spero-m1}, synthesizing 24\,kHz speech at 12.5\,Hz across 16 codebooks.

Before training, a pre-registered validation showed that a five-judge reference-free MOS panel went 1 of 13 against human Elo on same-voice commercial upgrades and tracked voice identity rather than acoustic quality. We therefore trained and selected Spero-1 without any learned MOS predictor. Starting from a zero-training WiSE-FT anchor ($\alpha = 0.50$) that breaks the supervised fade-versus-identity Pareto wall, we post-trained \code{spero-f1} with anchored DPO (5 steps) and \code{spero-m1} with online Dr.\ GRPO (60 steps) in 6.65 H100-hours using strictly physical and dual-ASR rewards. On 112 held-out prompts (single pass, before best-of-6), hard defects drop 35.3\% and 46.7\%, Whisper WER drops 32.5\% and 36.4\%, long-passage fade drops 38.8\% and 23.8\%, and yes/no question rise reaches $+2.23$ and $+4.37$ semitones.

At inference time, a lossless BF16 Triton engine collapses 640 CUDA graphs to 2, running 6-stream heterogeneous sampling with an in-batch text normalizer, batched parallel defect gating, zero-MOS physical prosody reranking, and Theil-Sen gain riding at 2.85--3.74$\times$ real time on RTX PRO 6000 Blackwell and 152\,ms streaming TTFA (91.7$\times$ RT at 104\,ms p50 across 36 MPS workers on 6$\times$H200). On Design Arena Audio Realism (December 4, 2026), \code{Spero v1} ranks \#1 among TTS models at 1,437 Elo (32 below human speech; snapshot caveats in Section~\ref{sec:eval}). We also report negative results on continued pretraining, four direction routes, and a detector flagging 20.05\% of Emilia-YODAS English (25/25 blind precision).
\end{tcolorbox}

\vspace{0.1em}
\noindent\begin{minipage}{\textwidth}
\widefig[138mm]{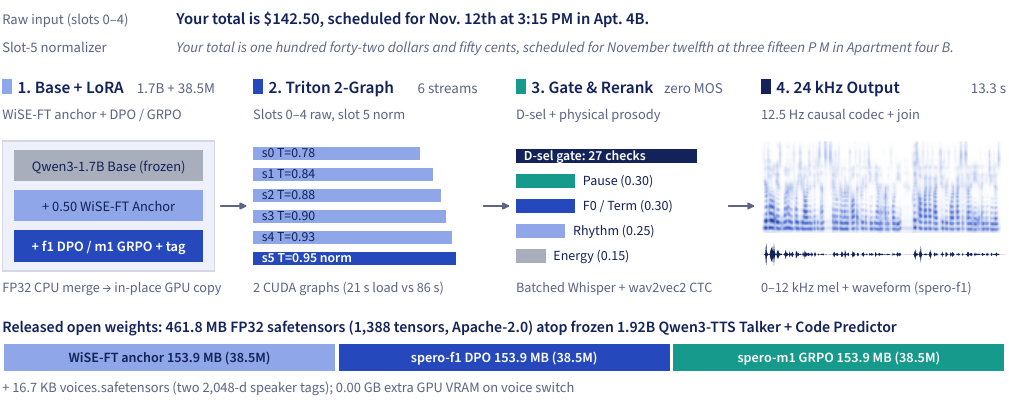}
\captionof{figure}{\textbf{Spero-1 turns raw English text into 24\,kHz speech via two-graph BF16 Triton decode, six-stream defect-gated synthesis, and zero-MOS prosody selection.} Shown with the measured 24\,kHz spectrogram of \code{07-numbers-dates-f1.wav} (Slot-5 normalized) and the 461.8\,MB FP32 weight budget (0.00\,GB extra switching VRAM).}
\label{fig:hero}
\end{minipage}
\clearpage

% Section 1: Introduction, scope, contributions, lifecycle roadmap, and terms box.

\section{Introduction}
\label{sec:intro}

\standfirst{Open-weight English text-to-speech lags proprietary APIs by more than 200 Elo on blind human preference boards, and the gap comes as much from evaluation, data, post-training, and serving engineering as from backbone architecture.}

On October 9, 2026, the highest-scoring commercially usable open-weight model on the Artificial Analysis English Text-to-Speech Arena sat at 1,065 overall Elo (\code{Kokoro-82M} and \code{Magpie-Multilingual}), while the top proprietary API reached 1,329 Elo and had climbed roughly 25 Elo per month over the preceding two months \citep{artificialanalysis2026tts}. That 264-point deficit translates into an 82\% pairwise win rate for closed systems on blind human listening. Users building voice agents, customer support lines, or long-form narration in English have therefore faced a binary choice: pay commercial API rates without weight control, or ship open weights that drop words on long paragraphs, fade in volume over thirty seconds, drift into another speaker's timbre, or stall behind eager Python decode loops.

This technical report documents \textbf{Spero-1}, an Apache-2.0 English text-to-speech system built at PatientDesk AI over ten weeks from late September through early December 2026. Spero-1 releases both the post-trained weights (three 153.9\,MB FP32 rank-32 LoRA adapters and 16.7\,KB of 2,048-dimensional speaker tags on top of \code{Qwen/Qwen3-TTS-12Hz-1.7B-Base}, \citealp{hu2026qwen3tts}) and the complete production inference stack (\code{spero\_tts}) for two US English voices, \code{spero-f1} and \code{spero-m1}. On Intelligence's Design Arena Audio Realism leaderboard (snapshot dated December 4, 2026; \citealp{designarena2026audiorealism}), our live \code{Spero v1} stack ranks first among text-to-speech models at 1,437 Elo, 32 points behind recorded human speech (1,469 Elo) and 10 points ahead of the second-place TTS system (1,427 Elo). We place three explicit caveats right beside that headline: Design Arena's published chart reports point ratings without vote counts or confidence intervals, the board remains live, and its API renders ran primarily between November 11 and November 20, 2026, prior to our November 30 reinforcement-learning rollout. Section~\ref{sec:eval} separates what that live leaderboard covers from what our held-out 112-prompt and 24-prompt post-RL benchmarks establish.

Spero-1 builds directly on lessons from our two earlier Turkish speech systems, \textbf{Alania-2} \citep{saygili2026alania2} and \textbf{Antalia-2 Mini} \citep{antalia2026mini}, while reversing several assumptions that did not survive the move to frontier English. From Antalia-2 Mini we carried over the discipline of measuring concrete acoustic failure modes instead of trusting proxy scores, the whistle detector, the deterministic rule-based text normalizer design, and the habit of publishing dead ends alongside shipped fixes. Three assumptions had to be rebuilt from scratch. First, English cannot rely on a small non-autoregressive phoneme model if the target is conversational parity with human voices on long, unscripted text; autoregressive 12.5\,Hz multi-codebook generation brings far richer prosody at the cost of stochastic failure modes (word drops, speaker strays, energy fade, and CUDA dispatch bottlenecks). Second, English open corpora at web scale are heavily contaminated with synthetic speech, which forced us to build and release a standalone synthetic-speech detector. Third, reference-free neural MOS predictors proved actively misleading on modern English TTS, pushing us to strip every learned MOS model out of evaluation, reinforcement learning, and inference reranking.

\begin{figure}[t]
\widefig{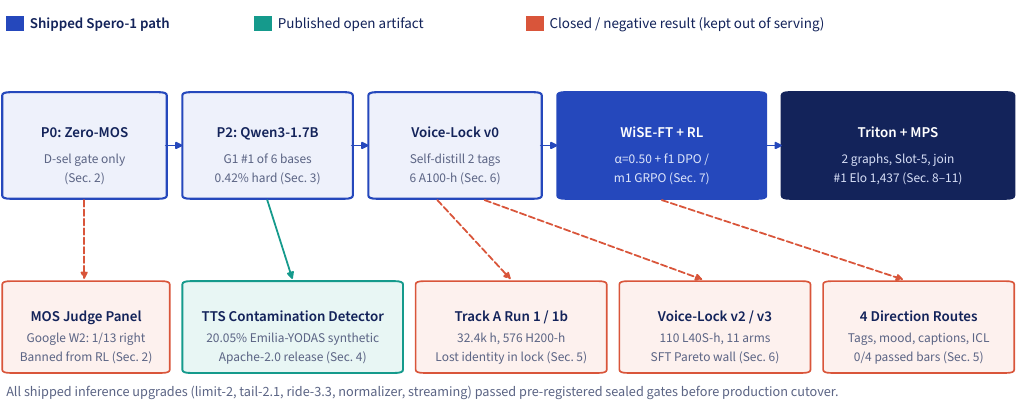}
\caption{\textbf{The Spero-1 engineering lifecycle: shipped spine versus closed dead ends.} Every stage on the cobalt main spine passed a pre-registered gate before entering the Apache-2.0 release. Four coral branches—continued pretraining at 32.4k hours, four prosody-direction routes, supervised voice-lock SFT past its fade wall, and auxiliary Phase 3 adapters—failed their gates and were left out of the shipped weights, though their diagnostics shaped the final design.}
\label{fig:roadmap}
\end{figure}

Figure~\ref{fig:roadmap} traces the complete project graph from initial measurement to release. Every architectural choice in Spero-1 emerged from an empirical gate, and almost half of our compute went to experiments we rejected before shipping. Rather than presenting a cleaned-up linear story, this report documents the full engineering record in fourteen sections and three appendices:

\begin{enumerate}
\item \textbf{Measurement before training (Section~\ref{sec:ruler}).} A structural decomposition of the Artificial Analysis TTS Arena (95 US Provider vs.\ 42 US Controlled systems) shows an average $+59.9$-Elo own-voice premium and a $+105.8$-Elo Provider-minus-Controlled offset. A pre-registered validation of a five-judge reference-free MOS panel (\code{UTMOSv2}, \code{SCOREQ}, \code{Audiobox PQ/CE}, \code{DeEAR}) scores 1 of 13 against human Elo on same-voice commercial upgrades and 6 of 8 ($p = 0.250$) on open cloning, motivating our strict zero-MOS policy.
\item \textbf{Base-model selection across two waves (Section~\ref{sec:bakeoff}).} A 35,100-clip Phase 2 bake-off across five permissive backbones (176.3 A100-hours) plus a November 2026 zero-MOS gate over six newer challengers selects \code{Qwen3-TTS-12Hz-1.7B-Base} as the sole backbone that holds both short- and long-passage defect rates below bar while maintaining speaker identity. A fade-provenance diagnostic localizes long-chunk volume decay to the interaction of voice conditioning with fine-tuned LoRA weights.
\item \textbf{Permissive data curation and the Emilia-YODAS synthetic audit (Section~\ref{sec:data}).} We catalog 32,376 tokenized hours across eight permissive corpora (strict FP32 tokenization, LibriVox deduplication, People's Speech edge-cut snapping) and introduce \code{synthdetect-v1}, an Apache-2.0 HuBERT-Large linear probe (0.971--0.999 leak-free OOF AUC across 10 systems, 0\% FPR on People's Speech and MLS) that flags 20.05\% of Emilia-YODAS English (4,251.2 hours across 62,538 videos) with 25/25 (100\%) blind listening precision.
\item \textbf{Pretraining bugs and four closed direction routes (Section~\ref{sec:pretraining}).} We document an upstream \code{Qwen3-TTS} SFT layout bug (skipped text projection and double-shifted labels), a FlashAttention-2 backward $2^{31}$ integer offset overflow triggered above 8,192 code-predictor sequences on H200 GPUs, three data-worker scaling failures across 5,315 shards, and why 576 H200-hours of continued pretraining plus four prosody-direction routes failed their promotion gates.
\item \textbf{Voice-lock SFT and its Pareto wall (Section~\ref{sec:model}).} Self-distilled rank-32 LoRA voice locking (\code{v0}, 6 A100-hours) lifts test speaker cosine from 0.674 to 0.847 (\code{spero-f1}) and 0.533 to 0.681 (\code{spero-m1}), but eleven subsequent SFT arms across 110.1 L40S-hours reveal a hard supervised Pareto wall: every $+0.03$ gain in speaker similarity costs roughly $+3$\,dB of long-passage fade.
\item \textbf{Zero-MOS reinforcement learning over a WiSE-FT anchor (Section~\ref{sec:posttraining}).} Scaling \code{v0} LoRA weights by $\alpha = 0.50$ \citep{wortsman2022wiseft} breaks the fade wall at zero training cost and doubles as a zero-VRAM KL reference. Stacked post-training against purely forensic and physical prosody rewards—5-step anchored DPO for \code{spero-f1} and 60-step online Dr.\ GRPO \citep{liu2025drgrpo} with winner replay for \code{spero-m1}, totaling 6.65 H100-hours—cuts raw single-pass hard defects by 35.3\% and 46.7\%, cuts Whisper WER by 32.5\% and 36.4\%, cuts severe $\ge 16$\,dB seam steps by 62.5\% and 53.8\%, and lifts yes/no question rise to $+2.23$ and $+4.37$ semitones across 112 held-out prompts.
\item \textbf{Deterministic English normalization and Slot-5 integration (Section~\ref{sec:normalizer}).} A 39-pass write-once normalizer runs at 0.35\,ms median (24$\times$ faster than NeMo) and cuts semiotic wrong-unrecoverable error from NeMo's 19.3\% to 3.4\% on a sealed 2,135-item benchmark. Because a 19,648-render audio gate proved default-on normalization harms ordinary prose, we route normalized text exclusively into Slot 5 of our 6-stream batch at zero extra forward-pass latency.
\item \textbf{Defect-gated inference, physical prosody reranking, and join DSP (Section~\ref{sec:inference}).} Whole-passage DP chunking (750-character spoken budget), heterogeneous content-salted 6-stream sampling, a 27-check batched \code{D-sel} gate with an ECAPA identity guard (0/2,012 false positives), a closed-form physical prosody reranker, and a three-stage sealed join chain (true-peak limiter, followed tail, Theil-Sen gain rider) push 24-prompt production hard defects to 0/24 while cutting sealed median chunk fade from 12.1 to 4.1\,dB (\code{f1}) and 8.4 to 3.0\,dB (\code{m1}).
\item \textbf{Lossless BF16 Triton serving, streaming, and MPS concurrency (Section~\ref{sec:systems}).} Nine custom Triton kernels collapse 640 CUDA graphs into 2 ($B{=}6$ and $B{=}1$), cutting cold load from 86\,s to 21\,s, saving 2.65\,GiB VRAM, and reaching 2.85--3.74$\times$ real time on full 6-take synthesis and 152\,ms causal streaming TTFA on Blackwell (91.7$\times$ real time at 104.3\,ms p50 TTFA across 36 CUDA MPS workers on 6$\times$H200). We also document exact same-GPU bit-parity versus 0/600 cross-GPU determinism and explain why 1-take fallback ran slower than 6-take on 640-graph A100 servers.
\end{enumerate}

The terms panel below collects the domain metrics, model components, and pipeline stages used throughout the rest of the paper so readers outside speech synthesis can follow every table without cross-referencing external specifications.

\begin{terms}
{\bfseries\color{cobalt}Key terms used in this report}\vspace{0.35em}

\noindent\begin{tabularx}{\linewidth}{@{}p{33mm}L@{}}
\textbf{RVQ / 12.5\,Hz frame} & Residual vector quantization. Qwen3-TTS encodes 24\,kHz audio into 16 discrete codebooks per 80\,ms frame (1,920 samples/frame): codebook~0 (semantic/prosodic) predicted by the Talker, codebooks~1--15 predicted sequentially by the Code Predictor. \\
\textbf{Talker \& Code Predictor} & Dual-stage autoregressive backbone: a 28-layer 1.7B Transformer (Talker) generates codebook~0 over text+audio context; a 5-layer 1024-d Transformer (Code Predictor) fills codebooks~1--15 inside each frame. \\
\textbf{x-vector vs.\ ICL mode} & Two conditioning paths in Qwen3-TTS. \emph{x-vector} injects only a 2,048-d speaker embedding; \emph{ICL} (in-context learning) prepends a reference transcript and its 12.5\,Hz reference audio tokens. Spero-1 ships in x-vector mode using learned speaker tags and LoRA adapters. \\
\textbf{Speaker cosine (ECAPA)} & Cosine similarity between 192-d \code{ECAPA-TDNN} \citep{desplanques2020ecapa} embeddings of synthesized speech and the target voice centroid. Higher indicates closer speaker identity; values $< 0.60$ on clips $\ge 4.0$\,s flag a speaker stray. \\
\textbf{\code{D-sel} (hard / soft / clean)} & Our 27-check acoustic and dual-ASR defect gate (Appendix~\ref{app:checks}). A clip is \emph{hard} if any of 22 hard-capable checks trips (word drop, severe seam step $\ge 16$\,dB, clipping, dropouts, runaway rate), \emph{soft} if only minor flags trip, and \emph{clean} when all 27 checks pass. \\
\textbf{\code{fall\_db} / seam step} & \emph{Long-chunk fade}: drop in voiced speech RMS (dB) from the first to the last active quarter of a chunk $\ge 20$\,s. \emph{Seam step}: absolute RMS jump (dB) across an internal phrase or chunk boundary; steps $\ge 16$\,dB are hard defects. \\
\textbf{Zero-MOS / \code{S\_nat}} & Policy excluding learned neural MOS predictors from evaluation, RL rewards, and inference selection. \code{S\_nat} is a closed-form $[0,1]$ prosody score built solely from forced-alignment pause cadence, \code{pyworld} $F_0$ contour and yes/no rise, \code{nPVI} rhythm, and energy arc. \\
\textbf{WiSE-FT anchor} & Weight-Space Ensembling \citep{wortsman2022wiseft}: linear scaling of the fine-tuned LoRA update by $\alpha \in [0,1]$ (here $\alpha = 0.50$) to trade off speaker lock against base acoustic stability before RL post-training. \\
\textbf{RTF / $\times$RT / TTFA} & Real-time factor ($\text{wall time} / \text{audio duration}$; lower is faster). Throughput $\times\text{RT} = 1 / \text{RTF}$ (higher is faster). \emph{TTFA}: time from request arrival to first playable audio bytes in streaming mode. \\
\textbf{WU / R+A} & Normalizer benchmark metrics: \emph{Wrong, Unrecoverable} (percentage of sentences with a meaning-changing spoken error; lower is better) and \emph{Right + Acceptable} (percentage matching canonical or natural spoken readings; higher is better).
\end{tabularx}
\end{terms}

% Section 2: Measurement before training — AA board decomposition & Zero-MOS ruler validation.

\section{Why we dropped learned MOS predictors}
\label{sec:ruler}

\standfirst{Before training any English voice, we decomposed the public preference board and tested a five-judge reference-free MOS panel against human Elo. The panel went 1 of 13 on same-voice commercial upgrades, proving that learned MOS models measure voice identity and coarse artifacts rather than modern TTS quality.}

Every iterative TTS project needs an automatic ruler to compare checkpoints without running a human listening study after every overnight job. In our earlier Turkish work \citep{antalia2026mini}, we noticed that \code{UTMOS} favored dull, over-smoothed vocoders over crisp recordings, yet English TTS papers routinely report \code{UTMOSv2}, \code{SCOREQ}, or \code{Audiobox Aesthetics} as stand-ins for human naturalness. Before adopting any neural quality predictor as an evaluation gate or reinforcement-learning reward for Spero-1, we ran a two-part diagnostic: first a structural analysis of how human Elo actually moves on the Artificial Analysis TTS Arena \citep{artificialanalysis2026tts}, and second a pre-registered validation of a zero-weight five-judge MOS panel.

\subsection{Decomposing human preference on the Artificial Analysis board}
\label{sec:ruler-aa}

The Artificial Analysis (AA) TTS Arena collects binary forced-choice votes with no ties, requires at least 3\,s of listening per clip, and fits Bradley-Terry maximum-likelihood Elo ratings \citep{bradley1952rank} with no recency decay. Across its public vote distribution, Knowledge Sharing accounts for 57.2\% of comparisons, Customer Service for 16.4\%, Assistants for 13.4\%, and Entertainment for 12.8\%; regional traffic splits 61\% US English and 39\% UK English. Because US-only systems do not accrue UK matchups, their overall board rating sits mechanically below their US rating by $40 \pm 2$ Elo across 14 US-only systems. Between August 9 and October 9, 2026, the overall \#1 rating climbed from 1,229 to 1,329 (about 25 Elo per month) and the \#10 threshold rose from 1,172 to 1,222, while the highest commercially usable open-weight systems remained at 1,065 overall (1,101.9 US for \code{Magpie-Multilingual}, 1,086.4 US for \code{Kokoro-82M}).

To separate model quality from voice casting, we analyzed the October 10, 2026 AA snapshot covering $n = 95$ systems on the US Provider leaderboard (where each provider supplies its own curated house voices) and $n = 42$ systems on the US Controlled leaderboard (where models clone a shared set of external reference voices). Two structural effects dominate the board:

\begin{itemize}
\item \textbf{Provider-minus-Controlled scale offset.} Five verified actor-clone systems appear on both boards using identical checkpoints (\code{OpenAudio S1} $+104.2$, \code{S1 Mini} $+65.1$, \code{Higgs V3} $+89.1$, \code{Chatterbox} $+117.0$, \code{OpenVoice v2} $+153.7$). Their US Provider rating exceeds their US Controlled rating by a mean of $105.8$ Elo (SD $33.0$, range $65.1$--$153.7$; adding \code{XTTS v2} yields mean $107.8$, SD $29.9$). Because the two leaderboards are anchored to different opponent pools and voice pools, raw Elo points cannot be compared across them.
\item \textbf{The own-voice premium ($\Delta V$).} Subtracting the mean offset across $n = 29$ systems present on both US boards isolates each system's net gain from its own house voices relative to cloning external actors. As Figure~\ref{fig:ruler}a shows, $\Delta V$ averages $+59.9$ Elo with a standard deviation of $51.4$ Elo, spanning from $-88.0$ Elo (\code{Noiz TTS}, whose default voices hurt it relative to cloning) up to $+156.8$ Elo (\code{Gemini 3.8 Flash TTS}), $+143.3$ (\code{Breeze TTS 2}), $+142.2$ (\code{Gemini 3.8 Flash-Lite}), and $+113.6$ (\code{Speech 2.8 HD}). Voice selection alone can flip rankings between models from the same vendor: on AA's published US boards, \code{Eleven v3} beats \code{Eleven v3 Conversational} under Controlled voices (1,067 vs.\ 1,041 Elo) yet loses under Provider voices (1,216 vs.\ 1,247 Elo on October 10; 1,245 on October 9).
\end{itemize}

This structure explains why naive cross-system correlations on public leaderboards fool researchers into trusting weak automatic judges. A trivial mean-placer baseline that ignores audio entirely achieves leave-one-provider-out Spearman $\rho = -0.965$ on Provider Elo simply by reversing pool ordering, and binary metadata flags indicating whether a clip came from a commercial provider or a LibriTTS-R clone already reach $0.78$--$0.82$ concordance on mixed provider pairs (where a random null gives mean $0.500$, 95th percentile $0.688$, and 99th percentile $0.756$). Any judge that merely recognizes studio microphone timbre or speaker voice quality can score high cross-vendor correlation without being able to tell whether a new checkpoint of the \emph{same} voice actually got better.

\subsection{Pre-registered validation of the W-0 five-judge panel}
\label{sec:ruler-w0}

We therefore froze a zero-fitted-weight validation panel (\code{W-0}) before looking at any test ladder and required it to predict human Elo strictly \emph{within fixed voices}, eliminating the identity shortcut. The panel averages five clipped $z$-scores (clipped to $[-3, +3]$ per member, equal weights, no regression onto Elo):

\begin{enumerate}
\item \textbf{\code{UTMOSv2}} \citep{baba2024utmosv2}: \code{fusion\_stage3} fold~0 averaged over 5 inference draws (MIT license, panel SD $0.2782$).
\item \textbf{\code{SCOREQ}} \citep{ragano2024scoreq}: non-intrusive synthetic-speech head \longcode{adapt_nr_synthetic.pt} (MIT/CC-BY-4.0, panel SD $0.3557$).
\item \textbf{\code{Audiobox Aesthetics PQ}} \citep{tjandra2025audiobox}: Production Quality head from \code{audiobox-aesthetics==0.0.4} (CC-BY-4.0, panel SD $0.3531$).
\item \textbf{\code{Audiobox Aesthetics CE}} \citep{tjandra2025audiobox}: Content Enjoyment head from the same release (CC-BY-4.0, panel SD $0.2063$).
\item \textbf{\code{DeEAR}} \citep{lin2025deear}: 4-metric hinge distance from \code{DeEAR\_Base} (Apache-2.0) fused against empirical 10th--90th percentile human acoustic bands measured over 2,000 LibriTTS-R US English clips (panel SD $0.3078$).
\end{enumerate}

We tested \code{W-0} on two distinct, voice-matched ladders. On the \textbf{Google same-voice ladder (W2)}, we rendered 10,000 clips across 7 Google TTS generations using matched voice presets (including the reported \code{Aoede} chain \code{2.5 Flash < 3.1 Flash < 3.8 Flash}). Pairs entered the gating set only when their human Elo gap cleared both confidence intervals ($|\Delta\text{Elo}| > \text{CI}_a + \text{CI}_b$) and either used identical AA voices or spanned $|\Delta\text{Elo}| \ge 164$ Elo, yielding 13 gating pairs with at least 391 of 400 clean prompt groups per pair. On the \textbf{Open Clone ladder}, we rendered 9,600 clips across 6 permissive open-weight models cloning 4 identical LibriTTS-R US speakers, yielding 8 separable pairs with at least 1,436 clean prompt groups per pair.

\paragraph{Mandatory compliance and filtering disclosures.}
Two methodological notes apply to these numbers. First, the same \code{W-0} panel was also evaluated on a second commercial provider's model ladder during internal development; those results are omitted from this paper because of that provider's terms of service. The omitted ladder pointed in the same direction as the Google ladder, so withholding it does not strengthen our conclusion against learned MOS judges. Second, October's Google W2 renders passed through our acoustic defect filter \code{D-sel} before pairwise aggregation, retaining at least 391 of 400 prompts per pair (at least 97.8\% retention).

\begin{table}[t]
\centering
\caption{\textbf{Pre-registered validation of the zero-weight five-judge \code{W-0} MOS panel against Artificial Analysis human Elo.} Within fixed voices on modern commercial upgrades, the panel fails outright (1/13 concordant). On coarse open-weight cloning ladders, it meets the 6/8 sub-rule but remains statistically indistinguishable from chance ($p = 0.250$).}
\label{tab:ruler}
\tabfont
\begin{tabularx}{\textwidth}{@{}L R{14mm} R{18mm} R{16mm} R{22mm} R{16mm}@{}}
\toprl
\thd{Validation ladder / subset} & \thd{Clips} & \thd{Clean groups} & \thd{Concordant} & \thd{Pre-reg.\ bar} & \thd{Result} \\
\midrule
Google same-voice (W2, all gating) & 10,000 & $\ge 391/400$ & \textbf{1 / 13} & 11 / 13 & Fail \\
\quad Identical-AA-voice subset & --- & $\ge 391/400$ & 1 / 3 & --- & Fail \\
\quad Reported-only subset (\code{Aoede} chain) & --- & $\ge 391/400$ & 1 / 3 & --- & Fail \\
\quad Nuisance-draw sign flips (\code{nz2}, \code{nz3}) & 2,375 & --- & 0 / 13 flips & --- & Stable \\
\midrule
Open Clone (6 bases $\times$ 4 LibriTTS-R US) & 9,600 & $\ge 1{,}436$ & \textbf{6 / 8} & 6 / 8 & $p = 0.250$ \\
\quad Clean-vs.-raw Spearman $\rho$ & 9,600 & --- & 1.000 & --- & 0 flips \\
\botrl
\end{tabularx}
\end{table}

\begin{figure}[t]
\widefig{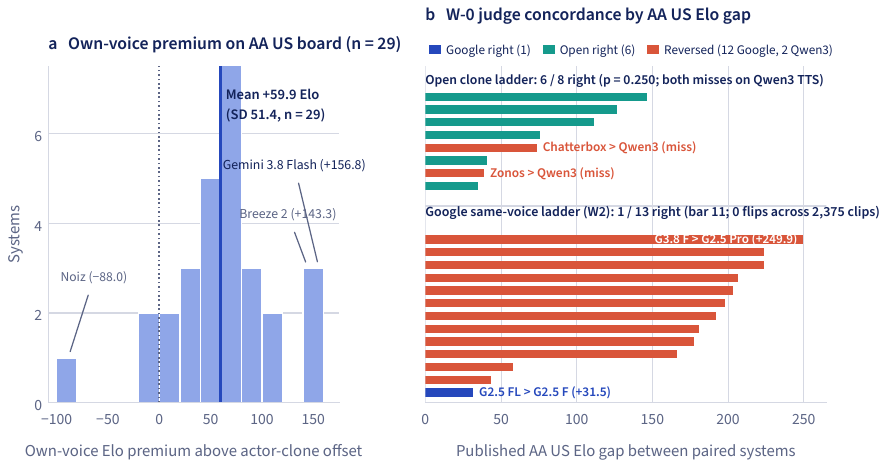}
\caption{\textbf{Why learned MOS panels cannot guide English TTS post-training.} \textbf{a.} Own-voice premium $\Delta V$ across 29 systems present on both AA US boards (mean $+59.9 \pm 51.4$\,Elo): voice choice swings human preference by up to 245 Elo, letting identity-sensitive judges mimic cross-vendor rankings without measuring synthesis quality. \textbf{b.} On fixed-voice ladders, the five-judge \code{W-0} panel scores 1/13 on Google upgrades (12/13 inverted) and 6/8 ($p = 0.250$) on open clones, where both misses penalize \code{Qwen3-TTS} below lower-ranked models.}
\label{fig:ruler}
\end{figure}

Table~\ref{tab:ruler} and Figure~\ref{fig:ruler}b show the verdict. On the Google same-voice ladder, \code{W-0} went \textbf{1 of 13 concordant} against human Elo (pre-registered pass bar: 11/13). Twelve of thirteen gating pairs pointed in the \emph{opposite} direction from human listeners (post-hoc one-sided $p = 0.032$ under random orderings, treated as descriptive). The sole concordant pair was \code{Gemini 2.5 Flash Lite > 2.5 Flash}, which cleared separability by only 0.52 Elo. Every clean monotonic upgrade along the reported \code{Aoede} chain (\code{2.5 Flash} to \code{3.1 Flash} to \code{3.8 Flash}) scored \emph{lower} on the MOS panel as human preference went \emph{up}. Checking nuisance-draw stability across two fresh prompt-and-seed draws (\code{nz2}, \code{nz3}; 2,375 clips) produced 0 of 13 sign flips: the inversion is systematic, not sampling noise.

On the Open Clone ladder, where acoustic artifacts still separate generations, \code{W-0} scored \textbf{6 of 8 concordant} (exact $p = 0.250$, not statistically significant; clean-vs.-raw Spearman $\rho = 1.000$ with zero sign flips). Both misses penalized \code{Qwen3-TTS}: the panel preferred \code{Chatterbox} over \code{Qwen3-TTS} (despite \code{Chatterbox} surviving on only 30.9\% of clean groups) and \code{Zonos-v0.1} over \code{Qwen3-TTS} (only 4.65\% clean groups). Had we trained an RL loop or selected a base model with \code{W-0}, we would have rewarded models that drop words and clip audio while pushing our own voice checkpoints backwards in human preference.

\begin{lesson}
\textbf{Lesson 1 — The Zero-MOS contract.} Reference-free MOS predictors reward smooth, low-variance studio textures trained on older synthetic corpora and penalize the expressive pitch movement, micro-pauses, and conversational breathiness that human listeners prefer in modern English TTS (echoing \citealp{lemaguer2024limits,asonitis2026limits,takagi2026discrepancies,huang2026attacking}). Following this audit, we removed every neural MOS model from Spero-1. Every model gate, RL reward (Section~\ref{sec:posttraining}), and inference reranker (Section~\ref{sec:inference}) relies strictly on verifiable physical acoustics, forced alignment, speaker-embedding cosine, and dual-ASR transcription—paired with targeted blind human listening where subjective naturalness is at stake.
\end{lesson}

% Section 3: Base-model selection across two waves + fade provenance diagnostic.

\section{Base-model selection and the fade diagnostic}
\label{sec:bakeoff}

\standfirst{Across a 35,100-clip October bake-off of five permissive backbones and a November 2026 gate over six newer challengers, \code{Qwen3-TTS-12Hz-1.7B-Base} was the only model that met both short- and long-passage defect bars while holding speaker identity.}

Choosing a foundation model for commercial Apache-2.0 voice products requires more than reading zero-shot WER numbers on 6-second LibriSpeech sentences. Production traffic contains 400- to 700-character customer-service replies and multi-paragraph narration, runs across multiple random seeds, and depends on a neural audio codec whose own reconstruction ceiling caps final fidelity. We ran two full selection waves: an October 2026 Phase 2 bake-off across five Apache/MIT candidates (six variants), followed by a November 2026 zero-MOS challenger gate once six newer open backbones shipped.

\subsection{Phase 2 bake-off: 35,100 clips across five permissive bases}
\label{sec:bakeoff-oct}

In October 2026 we evaluated five permissive backbones—\code{Qwen3-TTS-12Hz-1.7B-Base} \citep{hu2026qwen3tts}, \code{VoxCPM2} \citep{zhou2026voxcpm2}, \code{ZONOS2}, \code{MOSS-TTS-Local-v1.5}, and \code{CosyVoice3} plus \code{CosyVoice3-RL} \citep{du2025cosyvoice3}—across 9 US English reference voices, generating 35,100 synthesis clips with zero runtime errors plus 1,398 codec round-trip reconstructions over 233 real speech segments (5,432.0\,s of real audio; 176.3 A100-40GB GPU-hours total). Every clip ran through our deterministic acoustic and ASR defect suite (\code{D-sel}) across short utterances, whole long passages, chunked long passages, and 3-seed stability sweeps.

\begin{table}[t]
\centering
\caption{\textbf{October 2026 Phase 2 base-model bake-off (35,100 synthesis clips across 9 US voices plus 1,398 codec reconstructions over 233 real segments).} \code{Qwen3-TTS-12Hz-1.7B-Base} leads on short hard defects, whole-passage long hard defects, whistle-free clean rate, and codec speaker preservation. In ICL continuation mode its speaker cosine rises to 0.780 at 0.67\% hard defects.}
\label{tab:bakeoff}
\tabfont
\begin{tabularx}{\textwidth}{@{}L@{\hspace{4pt}} R{11mm}@{\hspace{5pt}} R{11.5mm}@{\hspace{5pt}} R{10.5mm}@{\hspace{5pt}} R{11.5mm}@{\hspace{5pt}} R{11.5mm}@{\hspace{5pt}} R{11mm}@{\hspace{5pt}} R{16.5mm}@{}}
\toprl
\thd{Model (size, rate)} & \thd{Short hard} & \thd{Any flag} & \thd{Short WER} & \thd{Long whole} & \thd{Long chunk} & \thd{Short ECAPA} & \thd{Codec self / WER} \\
\midrule
\us \textbf{Qwen3-12Hz-1.7B} (24k) & \textbf{0.42} & \textbf{11.08} & 0.76 & \textbf{0.89} & \textbf{2.89} & 0.685$^\dagger$ & \textbf{0.961} / 1.89\% \\
VoxCPM2 (2B, 48k) & 0.72 & 27.61 & 0.69 & 4.89 & 4.22 & 0.775 & 0.957 / 1.51\% \\
ZONOS2 (8B/0.9B, 44.1k) & 1.22 & 44.78 & \textbf{0.52} & 1.78 & 8.44 & 0.603 & 0.954 / 1.57\% \\
MOSS-Local-v1.5 (4.6B, 48k) & 3.81 & 40.67 & 0.94 & 17.11 & 18.44 & \textbf{0.781} & 0.961 / \textbf{1.50\%} \\
CosyVoice3 (0.5B, 24k) & 2.25 & 42.64 & 2.52 & 40.22 & 20.89 & 0.728 & 0.817 / 3.32\% \\
CosyVoice3-RL (0.5B, 24k) & 2.94 & 31.31 & 1.70 & 12.67 & 6.89 & 0.720 & 0.817 / 3.32\% \\
\botrl
\end{tabularx}
\par\vspace{0.3em}{\sffamily\scriptsize\color{muted}$^\dagger$Qwen3-12Hz-1.7B x-vector short ECAPA is 0.6854; switching to ICL continuation raises ECAPA to 0.7800 at 0.667\% hard defects. Whistle flags account for 15.61\% of VoxCPM2 and 34.03\% of ZONOS2 short clips; octave-off pitch errors affect 4.97\% of MOSS-Local-v1.5 clips vs.\ 0.00\% on Qwen3-TTS.}
\end{table}

\begin{figure}[t]
\widefig{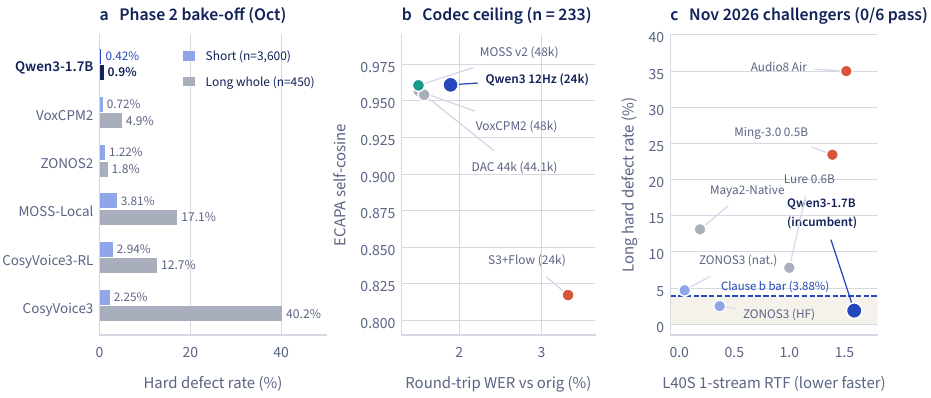}
\caption{\textbf{Base-model selection across two waves (October and November 2026).} \textbf{a.} October Phase 2 bake-off (35,100 clips): \code{Qwen3-TTS-12Hz-1.7B-Base} achieves the lowest short and long-whole hard defect rates and avoids the high-frequency whistle artifacts that hit \code{VoxCPM2} and \code{ZONOS2}. \textbf{b.} Codec round-trip ceiling over 233 real speech segments: Qwen3's 12.5\,Hz 16-codebook codec matches 48\,kHz systems at 0.961 self-ECAPA. \textbf{c.} November 2026 zero-MOS challenger gate (1,120 clips/model): 0 of 6 measured challengers cleared the incumbent's long-defect and speaker-cosine bars.}
\label{fig:bakeoff}
\end{figure}

Table~\ref{tab:bakeoff} and Figure~\ref{fig:bakeoff}a--b summarize the outcome. \code{Qwen3-TTS-12Hz-1.7B-Base} ranked \#1 overall (mean rank 2.00) and \#1 under our \code{without\_naturalness} ranking (2.333 vs.\ 2.667 for \code{VoxCPM2} and \code{MOSS-TTS-Local-v1.5}). Four engineering properties separated it from the field:

\begin{itemize}
\item \textbf{Long-text stability.} On whole long passages, Qwen3-TTS posted 0.889\% hard defects (95\% bootstrap CI $[0.222, 1.778]$) and 0.413\% WER, versus 1.778\% for \code{ZONOS2}, 4.889\% for \code{VoxCPM2}, 17.111\% for \code{MOSS-TTS-Local-v1.5}, and 40.222\% (8.38\% WER) for \code{CosyVoice3} (12.667\% for \code{CosyVoice3-RL}). Across three random seeds on short prompts, Qwen3-TTS hit only 0.22\% hard-any failure and 0.00\% octave-off pitch errors (compared with 4.972\% octave-off on \code{MOSS}).
\item \textbf{Clean high-frequency acoustics.} Both 44.1/48\,kHz challengers suffered pervasive narrowband whistling caught by the Antalia-2 Mini whistle detector: 15.61\% of \code{VoxCPM2} clips and 34.03\% of \code{ZONOS2} clips triggered whistle flags, inflating their total any-flag rates to 27.61\% and 44.78\% versus 11.08\% on Qwen3-TTS.
\item \textbf{High codec ceiling.} Reconstructing 233 real speech segments through the 12.5\,Hz 16-codebook Qwen3 tokenizer preserved 0.9609 self-speaker cosine at 1.893\% round-trip WER—matching 48\,kHz codecs (\code{VoxCPM2} 0.9567, \code{MOSS} 0.9606) while cleanly beating \code{CosyVoice3}'s 25\,Hz tokenizer (0.8173 self-cosine, 3.321\% WER).
\item \textbf{Modifiable speaker lock.} In raw x-vector mode, Qwen3-TTS's short ECAPA cosine (0.6854) trailed \code{MOSS} (0.7810) and \code{VoxCPM2} (0.7748), but switching to ICL continuation immediately jumped Qwen3-TTS to 0.7800 at 0.667\% hard defects (whereas \code{MOSS} in ICL mode jumped to 15.111\% hard defects). That confirmed the speaker information was present in the backbone and could be distilled into a compact LoRA adapter (Section~\ref{sec:model}).
\end{itemize}

\subsection{November 2026 challenger gate: 0 of 6 challengers pass}
\label{sec:bakeoff-nov}

Because open-weight TTS was moving quickly, we ran a fresh zero-MOS challenger audit in November 2026 before committing to RL post-training. Every candidate was evaluated on the exact same 1,120-clip matrix: 800 short prompts and 320 long prompts across 8 held-out LibriTTS-R US English speakers, gated strictly on dual-ASR WER (Whisper \code{large-v3} and Parakeet TDT \code{0.6B-v2}), \code{D-sel} hard defect rate, ECAPA speaker cosine, and L40S 1-stream real-time factor.

\begin{table}[t]
\centering
\caption{\textbf{November 2026 zero-MOS base-model challenger gate ($n = 1{,}120$ clips per model: 800 short + 320 long across 8 LibriTTS-R US voices).} None of the six measured challengers passed both long-passage defect and speaker-similarity bars. \code{Ming-3.0-tts-tiny} (7.9B MoE) lacked a fine-tuning recipe and was excluded before full scoring.}
\label{tab:basecomp}
\tabfont
\begin{tabularx}{\textwidth}{@{}L@{\hspace{5pt}} R{12mm}@{\hspace{5pt}} R{16mm}@{\hspace{5pt}} R{12mm}@{\hspace{5pt}} R{16mm}@{\hspace{5pt}} R{12mm}@{\hspace{5pt}} R{13mm}@{}}
\toprl
\thd{Model} & \thd{Short hard\,\%} & \thd{Short W/P WER\,\%} & \thd{Long hard\,\%} & \thd{Long W/P WER\,\%} & \thd{ECAPA} & \thd{L40S RTF} \\
\midrule
\us \textbf{Qwen3-1.7B-Base (ICL)} & \textbf{0.00} & 0.18 / 0.29 & \textbf{1.88} & \textbf{0.51 / 0.59} & \textbf{0.764} & 1.588 \\
ZONOS3-Mini-Native & \textbf{0.00} & \textbf{0.12 / 0.19} & 4.69 & 0.86 / 0.72 & 0.703 & \textbf{0.049} \\
ZONOS3-Mini (HF) & 0.25 & 0.48 / 0.42 & 2.50 & 1.25 / 0.99 & 0.726 & 0.367 \\
Lure-TTS-0.6B & 0.38 & 0.48 / 0.59 & 7.81 & 1.42 / 1.39 & 0.752 & 0.999 \\
Maya2-Native & 2.38 & 2.75 / 3.21 & 13.12 & 3.22 / 3.05 & 0.735 & 0.189 \\
Ming-3.0-tts-0.5B & 5.12 & 1.77 / 2.07 & 23.44 & 2.56 / 2.59 & 0.728 & 1.390 \\
Audio8-Realistic-Air$^\dagger$ & 1.62 & 0.48 / 1.08 & 35.00 & 10.18 / 10.65 & 0.760 & 1.516 \\
\botrl
\end{tabularx}
\par\vspace{0.3em}{\sffamily\scriptsize\color{muted}W/P WER = Whisper \code{large-v3} / Parakeet TDT \code{0.6B-v2}. \code{Maya2-Native} achieved 21\,ms streaming TTFA but failed long hard defects (13.12\%). $^\dagger$\code{Audio8-TTS-Realistic-Air} was also suspended on TTS Arena V2 during evaluation.}
\end{table}

Table~\ref{tab:basecomp} and Figure~\ref{fig:bakeoff}c show that \textbf{0 of 6 measured challengers cleared the gate}. \code{ZONOS3-Mini-Native} came closest, matching Qwen3-TTS on short hard defects (0.00\%) and short WER (0.12\%/0.19\%) at a fast 0.049 RTF on L40S, yet failed on both long hard defects (4.69\% vs.\ 1.88\%) and speaker similarity (0.7029 vs.\ 0.7635). Its Hugging Face runtime failed long Whisper WER (1.25\%) and speaker cosine (0.7264). \code{Maya2-Native} offered a 21\,ms TTFA streaming path but failed 13.12\% of long clips; \code{Lure-TTS-0.6B} (7.81\%), \code{Ming-3.0-tts-0.5B} (23.44\%), and \code{Audio8-TTS-Realistic-Air} (35.00\%) broke down further on long inputs. A seventh candidate, \code{Ming-3.0-tts-tiny} (7.9B MoE), shipped without an open fine-tuning recipe and was excluded. In a quick informal blind listening check over 8 held-out texts, \code{Qwen3-TTS-1.7B-Base} was preferred on 6 of 8 prompts with zero broken takes. Its sole weakness was eager inference speed (1.588 RTF on L40S)—a systems bottleneck we knew we could fix in Triton and CUDA graphs (Section~\ref{sec:systems}).

\subsection{The fade-provenance diagnostic: isolating whose fault it is}
\label{sec:bakeoff-fade}

Once we started cloning our two target voices (\code{spero-f1} and \code{spero-m1}) onto \longcode{Qwen3-TTS-12Hz-1.7B-Base}, we hit a recurring defect that dominated long-passage errors: loudness decay across 20--40\,s chunks (\code{fall\_db}), often ending in a sharp jump when a new chunk began. Before blaming the base model or collecting new data, we ran a controlled factorial attribution across 320 public clips, 80 target-voice ICL clones, and 20 held-out speaker embeddings:

\begin{enumerate}
\item \textbf{Public base on public voices:} On the 320 LibriTTS-R long clips from Table~\ref{tab:basecomp}, \code{Qwen3-TTS-12Hz-1.7B-Base} produced \textbf{0.00\%} clips with $>6$\,dB loudness drop (median drop $0.5$\,dB). The backbone does not inherently fade.
\item \textbf{Public base cloning our two target voices:} Switching only the conditioning voice to \code{spero-f1} or \code{spero-m1} immediately triggered $>6$\,dB fades on \textbf{52.5\%} of \code{spero-f1} clips (median $6.3$\,dB) and \textbf{37.5\%} of \code{spero-m1} clips (median $5.1$\,dB).
\item \textbf{Adding the supervised \code{v0} LoRA adapter:} Stacking the supervised voice-lock adapter amplified the fade by another \textbf{$+8.2$\,dB} median on \code{spero-f1} (worse on 39 of 40 matched pairs) and \textbf{$+2.2$\,dB} on \code{spero-m1} (worse on 30 of 40 pairs), while changing 20 unrelated speaker vectors by only $-0.1$\,dB.
\end{enumerate}

That three-step test ruled out both a broken backbone and a global codec defect. The fade originated in the interaction between our conversational reference prosody (natural breath-group declination) and supervised LoRA overfitting on short 7--10\,s teacher takes—explaining directly why Section~\ref{sec:posttraining}'s WiSE-FT interpolation and fade-penalized RL fixed the problem in hours after 110 GPU-hours of SFT had hit a wall.

% Section 4: Permissive data curation, FP32 tokenization contract, and TTS Contamination Detector.

\section{Permissive data and the synthetic-speech audit}
\label{sec:data}

\standfirst{Curating 32,376 tokenized hours across eight permissive English corpora uncovered three hidden traps: massive LibriVox duplication, mid-word upstream cuts in People's Speech, and 20.05\% synthetic TTS contamination inside Emilia-YODAS English.}

Before committing GPU budgets to continued pretraining or multi-speaker fine-tuning, we assembled a rights-clean English speech catalog drawn exclusively from permissive licenses (CC-BY-4.0, CC-BY-3.0, Apache-2.0, and Public Domain). Every source passed a three-stage hygiene audit covering deduplication, audio-bandwidth and boundary integrity, and synthetic-speech contamination.

\subsection{Eight permissive corpora and three structural cleaning fixes}
\label{sec:data-corpora}

Table~\ref{tab:corpora} lists the eight registered sources that fed our curation pipeline. Across our working tranches—Pilot~v2 (1,397.6\,h across 416,859 clips), the combined Run~1 training set (List~A + List~C + Pilot~v4b totaling \textbf{32,376\,h} and \textbf{12,387,000 clips} across 5,315 shards), and Tranche~1 (52,875 kept hours across 14,067,433 clips)—three corpus-level defects emerged that are invisible from dataset cards alone:

\begin{table}[t]
\centering
\caption{\textbf{Eight registered permissive English corpora and key audit findings.} Hours reflect upstream listed totals prior to deduplication and filtering; our Run~1 combined tokenized pool retained 32,376\,h (12.39M clips across 5,315 shards) under strict FP32 codec tokenization.}
\label{tab:corpora}
\tabfont
\begin{tabularx}{\textwidth}{@{}p{28mm} p{20mm} R{16mm} L@{}}
\toprl
\thd{Corpus} & \thd{License} & \thd{Listed h} & \thd{Key curation finding} \\
\midrule
YODAS2 \citep{li2024yodas} & CC-BY-3.0 & 193,035 & 77\% super-wideband; 16.6\% Tier~A; 5.38\% $\ge 12$\,dB jumps \\
Emilia-YODAS/EN \citep{he2024emilia} & CC-BY-4.0 & 92,152 & 98.2\% video overlap with YODAS2; 0\% swb MP3; \textbf{20.05\% TTS} \\
LibriHeavy \citep{kang2024libriheavy} & CC-BY-4.0 & 48,548 & Deduplicated with MLS/LibriTTS-R into 56,814\,h LibriVox Once \\
MLS English \citep{pratap2020mls} & CC-BY-4.0 & 44,660 & 94.6\% redundant with LibriHeavy; 0.04\% $\ge 12$\,dB jumps \\
HiFiTTS-2 \citep{langman2025hifitts2} & CC-BY-4.0 & 34,852 & Clean wideband studio/podcast audio; 2.85\% $\ge 12$\,dB jumps \\
People's Speech \citep{galvez2021peoplesspeech} & CC-BY / CC0 & 5,895 & 91\% upstream mid-word \code{cut-edge}; fixed to 26\% by \code{recut: snap} \\
LibriTTS-R \citep{koizumi2023librittsr} & CC-BY-4.0 & 553 & Human acoustic reference bands ($n = 2{,}000$) and clone eval speakers \\
VCTK mic1 \citep{yamagishi2019vctk} & CC-BY-4.0 & 42 & Multi-accent studio speakers (including UK validation split) \\
\botrl
\end{tabularx}
\end{table}

\begin{enumerate}
\item \textbf{LibriVox Once deduplication and book-text casing.} Pooling LibriHeavy, MLS English, and LibriTTS-R without chapter-level deduplication repeats the same audiobooks across splits: MLS English overlaps 94.6\% with LibriHeavy. Deduplicating on canonical LibriVox book and chapter identifiers collapsed 128,060 raw hours to \textbf{56,814 unique hours} across 219,233 chapters. Re-attaching original book-text casing and punctuation directly from the LibriVox source transcripts cut GPU alignment stage time by 34\% while holding CTC character error rate flat (0.0053 vs.\ 0.0050).
\item \textbf{Emilia-YODAS versus YODAS2 bandwidth collapse.} Cross-matching YouTube video IDs showed that 585,682 of 596,207 Emilia-YODAS English videos (\textbf{98.2\%}) already exist inside raw YODAS2 (510,028 with $\ge 30\%$ duration coverage). Yet Emilia's MP3 transcoding stripped high frequencies: 0\% of sampled Emilia MP3 clips passed our super-wideband check (7.7--8.5\,kHz spectral energy) and only 8.7\% reached Tier~A, whereas raw YODAS2 retained 77\% super-wideband clips and 16.6\% Tier~A ($\approx 92\text{k}$ kept hours / $\approx 15.3\text{k}$ Tier~A hours versus $\approx 81\text{k}$ / $\approx 7.1\text{k}$ from Emilia). Taking audio directly from YODAS2 recovered more than double the high-bandwidth speech from the same underlying videos.
\item \textbf{People's Speech mid-word \code{cut-edge} and \code{recut: snap}.} Auditing the \code{clean} split of People's Speech revealed that \textbf{91\%} of upstream clips sliced right through an active word at the start or end boundary, leaving just 0.6\,h of Tier~A speech out of 458.7\,h scanned. We dropped 115,622 damaged clips from Run~1 Pilot~v4b and implemented \code{recut: snap}, which aligns clip boundaries back to forced-alignment word silences, cutting \code{cut-edge} from 91\% to 26\% at a cost of 0.8\% fewer kept hours and $+8\%$ GPU preprocessing time.
\end{enumerate}

\paragraph{Strict FP32 tokenization and training level-jump audit.}
Pre-tokenizing 32,376 hours into 12.5\,Hz 16-codebook shards revealed a silent precision hazard in the \code{Qwen3-TTS} speech encoder: running the tokenizer in \code{bfloat16} matched FP32 reference codes on only \textbf{4.9\%} of frames because low-precision residual quantization flips codebook assignments across layers 1--15. Enforcing strict FP32 encoder weights raised frame-exact parity to \textbf{99.46\%} while still sustaining 854 audio hours per A100-hour at a compact 2.15\,MB per audio hour on disk. Separately, auditing 130,081 training clips for internal loudness discontinuities showed that web corpora routinely contain hard splices: Emilia had 4.50\% of clips with $\ge 12$\,dB internal jumps (0.59\% $\ge 16$\,dB), YODAS2 had 5.38\% (0.44\% $\ge 16$\,dB), and HiFiTTS-2 had 2.85\% (0.68\% $\ge 16$\,dB), compared with 0.04\% (0.00\% $\ge 16$\,dB) on audiobook-sourced MLS.

\subsection{TTS Contamination Detector (\code{synthdetect-v1}) and the 20.05\% Emilia finding}
\label{sec:data-detector}

While listening to web-scraped YODAS2 and Emilia-YODAS channels during Tier~A spot checks, we heard unmistakable neural narration—Wikipedia articles, automated explainers, and AI YouTube shorts—mixed silently into what downstream TTS papers treat as human training speech. Training an autoregressive TTS model on unflagged synthetic speech risks mode collapse and degrades prosodic diversity. We built and publicly released \textbf{\code{synthdetect-v1}} (Apache-2.0; \citealp{saygili2026detector}), a lightweight synthetic-speech detector designed to filter YouTube-scale corpora at recording granularity.

\paragraph{Architecture and training.}
\code{synthdetect-v1} passes each 16\,kHz clip (resampled via a deterministic Kaiser-windowed \code{resample\_poly} front end) through a frozen \code{HuBERT-Large} backbone \citep{hsu2021hubert}, concatenates temporal mean and standard deviation across 8 tapped Transformer layers $\{1, 3, 6, 9, 12, 15, 18, 24\}$ into a 16,384-dimensional representation, and applies a 197\,kB $L_2$-regularized logistic regression head. We trained the head on 254,685 permissive clips pairing 8 open TTS systems plus spoken-Wikipedia synthetic channels against verified human corpora (People's Speech, MLS, LibriHeavy, HiFiTTS-2, LibriTTS-R, VCTK) under leak-free 4-fold cross-validation grouped by speaker and video (2.5 A100-hours to train; 662$\times$ real time at inference). At the video level, clip probabilities aggregate via duration-weighted mean over videos with at least 3 clips, using a default operating threshold of $0.32$. The standalone public port (\code{detector.py}) verified 0.0 maximum absolute probability difference and 100\% decision agreement (334/334 clips, 24/24 videos) against our internal pipeline.

\begin{table}[t]
\centering
\caption{\textbf{Leak-free 4-fold out-of-fold clip AUC of \code{synthdetect-v1} across 10 TTS systems (clean vs.\ 64\,kbps Opus) and recording-level recall/FPR at threshold 0.32.} Asterisks (*) mark TTS families completely held out during training.}
\label{tab:detector}
\tabfont
\begin{tabularx}{\textwidth}{@{}p{33mm} R{16mm} R{17mm} @{\hspace{6mm}} L R{18mm}@{}}
\toprl
\thd{TTS family (OOF clip)} & \thd{Clean AUC} & \thd{Opus 64k} & \thd{Recording-level benchmark ($\tau = 0.32$)} & \thd{Rate} \\
\midrule
Chatterbox / Qwen3-TTS & 0.999 & 0.999 & Wikipedia-TTS video recall (225 / 245) & \textbf{91.8\%} \\
OpenVoice v2 & 0.998 & 0.998 & Wikipedia-TTS recall (3-scope subset) & 92.2\% \\
Maya1 / Zonos v0.1 & 0.997 & 0.997 & Filler YouTube video FPR (0 / 527) & \textbf{0.0\%} \\
\us Magpie* (unseen) & \textbf{0.997} & \textbf{0.997} & People's Speech FPR (0 / 5,018) & \textbf{0.0\%} \\
\us StyleTTS 2* (unseen) & \textbf{0.996} & \textbf{0.997} & MLS / LibriTTS-R / VCTK FPR & \textbf{0.0\%} \\
MetaVoice & 0.992 & 0.993 & HiFiTTS-2 video FPR (3 / 337) & 0.9\% \\
Kokoro / VibeVoice & 0.985 / 0.971 & 0.984 / 0.970 & LibriHeavy chapter FPR (4 / 199) & 2.0\% \\
\botrl
\end{tabularx}
\end{table}

\begin{figure}[t]
\widefig{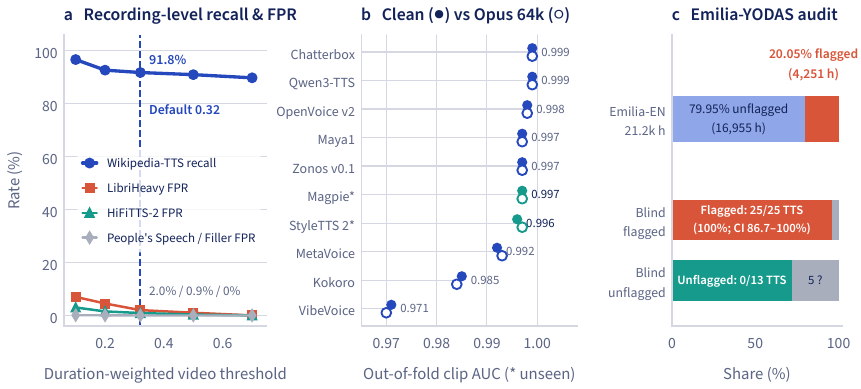}
\caption{\textbf{\code{synthdetect-v1} separates synthetic speech under Opus compression and reveals 20.05\% TTS contamination in Emilia-YODAS English.} \textbf{a.} Recording-level recall on spoken-Wikipedia TTS videos versus false-positive rates on human corpora across duration-weighted video thresholds; default $\tau = 0.32$ reaches 91.8\% recall at 0.0--2.0\% FPR. \textbf{b.} Leak-free out-of-fold clip AUC across 10 TTS families stays between 0.971 and 0.999 under 64\,kbps Opus transcoding, including two unseen architectures (\code{Magpie} and \code{StyleTTS 2}). \textbf{c.} Full scan of 8.09M Emilia-YODAS English clips (21,205.8\,h) flags 20.05\% (4,251.2\,h); a pre-registered 44-clip blind listening check confirmed 25/25 (100\%) precision on flagged clips.}
\label{fig:contamination}
\end{figure}

Table~\ref{tab:detector} and Figure~\ref{fig:contamination}a--b report leak-free evaluation. Out-of-fold clip AUC spans \textbf{0.971--0.999} across all 10 TTS systems and barely moves under 64\,kbps Opus compression, including two architectures never seen during training: \code{Magpie} (0.997 clean / 0.997 Opus) and \code{StyleTTS 2} \citep{li2023styletts2} (0.996 / 0.997). At the default video threshold of 0.32, recall on spoken-Wikipedia TTS videos is 91.8\% (225/245; 92.2\% on the 3-scope subset), while false-positive rates are \textbf{0.0\%} on YouTube filler videos (0/527), People's Speech (0/5,018), MLS, LibriTTS-R, and VCTK, 0.9\% on HiFiTTS-2 (3/337), and 2.0\% on LibriHeavy (4/199).

\paragraph{Audit of Emilia-YODAS English.}
Running \code{synthdetect-v1} over all \textbf{8,091,785 clips} (\textbf{21,205.8 scored hours}, \textbf{448,394 videos}) of Emilia-YODAS English flagged \textbf{20.05\%} of the corpus—\textbf{4,251.2 hours} across \textbf{62,538 videos}—as synthetic speech at threshold 0.32 (Figure~\ref{fig:contamination}c). The flagged share is flat across the decision margin, dropping only from 20.05\% at $\tau = 0.32$ to 19.86\% at $\tau = 0.54$, showing a sharp bimodal split rather than threshold ambiguity. To validate precision without hindsight bias, we ran a pre-registered 44-clip blind listening test drawn across the flagged and unflagged buckets. Every decidable flagged clip—\textbf{25 of 25 (100.0\% precision}, Wilson 95\% CI $[86.7\%, 100.0\%]$, \citealp{wilson1927probable}; 1 undecided)—was confirmed by ear as synthetic TTS. Among the 18 unflagged clips, \textbf{0 of 13} decidable clips were synthetic (5 could not be called by ear; Wilson 95\% CI $[0.0\%, 22.8\%]$). We publish all 8,091,785 clip scores and 448,394 video scores under CC-BY-4.0 so other teams can filter Emilia-YODAS without repeating the HuBERT pass.

% Section 5: Continued pretraining, training bugs, and the four closed prosody-direction routes.

\section{Continued pretraining, training bugs, and four closed direction routes}
\label{sec:pretraining}

\standfirst{We invested 576 H200-hours in continued pretraining on 32,376 clean hours and 74.5 L40S-hours across four prosody-direction routes. None entered the shipped model, yet every run exposed bugs and structural limits that shaped Spero-1.}

Before locking into lightweight LoRA post-training on top of the stock \longcode{Qwen3-TTS-12Hz-1.7B-Base} checkpoint, we tested two broader hypotheses: first, that continued pretraining on 32,376 curated English hours (Track~A) would raise the backbone ceiling for both speaker cloning and expressive phrasing; second, that explicit prosody control (``speak faster,'' ``calm,'' ``lively'') could be grafted onto our voices via delivery tags, style captions, teacher distillation, or zero-training ICL selection. Both hypotheses failed their promotion gates. Recording the bugs we uncovered along the way and why each route closed saves other teams months of GPU burn.

\subsection{Three systems bugs that silently break Qwen3-TTS training at scale}
\label{sec:pretrain-bugs}

Bringing \code{Qwen3-TTS-12Hz-1.7B-Base} up on an 8$\times$H200 node surfaced three bugs—two in upstream training code and CUDA attention kernels, and one in multi-shard dataloader scaling:

\begin{enumerate}
\item \textbf{Upstream SFT text-projection and double-shift bug.} Inspecting the official reference SFT script for \code{Qwen3-TTS} showed that it bypassed the Talker's \code{text\_projection} MLP and shifted target audio labels twice relative to the inference layout. Running validation with that layout produced catastrophic cross-entropy losses of 8.76--9.09\,nats on codebook~0 and 11.81\,nats on codebooks~1--15. Rebuilding the exact teacher-forced sequence layout to match the autoregressive inference path dropped initial losses immediately to 2.22\,nats (cb0) and 5.29\,nats (cb1--15) and matched inference logits to $9.5 \times 10^{-7}$ in FP32.
\item \textbf{FlashAttention-2 code-predictor backward $2^{31}$ overflow.} On H200 GPUs packing 40,000 audio frame positions per micro-batch, backward passes through the 5-layer Code Predictor silently produced \code{NaN} gradients under PyTorch~2.8--2.11 and \code{flash-attn 2.8.3} \citep{dao2024flashattention2}. Profiling isolated a 32-bit signed integer offset overflow inside the FP32 \code{dQ} accumulation buffer whenever the flattened sequence batch satisfies
\begin{equation}
\label{eq:fa2-overflow}
B_{\text{cp}} \cdot \left\lceil \frac{L_q}{128} \right\rceil \cdot 128 \cdot H \cdot D \;>\; 2^{31}.
\end{equation}
Because the Code Predictor treats every audio frame as an independent 16-step sequence ($L_q \le 16$, so $\lceil L_q / 128 \rceil \cdot 128 = 128$) with $H = 16$ attention heads and head dimension $D = 128$, the left-hand side simplifies to $262{,}144 \, B_{\text{cp}}$, overflowing at exactly $B_{\text{cp}} > \mathbf{8{,}192}$ sequences. An H200 batch of 40k frames dispatches 13,800--18,200 sequences per step—triggering the overflow on every single step (later fixed upstream in \code{flash-attention\#2260} and PyTorch~2.12). Switching only the tiny 16-step Code Predictor to eager attention while keeping SDPA/FlashAttention-2 on the 28-layer Talker ran $+5\%$ faster than full eager attention, within $-1.5\%$ of full SDPA, with a gradient cosine of 0.99996 and gradient norm ratio of 1.0003.
\item \textbf{Three sequential dataloader failures across 5,315 shards.} Launching 8 PyTorch workers across 8 ranks ($64$ worker processes) over 5,315 pre-tokenized shards first crashed with host OOM ($\approx 2.9$\,TB copy-on-write RAM exceeding the 2\,TB node limit); cutting to 4 workers/rank (32 total) cleared OOM but hit the 8,192 open-file descriptor limit because 5,315 shards opened 10,630 memory-mapped FDs; raising \code{ulimit -n 1048576} revealed that parsing shard JSONL metadata per worker bloated RSS to 54\,GB/worker, which finally vanished when we switched to array-only memory mapping (\code{items=False}).
\end{enumerate}

\subsection{Track A Run 1 and Run 1b: 576 H200-hours of continued pretraining}
\label{sec:pretrain-run1}

With those bugs fixed, we trained Track~A Run~1 on our 32,376-hour tokenized English pool across 8$\times$H200 GPUs (576 H200-hours total across Run~1 and Run~1b), comparing two loss/conditioning arms (A0 and A1) against the base model's M1 hard-defect gate (at most $+1.0$\,pp above the base model's 1.09\% dev-long $N{=}1$ hard defect rate, i.e.\ a 2.09\% ceiling).

\begin{figure}[t]
\widefig{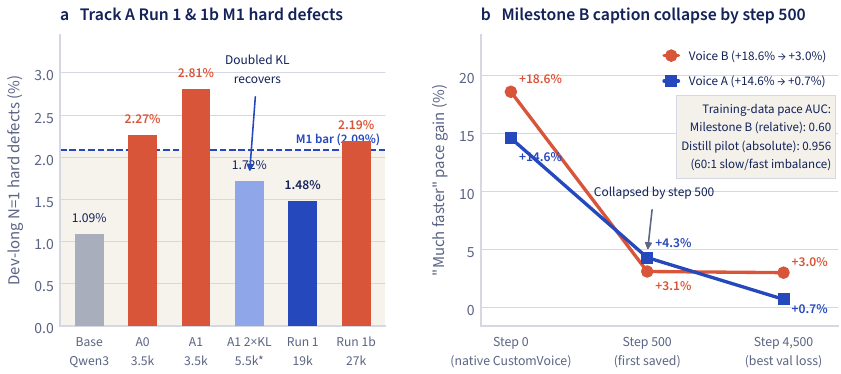}
\caption{\textbf{Continued pretraining recovered its defect gate only with doubled KL, while style-caption fine-tuning erased pace control by step 500.} \textbf{a.} Track~A Run~1 and Run~1b dev-long $N{=}1$ hard defect rates across checkpoints relative to the 2.09\% M1 gate bar; doubling KL regularization (\code{kl\_scale=2.0}) pulled A1 back under the bar by step 19,000, whereas Run~1b ICL (step 27,000) regressed back above bar. \textbf{b.} Milestone~B caption fine-tuning collapsed CustomVoice's native \emph{``much faster''} pace control from $+14.6\%$ / $+18.6\%$ to $+0.7\%$ / $+3.0\%$ because relative within-video captions carried an absolute pace AUC of only 0.60.}
\label{fig:pretrain-direction}
\end{figure}

Figure~\ref{fig:pretrain-direction}a traces the trajectory. At the step-3,500 arm decision, both A0 ($+1.17$\,pp over base, 2.27\% total) and A1 ($+1.72$\,pp, 2.81\% total) missed the M1 dev-long bar because of \code{level\_jump} flags. Investigating A0's 9 served jumps uncovered an evaluation artifact inside \code{D-sel}: stripping the renderer's padded digital silence made all 9 A0 jumps vanish to 0, leading us to tighten \code{D-sel}'s silence handling. A1 won the pre-registered Rule~5 tiebreak on dev-short ($+0.14$\,pp vs.\ $+0.28$\,pp for A0). Doubling the KL penalty toward the frozen base (\code{loss.kl\_scale = 2.0}) immediately cut seed-0 dev-long hard defects from 12/320 to 4/320 within 1,000 steps, bringing Run~1 step~19,000 cleanly inside the M1 gate ($+0.23$\,pp dev-short, $+0.39$\,pp dev-long, 1.48\% absolute).

We then ran \textbf{Run~1b} to step~27,000 with delivery-matched ICL conditioning ($p_{\text{icl}} = 0.50$). Run~1b failed M1 ($+1.09$\,pp dev-long, 2.19\% absolute). Even more decisively, Run~1 step~19,000 failed to beat the untouched public \code{Qwen3-TTS-12Hz-1.7B-Base} checkpoint once we locked our two production voices onto it: as Section~\ref{sec:model} and \ref{sec:posttraining} verify, Run~1 imposed a lower speaker-similarity ceiling (0.805 vs.\ 0.847 on \code{spero-f1}) and interpolating Run~1 with Base via WiSE-FT ($\alpha = 0.30$ and $0.50$) spiked Parakeet WER to 5.95\%--11.69\% and hard defects to 25.0\%--31.3\% (\code{run1\_wise\_ft\_report.json}). We therefore retired both Run~1 and Run~1b and kept the stock public base untouched.

\subsection{Post-mortem of four closed prosody-direction routes}
\label{sec:pretrain-direction}

Product teams frequently ask for explicit delivery controls (\emph{``speak faster''}, \emph{``calm''}, \emph{``lively''}, \emph{``hesitate''}) alongside fixed brand voices. We tested four distinct mechanisms spanning 74.5 L40S-hours plus Run~1 tags, gated on objective acoustic movement without losing speaker identity or plain-speech quality. Table~\ref{tab:direction} summarizes why all four routes failed.

\begin{table}[t]
\centering
\caption{\textbf{Summary of four closed prosody-direction routes.} None moved target acoustic dimensions reliably on long speech without degrading speaker cosine or plain-text defect rates.}
\label{tab:direction}
\tabfont
\begin{tabularx}{\textwidth}{@{}p{26mm} R{14mm} L L@{}}
\toprl
\thd{Route} & \thd{Compute} & \thd{Gate outcome} & \thd{Root cause} \\
\midrule
1. Run~1 delivery tags & Part of Run~1 & Shakedown I1 $-0.072\%$ CE (bar $+0.3\%$); \code{fast/slow} 5/12 ($+0.7\%$ wrong sign); \code{hesitation} 0/12 & Acoustic liveliness had $\rho = 0.009$ ($n = 16$) vs.\ human ear; tags stayed uninformative \\
2. Voice-Lock v2 / v2.1 mood tags & Part of v2 & v2 failed \code{f1} ECAPA (0.813 vs.\ 0.827) and WER; v2.1 hit 0.805 ceiling and 10/600 \code{m1} hard & Splitting limited real voice audio across 3 mood tags starved per-tag lock on Run~1 \\
3. CustomVoice Step~0 + Milestone~B & 34.4 L40S-h & Step~0 kept pace but 0/4 non-pace; Milestone~B collapsed \emph{``much faster''} by step~500 (0/6 pace, 0/6 pitch) & Relative within-video captions + length matching collapsed absolute pace AUC to 0.60 \\
4. CustomVoice distill + Milestone~C & 40.1 L40S-h & Distill: 0/6 faster, 0/6 pitch, $-0.12$ to $-0.21$ ECAPA; Milestone~C: 0/4 arms, 0 long cells & 60:1 slow/fast imbalance (38.7\,h vs.\ 0.65\,h); own refs faded; 6-take cap $\approx 0.9\sigma$ \\
\botrl
\end{tabularx}
\end{table}

\paragraph{Route 1: Delivery tags inside Run~1.}
Before training, our D2 ear check found that acoustic liveliness features correlated with human judgments at Spearman $\rho = 0.009$ ($n = 16$). Unsurprisingly, shakedown arm I1 lost $-0.072\%$ cross-entropy (vs.\ a $+0.3\%$ gain bar), and at step 9,000 the \code{fast} tag was shorter than \code{slow} on only 5 of 12 prompts (median $+0.7\%$, wrong sign) while \code{hesitation} produced 0 of 12 filled pauses.

\paragraph{Route 2: Per-mood Voice-Lock tags (v2 / v2.1).}
Adding \code{calm}, \code{neutral}, and \code{lively} tags on top of Run~1 degraded core quality: v2 dropped \code{spero-f1} ECAPA from 0.827 to 0.813 (3/600 hard) and pushed \code{spero-m1} WER from 1.420\% to 1.433\%; v2.1 hit Run~1's 0.805 ECAPA ceiling and spiked \code{spero-m1} hard defects to 10/600.

\paragraph{Route 3: CustomVoice Step~0 and Milestone~B caption fine-tuning.}
Switching to \code{Qwen3-TTS-12Hz-1.7B-CustomVoice}, which natively obeys natural-language style instructions, Step~0 plain voice locking (3.0 L40S-hours) preserved pace but erased 0 of 4 non-pace controls (with 5.52\,dB fade and 0.778 ECAPA on \code{f1}). Milestone~B (31.4 L40S-hours on 271.3\,h of real captioned speech + 60\,h plain + 60\,h replay) repaired plain duration errors ($+6.9$--$44.5\%$ down to $0.0$--$0.7\%$) and raised ECAPA from 0.74--0.80 to 0.92--0.94, yet wiped out \emph{``much faster''} pace response from $+14.6\%$ / $+18.6\%$ down to $+0.7\%$ / $+3.0\%$ by step 500 (Figure~\ref{fig:pretrain-direction}b; 0/6 pace, 0/6 pitch). Post-mortem inspection found why: our real captions were labeled \emph{relative} to each YouTube video's median rate and length-matched, leaving absolute speaking rate nearly identical across labels (14.99--15.48 vs.\ 15.15 chars/s neutral, AUC $= 0.60$).

\paragraph{Route 4: CustomVoice distillation and Milestone~C zero-training ICL.}
Distilling from CustomVoice's own native speakers (33 L40S-hours, 61.67\,h kept) lifted training pace AUC from 0.60 to 0.956, but teacher outputs suffered a 60:1 class imbalance (38.71\,h slow vs.\ 0.65\,h fast), yielding 0/6 faster, 0/6 pitch, a $0.117$--$0.213$ ECAPA drift toward the teacher voice, and 18/9,048 wrong-voice takes. Finally, Milestone~C tested zero-training ICL reference selection and 6-take acoustic reranking (7.1 L40S-hours, 3,792 files): 0 of 4 arms cleared gate C7 and 0 cells held on long texts. Real external references leaked microphone acoustics ($-0.075$ / $-0.109$ ECAPA drop), self-generated references accelerated neutral controls ($-12.9\%$ / $-8.6\%$) and faded over the final 40\% of passages, and best-of-6 selection over natural sampling variance is bounded mathematically at roughly $0.9$ standard deviations.

\begin{lesson}
\textbf{Lesson 2 — Do not fight a pretrained backbone when a rank-32 delta suffices.} Continued pretraining on 32.4k web hours cost 576 H200-hours and lowered the speaker-locking ceiling below the frozen public base. Likewise, grafting relative-label style instructions onto a multi-codebook backbone overwrote native controllability within 500 steps. Concentrating compute on per-voice rank-32 LoRA adapters and targeted zero-MOS RL (Sections~\ref{sec:model} and \ref{sec:posttraining}) used less than 1.2\% of Run~1's GPU budget while delivering vastly cleaner speech.
\end{lesson}

% Section 6: Spero-1 architecture, Voice Lock v0, and the Voice Lock v3 SFT Pareto wall.

\section{Architecture, voice locking, and the SFT Pareto wall}
\label{sec:model}

\standfirst{Self-distilled rank-32 LoRA adapters (\code{v0}) lock both US voices onto the frozen 1.7B backbone in 6 A100-hours, but eleven follow-up SFT arms across 110.1 L40S-hours prove that supervised fine-tuning cannot reduce long-passage fade without surrendering speaker identity.}

Once the bake-off (Section~\ref{sec:bakeoff}) and pretraining audit (Section~\ref{sec:pretraining}) converged on the frozen \longcode{Qwen/Qwen3-TTS-12Hz-1.7B-Base} backbone (pinned revision \longcode{fd4b254389122332181a7c3db7f27e918eec64e3}), the core modeling problem became locking two distinctive, licensed US English house voices—\code{spero-f1} (female) and \code{spero-m1} (male)—into x-vector inference mode so that serving never has to prepend costly ICL audio prefixes, while eliminating long-passage fade and word errors.

\subsection{Backbone, streaming sequence layout, and adapter parameterization}
\label{sec:model-arch}

Table~\ref{tab:arch} details the exact architecture and parameter budget of Spero-1. The frozen backbone comprises 1,917,747,456 parameters split across two autoregressive Transformers operating on a causal 12.5\,Hz, 16-codebook residual vector quantizer (RVQ) decoder running at 24\,kHz (1,920 waveform samples per 80\,ms frame, 72-frame sliding attention window):

\begin{itemize}
\item \textbf{Talker (28 layers, $d = 2{,}048$).} A 28-layer Transformer with grouped-query attention (16 query heads, 8 KV heads, $d_{\text{head}} = 128$), QK-Norm, Multimodal RoPE (M-RoPE), and SwiGLU feed-forward blocks ($d_{\text{ff}} = 6{,}144$; \citealp{shazeer2020glu,su2024roformer,yang2025qwen3}). At each audio step $t$, the Talker predicts codebook~0 ($c_{t,0}$, semantic and prosodic structure) while advancing its text-plus-audio KV cache.
\item \textbf{Code Predictor (5 layers, $d = 1{,}024$).} A 5-layer Transformer (16 query heads, 8 KV heads, $d_{\text{head}} = 128$, SwiGLU $d_{\text{ff}} = 3{,}072$) conditioned on the Talker's hidden state and $c_{t,0}$, autoregressively predicting the 15 residual acoustic codebooks $c_{t,1}, \dots, c_{t,15}$ within frame $t$.
\item \textbf{Streaming x-vector sequence layout.} In x-vector mode, the conditioning prefix occupies exactly \code{PROMPT\_LENGTH = 10} positions (role header, language token, learned 2,048-dimensional speaker tag, and codec BOS), followed by streamed text embeddings paired frame-by-frame with the summed 16-codebook audio embeddings until end-of-speech. Eliminating ICL audio prompts saves 75--125 prefix frames on every request and removes reference-clip channel leakage.
\end{itemize}

\begin{table}[t]
\centering
\caption{\textbf{Exact Spero-1 model architecture and shipped weight manifest.} Each voice requires one 153.9\,MB FP32 rank-32 LoRA adapter stacked on the shared WiSE-FT anchor (Section~\ref{sec:posttraining}) plus a single 2,048-d speaker embedding, totaling 461.82\,MB across all released weight tensors.}
\label{tab:arch}
\tabfont
\begin{tabularx}{\textwidth}{@{}p{34mm} R{22mm} L@{}}
\toprl
\thd{Component} & \thd{Parameters} & \thd{Specification} \\
\midrule
Base Talker + Code Predictor & 1,917,747,456 & \code{Qwen/Qwen3-TTS-12Hz-1.7B-Base} (frozen, Apache-2.0) \\
\quad Talker Transformer & 28 layers & $d = 2{,}048$, 16Q / 8KV GQA ($d_{\text{head}} = 128$), QK-Norm, M-RoPE, SwiGLU 6,144 \\
\quad Code Predictor & 5 layers & $d = 1{,}024$, 16Q / 8KV GQA ($d_{\text{head}} = 128$), SwiGLU 3,072, 15 residual codebooks \\
Speech Codec (12\,Hz) & Causal RVQ & 24\,kHz output, 12.5\,Hz (1,920 samples/frame), 16 codebooks, 72-frame window \\
\midrule
\us Per-adapter LoRA ($\times 3$) & \textbf{38,469,632} & $r = 32$, $\alpha = 32.0$, dropout 0.0 on all 231 linear layers (196 Talker + 35 CP) \\
\us Speaker tags (\code{voices}) & \textbf{4,096} & Two 2,048-d FP32 vectors (\code{spero-f1}, \code{spero-m1}; 16.7\,KB) \\
\us Total shipped weights & \textbf{115,412,992} & 1,388 FP32 tensors, 461.82\,MB (\code{anchor} + \code{spero-f1} + \code{spero-m1} + \code{voices}) \\
\botrl
\end{tabularx}
\end{table}

We place rank-32 LoRA adapters \citep{hu2021lora} ($r = 32$, scaling $\alpha = 32.0$, dropout $0.0$) on every linear projection across both modules: all $28 \times 7 = 196$ projections in the Talker (\code{q\_proj}, \code{k\_proj}, \code{v\_proj}, \code{o\_proj}, \code{gate\_proj}, \code{up\_proj}, \code{down\_proj}) plus all $5 \times 7 = 35$ projections in the Code Predictor—231 modules and 462 FP32 weight tensors totaling \textbf{38,469,632 parameters} (153.9\,MB per \code{.safetensors} file). Including the Code Predictor inside the LoRA surface is essential for timbre lock, since codebooks 1--15 carry vocal tract resonance and breath texture.

\subsection{Voice-Lock v0: self-distillation from ICL to x-vector mode}
\label{sec:model-v0}

Our licensed recordings provided 37.1\,minutes of clean real training audio for \code{spero-f1} and 34.1\,minutes for \code{spero-m1}—ample to capture voice timbre, yet far too short to cover diverse English text without overfitting to recording-session topics and phrasing. In \textbf{Voice-Lock v0}, we bridged that gap via self-distillation: using the frozen base model in ICL continuation mode with each voice's real reference clips, we synthesized and defect-filtered 3,420 clean teacher takes (8.97\,h) for \code{spero-f1} and 3,003 clean teacher takes (7.03\,h) for \code{spero-m1}, then jointly fine-tuned the shared rank-32 LoRA adapter and the two 2,048-d speaker tags on the real-plus-teacher mix in x-vector mode (\textbf{$\approx 6$ A100-hours}, EMA checkpoint at step~1,000).

On short held-out tests (600 clips/voice), \code{v0} cleared every single-utterance bar:
\begin{itemize}
\item \textbf{\code{spero-f1}:} Held-out real ECAPA cosine jumped from 0.674 (base x-vector) and 0.836 (base ICL) to \textbf{0.847}, at \textbf{0/600} hard defects and \textbf{0.36\%} WER.
\item \textbf{\code{spero-m1}:} Held-out real ECAPA cosine jumped from 0.533 (base x-vector) and 0.566 (base ICL) to \textbf{0.681}, at \textbf{2/600} hard defects and \textbf{0.92\%} WER.
\end{itemize}

\subsection{Voice-Lock v3: 110.1 L40S-hours and the supervised Pareto wall}
\label{sec:model-v3}

Deploying \code{v0} onto 20--40\,s long passages exposed the defect isolated in Section~\ref{sec:bakeoff-fade}: median long-chunk loudness fade (\code{fall\_db}) reached \textbf{10.52\,dB} on \code{spero-f1} (with 52 of 60 passages exhibiting $\ge 16$\,dB steps across chunk boundaries) and \textbf{6.69\,dB} on \code{spero-m1} (33 of 60 passages $\ge 16$\,dB). We launched \textbf{Voice-Lock v3} to cure long-chunk fade directly in supervised fine-tuning—testing whether flat-level long teacher passages, multi-chunk stitching, stronger KL regularization, lower learning rates, and loudness-leveled teacher audio could pull fade below 3.0\,dB while keeping held-out real ECAPA cosine at or above 0.8514 (\code{f1}) and 0.6741 (\code{m1}).

Across three full experimental rounds totaling \textbf{110.1 L40S-hours} and 11 trained SFT arms (plus one dropped arm), \textbf{0 of 11 arms met both targets}. Figure~\ref{fig:pareto} plots every round's checkpoints in the fade-versus-ECAPA plane. Every supervised recipe that reduced long-chunk fade slid straight down the same linear trade-off frontier, costing roughly \textbf{$+3$\,dB of fade for every $+0.03$ of speaker cosine}:

\begin{figure}[t]
\widefig{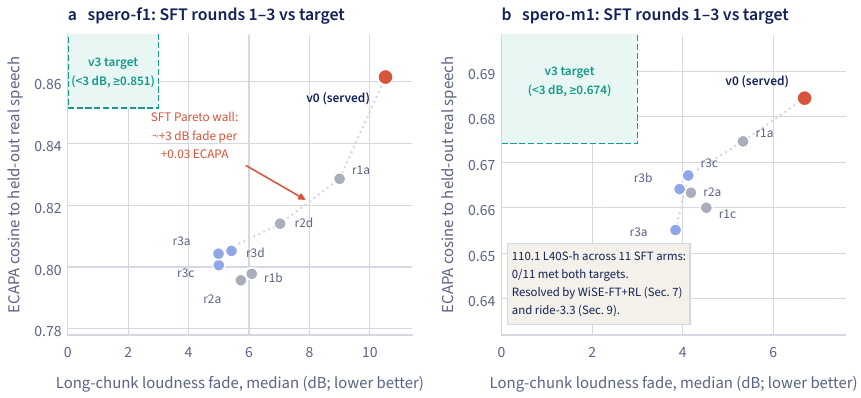}
\caption{\textbf{Voice-Lock v3 supervised fine-tuning hits a hard fade-versus-identity Pareto wall.} Across 11 SFT arms (110.1 L40S-hours), no checkpoint enters the shaded green target box ($<3.0$\,dB long-chunk fade and $\ge 0.851$ / $\ge 0.674$ held-out real ECAPA). Tightening SFT regularization or shortening LoRA travel cuts fade at a fixed slope of roughly $+3$\,dB per $+0.03$ ECAPA, reaching at best 4.99\,dB (\code{r3a}, ECAPA 0.804) on \code{spero-f1} and 3.84\,dB (\code{r3a}, ECAPA 0.655) on \code{spero-m1}.}
\label{fig:pareto}
\end{figure}

\begin{itemize}
\item On \textbf{\code{spero-f1}}, \code{v0} sat at 10.52\,dB fade and 0.8614 ECAPA on the v3 probe. Round~1 (\code{r1a}: 9.00\,dB / 0.8285; \code{r1b}: 6.09\,dB / 0.7978), Round~2 (\code{r2d}: 7.03\,dB / 0.8140; \code{r2a}: 5.73\,dB / 0.7957), and Round~3 (\code{r3d}: 5.42\,dB / 0.8052; \code{r3c}: 5.00\,dB / 0.8006; \code{r3a}: \textbf{4.99\,dB / 0.8043}) never broke below 4.99\,dB and surrendered up to 0.066 ECAPA.
\item On \textbf{\code{spero-m1}}, \code{v0} sat at 6.69\,dB fade and 0.6841 ECAPA. Progressing through \code{r1a} (5.33\,dB / 0.6746), \code{r1c} (4.52\,dB / 0.6600), \code{r2a} (4.18\,dB / 0.6633), \code{r3c} (4.12\,dB / 0.6671), \code{r3b} (3.93\,dB / 0.6641), and \code{r3a} (\textbf{3.84\,dB / 0.6551}) traced the identical wall.
\item \textbf{Why pre-leveling teacher waveforms failed.} A twelfth arm tried flattening teacher loudness via gain riding \emph{before} codec tokenization. Running the 12.5\,Hz encoder on gain-ridden waveforms changed \textbf{80.2\%} of discrete tokens across codebooks 0--15 and caused \textbf{10 of 50} clips to fail acoustic codec checks, so we dropped the arm before training. Because RVQ couples loudness envelope tightly to prosodic and vocal-effort tokens, token-level cross-entropy SFT cannot distinguish \emph{``keep the speaker's timbre''} from \emph{``copy the speaker's breath-group loudness decline.''}
\end{itemize}

\begin{lesson}
\textbf{Lesson 3 — SFT couples what you want to keep with what you want to remove.} Cross-entropy training on teacher audio increases likelihood on all tokens equally—locking both the speaker's vocal tract and the speaker's loudness decay. Breaking that coupling requires separating the two axes: an anchor weight-space interpolation that recovers base stability, followed by sequence-level reinforcement learning that explicitly penalizes loudness decay and word errors while gating speaker cosine with a hinge (Section~\ref{sec:posttraining}).
\end{lesson}

% Section 7: Zero-MOS RL post-training (WiSE-FT anchor, forensic+prosody rewards, DPO vs Dr. GRPO, decoupling, 112-prompt eval).

\section{Zero-MOS post-training over a WiSE-FT anchor}
\label{sec:posttraining}

\standfirst{Scaling the \code{v0} LoRA by $\alpha = 0.50$ broke the supervised fade wall in zero GPU-hours. Stacking 6.65 H100-hours of zero-MOS preference optimization—5-step anchored DPO on \code{spero-f1} and 60-step online Dr.\ GRPO on \code{spero-m1}—cut single-pass hard defects by 35--47\%, Whisper WER by 32--36\%, and severe seam steps by 54--62\%.}

Voice-Lock v3 proved that token-level SFT trades speaker identity against long-passage stability along a fixed frontier. To move off that frontier, we designed a two-stage post-training stack built entirely without learned MOS models: (1) a zero-training Weight-Space Ensembling (WiSE-FT; \citealp{wortsman2022wiseft}) anchor that halves LoRA fade while doubling as a zero-VRAM KL reference, and (2) sequence-level reinforcement learning driven solely by deterministic acoustic forensics, hinged speaker verification, dual-ASR word error rate, and physical prosody metrics.

\subsection{Zero-training WiSE-FT anchor ($\alpha = 0.50$)}
\label{sec:post-wiseft}

Because \code{v0} is a pure low-rank residual $\Delta W_{\text{v0}} = B_{\text{v0}} A_{\text{v0}}$ over the frozen base $W_0$, interpolating between the base model ($\alpha = 0$) and \code{v0} ($\alpha = 1$) requires only multiplying every \code{lora\_B} tensor by $\alpha \in [0, 1]$ while leaving the 2,048-d speaker tags unscaled:
\begin{equation}
\label{eq:wiseft}
W_{\text{anchor}}(\alpha) \;=\; W_0 + \alpha \, \Delta W_{\text{v0}}, \qquad \alpha \in \{0.00,\, 0.50,\, 0.75,\, 1.00\}.
\end{equation}

\begin{figure}[t]
\widefig{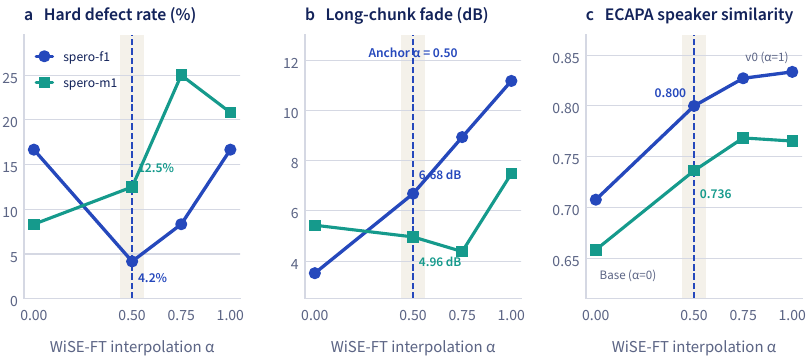}
\caption{\textbf{Zero-training WiSE-FT interpolation ($\alpha = 0.50$) cuts \code{v0} fade and defects before any RL step.} Sweeping $\alpha \in \{0.00, 0.50, 0.75, 1.00\}$ on the 24-prompt diagnostic probe shows a sharp concave basin at $\alpha = 0.50$: \code{spero-f1} hard defects drop from 16.67\% to 4.17\% and fade from 11.17 to 6.68\,dB while retaining 0.800 ECAPA; \code{spero-m1} drops hard defects from 20.83\% to 12.50\% and fade from 7.48 to 4.96\,dB at 0.736 ECAPA.}
\label{fig:wiseft}
\end{figure}

Figure~\ref{fig:wiseft} plots the 24-prompt diagnostic sweep from \code{phase1\_report.json} across $\alpha$. Moving from $\alpha = 1.00$ (\code{v0}) to $\alpha = 0.50$ yielded an immediate non-linear improvement with zero gradient steps:
\begin{itemize}
\item On \textbf{\code{spero-f1}}, hard defects fell fourfold from \textbf{16.67\% to 4.17\%}, clean rate rose from 54.17\% to 58.33\%, long-chunk fade dropped from \textbf{11.17 to 6.68\,dB}, severe $\ge 16$\,dB seam steps fell from \textbf{16.67\% to 0.00\%}, and Parakeet WER more than halved from \textbf{3.77\% to 1.57\%}, while ECAPA cosine retained \textbf{0.8000} (vs.\ 0.8336 at $\alpha = 1.00$ and 0.7076 at $\alpha = 0.00$).
\item On \textbf{\code{spero-m1}}, hard defects dropped from \textbf{20.83\% to 12.50\%}, long-chunk fade dropped from \textbf{7.48 to 4.96\,dB}, and Parakeet WER moved from 3.72\% to 3.24\%, retaining \textbf{0.7362} ECAPA (vs.\ 0.7654 at $\alpha = 1.00$ and 0.6582 at $\alpha = 0.00$; clean rate 58.33\% to 50.00\%, steps flat at 12.50\%).
\end{itemize}

Merging $W_{\text{anchor}}(0.50)$ into the base weights and attaching a fresh zero-initialized rank-32 LoRA $\Delta W_{\text{rl}}$ gives a \textbf{zero-VRAM KL reference}: calling \longcode{model.base_policy()} temporarily disables $\Delta W_{\text{rl}}$ to evaluate exact reference log-probabilities $\log \pi_{\text{ref}}(y \mid x)$ in place, avoiding a second 1.7B model copy in HBM.

Before launching RL, we also ran two fast Phase~1 probes to prune dead-end steering ideas. First, a ridge probe predicting voiced $F_0$ from codebook-0 hidden states over 5,845 voiced frames (1,169 validation frames) peaked at $R^2 = 0.0284$ (Pearson $r = 0.2365$, MAE $1.72$\,semitones), showing pitch is not linearly localized in codebook~0. Second, prosody PMI contrastive decoding ($\gamma \in \{0.00, 0.15, 0.25, 0.35\}$, $n = 12$) degraded clean rate from 91.7\% down to 75.0\% and raised fade from 1.23 to 3.64\,dB, so we discarded decoding-time contrast.

\subsection{Zero-MOS physical and forensic reward function}
\label{sec:post-reward}

Every RL rollout is scored by a deterministic reward module guarded by an explicit runtime assertion (\code{assert\_zero\_mos}) that verifies no learned MOS checkpoint is imported or loaded. For a synthesized waveform $y$ rendered from text $x$ in target voice $v$, the total scalar reward sums a forensic reliability term and a bounded physical prosody term:
\begin{equation}
\label{eq:reward-total}
R_{\text{total}}(y, x, v) \;=\; R_{\text{forensic}}(y, x, v) \;+\; R_{\text{prosody}}(y, x).
\end{equation}

The forensic component penalizes verified acoustic defects, transcription errors, identity drift, timbre shift, fade, seam jumps, and prosodic flattening, while rewarding clean clips:
\begin{align}
\label{eq:reward-forensic}
R_{\text{forensic}} \;=\;
&\; -4.0\,\mathbb{I}[\text{catastrophe}]
  \;-\; \mathbb{I}[\text{hard}]\Bigl(1.5 + 0.4 \sum_{k \in \mathcal{H}} s_k\Bigr)
  \;-\; 2.5\,\mathbb{I}[c_{\text{ecapa}} < 0.60] \nonumber\\
&\; -2.0\,\text{WER}_{\text{dual}}(y, x)
  \;-\; 2.5\,\max\!\bigl(0,\, \tau_v - c_{\text{ecapa}}\bigr)
  \;-\; 0.45\,z_{\text{timbre}} \nonumber\\
&\; -0.18\,\max\!\bigl(0,\, \text{fall}_{\text{dB}} - \phi_v\bigr)
  \;-\; 0.60\,\mathbb{I}[\text{step}_{\max} \ge 16\,\text{dB}] \nonumber\\
&\; -R_{\text{anti-flat}}(F_{0,\text{rng}},\, r_{\text{spc}})
  \;+\; 0.40\,\mathbb{I}[\text{clean}].
\end{align}
Here $s_k$ sums the severities of triggered hard \code{D-sel} flags $\mathcal{H}$; $\text{WER}_{\text{dual}}$ is the weighted average WER across our dual-ASR verifier (combining primary transcription with Parakeet TDT \code{0.6B-v2} \citealp{xu2023tdt,rekesh2023fastconformer} so neither recognizer can be gamed alone); $c_{\text{ecapa}}$ is the ECAPA-TDNN cosine to voice $v$'s reference centroid with a one-sided hinge at $\tau_v = 0.81$ (\code{spero-f1}) and $0.75$ (\code{spero-m1}) so identity is protected without rewarding over-locked timbre; $z_{\text{timbre}}$ is the 11-band spectral RMS $z$-score; $\phi_v = 2.0$\,dB (\code{f1}) and $2.5$\,dB (\code{m1}) hinge long-passage fade; and $R_{\text{anti-flat}}$ penalizes monotone pitch ($F_0$ range outside $[4, 24]$\,semitones) or abnormal pace (outside $[0.048, 0.115]$\,s/char). The prosody bonus maps the closed-form physical naturalness score $S_{\text{nat}} \in [0,1]$ (defined in Section~\ref{sec:inf-prosody}) through a bounded linear ramp:
\begin{equation}
\label{eq:reward-prosody}
R_{\text{prosody}}(y, x) \;=\; \operatorname{clip}\!\Bigl((S_{\text{nat}}(y, x) - 0.75)\cdot 0.70,\; -0.35,\; +0.35\Bigr).
\end{equation}
Capping $R_{\text{prosody}}$ at $\pm 0.35$ prevents prosody shaping from ever overriding a word drop, stray voice, or hard acoustic defect.

\subsection{Rollout mining, anchored DPO, and online Dr.\ GRPO with Twist-1}
\label{sec:post-algos}

To prevent train-test contamination, we constructed a 64-prompt training pool strictly decontaminated against our 112-prompt held-out evaluation suite (\code{dev-short}, \code{dev-long}, \code{dev-passages}) and against our production quality gate. For each voice, we drew $G = 6$ rollouts per prompt from the $\alpha = 0.50$ anchor (384 takes/voice) and mined preference pairs $(y^+, y^-)$ satisfying $R_{\text{total}}(y^+) - R_{\text{total}}(y^-) \ge 0.35$, yielding exactly \textbf{46 high-margin pairs per voice}.

On top of the merged $\alpha = 0.50$ anchor, we evaluated two complementary preference-optimization algorithms—anchored offline DPO \citep{rafailov2023dpo} and triple-anchored online Dr.\ GRPO \citep{shao2024deepseekmath,liu2025drgrpo}—plus a winner-replay extension (\emph{Twist-1}) that maintains a rolling bank of high-reward trajectories:

\paragraph{Anchored Offline DPO (shipped for \code{spero-f1}).}
Using sequence-level codebook-0 log-likelihood ratios $\Delta_\theta(y) = \log \pi_\theta(y \mid x) - \log \pi_{\text{ref}}(y \mid x)$, our anchored DPO objective pairs the standard Bradley-Terry margin with a positive-trajectory SFT term, reverse KL, and explicit $L_2$ regularization on the new LoRA delta:
\begin{align}
\label{eq:dpo}
\mathcal{L}_{\text{DPO}}(\theta) \;=\;
&\; -\log \sigma\!\Bigl(\beta_{\text{dpo}}\bigl[\Delta_\theta(y^+) - \Delta_\theta(y^-)\bigr]\Bigr)
  \;-\; \lambda_{\text{pos}}\,\frac{1}{|y^+|}\log \pi_\theta(y^+ \mid x) \nonumber\\
&\; +\; \beta_{\text{kl}}\,\mathrm{KL}\!\bigl(\pi_\theta \,\|\, \pi_{\text{ref}}\bigr)
  \;+\; \lambda_{L2}\,\|\Delta W_{\text{rl}}\|_2^2,
\end{align}
with $\beta_{\text{dpo}} = 2.0$, $\lambda_{\text{pos}} = 0.02$, $\beta_{\text{kl}} = 0.05$, $\lambda_{L2} = 0.05$, and learning rate $1.5 \times 10^{-5}$.

\paragraph{Triple-Anchored Online Dr.\ GRPO + Twist-1 (shipped for \code{spero-m1}).}
At each online step, the current policy $\pi_{\theta_{\text{old}}}$ generates $G = 6$ live rollouts $\{y_i\}_{i=1}^G$ for a prompt $x$ and computes unnormalized zero-mean group advantages (following Dr.\ GRPO's removal of standard-deviation division and length bias; \citealp{liu2025drgrpo}):
\begin{equation}
\label{eq:grpo-adv}
A_i \;=\; R_i - \frac{1}{G}\sum_{j=1}^G R_j, \qquad r_{i,t}(\theta) \;=\; \frac{\pi_\theta(c_{i,t,0} \mid x, c_{i,<t})}{\pi_{\theta_{\text{old}}}(c_{i,t,0} \mid x, c_{i,<t})}.
\end{equation}
The triple-anchored objective combines clipped surrogate policy improvement, reverse KL to the WiSE-FT anchor, LoRA $L_2$ anchoring, and \emph{Twist-1} positive-winner replay over the best trajectories banked during training (with capped positive advantage $A_{\text{win}} = 0.40 \cdot \min(\max(A_{\text{raw}}, 0), 2.0)$):
\begin{align}
\label{eq:grpo-loss}
\mathcal{L}_{\text{GRPO}}(\theta) \;=\;
&\; -\frac{1}{G}\sum_{i=1}^G \frac{1}{L_{\max}}\sum_{t=1}^{|y_i|}
    \min\!\Bigl(r_{i,t}(\theta) A_i,\; \operatorname{clip}\!\bigl(r_{i,t}(\theta), 1-\varepsilon, 1+\varepsilon\bigr) A_i\Bigr) \nonumber\\
&\; +\; \beta_{\text{kl}}\,\mathrm{KL}\!\bigl(\pi_\theta \,\|\, \pi_{\text{ref}}\bigr)
  \;+\; \lambda_{L2}\,\|\Delta W_{\text{rl}}\|_2^2
  \;+\; \mathcal{L}_{\text{Twist1}}(\theta),
\end{align}
with $\varepsilon = 0.20$, $\beta_{\text{kl}} = 0.05$, $\lambda_{L2} = 0.05$, and learning rate $1.0 \times 10^{-5}$.

\paragraph{Why \code{spero-f1} ships DPO and \code{spero-m1} ships GRPO.}
The two voices behaved differently under offline versus online updates, and our stratified 36-prompt sweep plus 112-prompt tiebreak picked each voice's winner strictly on held-out metrics rather than forcing algorithmic uniformity. The entire campaign—Phase~1 probes, rollout mining, DPO, GRPO, WiSE-FT soups, and verification—completed in \textbf{6.65 H100-hours}:
\begin{itemize}
\item On \textbf{\code{spero-f1}}, 5 steps of anchored DPO cut 36-prompt hard defects in half (\textbf{16.67\% $\to$ 8.33\%}), halved severe $\ge 16$\,dB steps (\textbf{11.11\% $\to$ 5.56\%}), and raised yes/no question rise from $+2.33$ to $+3.10$\,semitones. Online GRPO tripped our pre-fix \code{EntropyMonitor} floor (0.60\,nats) at step~17 on the sharper female token distribution, and blending GRPO back at $\alpha \in \{0.35, 0.65\}$ raised hard defects to 22.2\% and 16.7\%. DPO won cleanly.
\item On \textbf{\code{spero-m1}}, 30 steps of offline DPO overfit the 46 mined pairs (Parakeet WER degraded from 2.99\% on the anchor to 4.30\%, clean rate dropped from 55.6\% to 41.7\%). By contrast, 60 steps of online Dr.\ GRPO + Twist-1 (75 banked winners) stayed stable, beat DPO across the 36-prompt sweep, and then decisively beat \emph{both} \code{v0} and the $\alpha = 0.50$ anchor on the full 112-prompt tiebreak (cutting hard defects from 9.82\% anchor to 7.14\%, cutting severe steps from 9.82\% to 5.36\%, and flipping yes/no question rise from $-2.97$ to $+4.37$\,semitones).
\end{itemize}

\subsection{112-prompt held-out verification (raw single pass, before best-of-6)}
\label{sec:post-eval}

\begin{figure}[t]
\widefig{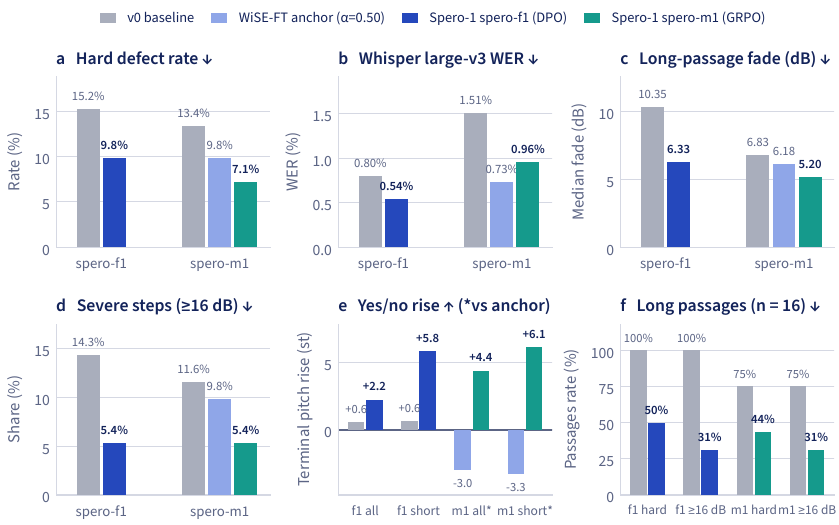}
\caption{\textbf{Six-panel 112-prompt held-out verification of Spero-1 zero-MOS post-training (raw single-pass).} On both voices, DPO (\code{spero-f1}) and online Dr.\ GRPO (\code{spero-m1}) slash hard defect rates, Whisper and Parakeet WER, long-passage loudness fade, and severe $\ge 16$\,dB seam steps while turning flat or falling yes/no questions into clear rising terminal intonation ($+2.23$ and $+4.37$\,semitones overall; $+5.81$ and $+6.11$\,semitones on short prompts).}
\label{fig:rl-eval}
\end{figure}

Table~\ref{tab:rl112} and Figure~\ref{fig:rl-eval} report the complete 112-prompt held-out evaluation (\code{dev-short} $n{=}64$, \code{dev-long} $n{=}32$, \code{dev-passages} $n{=}16$) evaluated as \emph{raw single-pass outputs}—no 6-take search, no \code{D-sel} retry, and no join gain rider—so the deltas isolate the post-trained weights alone.

\begin{table}[t]
\centering
\caption{\textbf{112-prompt held-out post-training verification (64 short + 32 long + 16 passages; raw single-pass, before best-of-6 or gain riding).} Both shipped adapters beat the \code{v0} baseline across hard defects, dual-ASR WER, long-passage fade, severe seam steps, prosody naturalness, and yes/no question rise, trading 0.033--0.037 ECAPA cosine (well above the 0.60 guard) to exit the SFT fade wall.}
\label{tab:rl112}
\tabfont
\begin{tabularx}{\textwidth}{@{}L@{\hspace{4pt}} R{15.5mm}@{\hspace{4pt}} R{15.5mm}@{\hspace{4pt}} R{15.5mm}@{\hspace{4pt}} R{15.5mm}@{\hspace{4pt}} R{15.5mm}@{}}
\toprl
\thd{Metric (112 held-out prompts)} & \thd{\code{f1} v0} & \thd{\code{f1} DPO} & \thd{\code{m1} v0} & \thd{\code{m1} Anchor} & \thd{\code{m1} GRPO} \\
\midrule
Hard defect rate\,\%~$\downarrow$ & 15.18 & \textbf{9.82} & 13.39 & 9.82 & \textbf{7.14} \\
\quad Relative change vs.\ v0 & --- & $-35.3\%$ & --- & $-26.7\%$ & \textbf{$-46.7\%$} \\
Clean rate\,\%~$\uparrow$ & \textbf{61.61} & 60.71 & 47.32 & 52.68 & \textbf{55.36} \\
Whisper \code{large-v3} WER\,\%~$\downarrow$ & 0.80 & \textbf{0.54} & 1.51 & \textbf{0.73} & 0.96 \\
Parakeet TDT \code{0.6B-v2} WER\,\%~$\downarrow$ & 2.81 & \textbf{1.93} & 3.90 & \textbf{3.19} & 3.25 \\
Long fade (\code{fall\_db}), dB~$\downarrow$ & 10.35 & \textbf{6.33} & 6.83 & 6.18 & \textbf{5.20} \\
Severe steps ($\ge 16$\,dB)\,\%~$\downarrow$ & 14.29 & \textbf{5.36} & 11.61 & 9.82 & \textbf{5.36} \\
\quad Passages ($\ge 16$\,dB, $n{=}16$)\,\% & 100.0 & \textbf{31.3} & 75.0 & 62.5 & \textbf{31.3} \\
Prosody naturalness ($S_{\text{nat}}$)~$\uparrow$ & 0.8225 & \textbf{0.8358} & ---$^\dagger$ & 0.8494 & \textbf{0.8601} \\
Yes/no rise (all / short), st~$\uparrow$ & $+0.58 / +0.63$ & \textbf{$+2.23 / +5.81$} & ---$^\dagger$ & $-2.97 / -3.27$ & \textbf{$+4.37 / +6.11$} \\
Mid-phrase stalls / clip~$\downarrow$ & 1.90 & \textbf{1.38} & ---$^\dagger$ & \textbf{1.17} & 1.19 \\
ECAPA cosine (mean / min) & 0.830 / 0.716 & 0.797 / 0.688 & 0.773 / 0.672 & 0.738 / 0.644 & 0.736 / 0.611 \\
\botrl
\end{tabularx}
\par\vspace{0.3em}{\sffamily\scriptsize\color{muted}$^\dagger$The earlier \code{spero-m1} \code{v0} 112-prompt log preceded the Phase~2 physical prosody scorer instrumentation; prosody deltas for \code{spero-m1} are therefore measured strictly against its $\alpha = 0.50$ WiSE-FT anchor on the exact same 112 prompts.}
\end{table}

Every headline failure mode moved substantially in the right direction. On the hardest 16 multi-paragraph \code{dev-passages} prompts, severe $\ge 16$\,dB seam steps fell from 100.0\% (16/16) to 31.3\% (5/16) on \code{spero-f1} and from 75.0\% (12/16) to 31.3\% (5/16) on \code{spero-m1} even before chunking or gain riding. Short-prompt hard defects dropped to 0.0\% (0/64) on both voices. Mid-phrase stalls on \code{spero-f1} fell 27.2\% (1.90 to 1.38/clip), and yes/no terminal intonation switched from flat or falling ($+0.58$\,st on \code{f1} \code{v0}, $-2.97$\,st on \code{m1} anchor) to distinct human-like rises ($+2.23$\,st / $+5.81$\,st short on \code{f1}; $+4.37$\,st / $+6.11$\,st short on \code{m1}). As expected from starting at $\alpha = 0.50$, mean ECAPA cosine sits 0.033--0.037 lower than \code{v0} (0.797 and 0.736), with zero clips across all 224 renders ever approaching the 0.60 speaker-stray boundary (minima 0.688 and 0.611).

\subsection{Zero-VRAM switching, base decoupling, and Phase 3 negative ablations}
\label{sec:post-switching}

\paragraph{Zero-VRAM CUDA-graph-safe voice switching.}
Serving two separately post-trained voices (\code{anchor} + \code{spero-f1} vs.\ \code{anchor} + \code{spero-m1}) through CUDA graphs creates a classic memory-address problem: loading LoRA layers dynamically breaks captured CUDA graphs or doubles GPU VRAM. Spero-1 solves this by pre-merging $W_v = W_0 + \Delta W_{\text{anchor}} + \Delta W_v$ in FP32 on CPU at startup and caching compact BF16 weight snapshots in host RAM. Switching between \code{spero-f1} and \code{spero-m1} performs in-place GPU \code{.copy\_()} updates into the exact existing tensor addresses followed by \code{FusedStack.refresh()}, preserving every CUDA graph pointer at \textbf{0.00\,GB extra VRAM}.

\paragraph{Decoupling non-house voices onto the pristine base.}
During Phase~1 we discovered that our earlier server had been routing non-house voices through the US voice-lock LoRA adapter by mistake. Decoupling those voices back onto the untouched base weights ($W_0$, zero LoRA) immediately lifted clean rates on 4 held-out UK VCTK voices ($n = 48$) from \textbf{52.08\% to 64.58\%} (cutting Parakeet WER from 0.49\% to 0.00\%) and on 4 internal synthetic US voices ($n = 48$) from \textbf{83.33\% to 87.50\%} (Parakeet WER 0.88\% to 0.00\%).

\paragraph{Phase 3 negative ablations.}
We tested two further Phase~3 adapters and rejected both before release (\code{phase3\_report.json}):
\begin{enumerate}
\item \emph{UK accent LoRA (Stage 3b):} Fine-tuning a rank-32 LoRA for 120 steps on 473 consensus-clean VCTK England clips (28 train speakers, 4 held-out speakers \code{p232, p250, p258, p269}) collapsed pristine-base clean rate from 57.81\% down to \textbf{15.62\%} and spiked hard defects from 1.56\% to \textbf{23.44\%}.
\item \emph{Emilia + VCTK codec self-play DPO (Stage 3c):} Training 80 DPO steps on 72 cross-speaker preference pairs (48 Emilia conversational + 24 VCTK) degraded UK pristine-base clean rate from 57.81\% to \textbf{34.38\%}, raised hard defects from 1.56\% to \textbf{12.50\%}, and drove yes/no intonation to $-13.06$\,st. Blending this adapter onto \code{spero-m1} GRPO at $\alpha = 0.35$ (Stage~3e, $n = 15$) cut prosody naturalness from 0.9257 to 0.9033 and quadrupled mid-phrase stalls (0.133 to 0.533/clip), so it was discarded.
\end{enumerate}

\begin{lesson}
\textbf{Lesson 4 — One anchor plus short, voice-specific RL beats broad SFT.} Halving the \code{v0} LoRA via WiSE-FT gave us 80\% of the fade fix for free, and 6.65 H100-hours of zero-MOS RL—5 DPO steps for \code{f1}, 60 Dr.\ GRPO steps for \code{m1}—did the rest. General-purpose Phase~3 adapters trained on noisy external speakers hurt more than they helped; post-training works best when scoped tightly to each target voice's verified failure modes.
\end{lesson}

% Section 8: Deterministic English text normalizer and Slot-5 in-batch integration.

\section{Deterministic English text normalization and Slot-5 integration}
\label{sec:normalizer}

\standfirst{A 39-pass write-once normalizer cuts semiotic meaning errors from NeMo's 19.3\% to 3.4\% at 0.35\,ms median latency. Because a 19,648-render audio gate showed default-on normalization harms clean prose, we feed normalized text strictly into Slot~5 of our six-stream batch at zero extra forward-pass cost.}

English written text is full of semiotic tokens whose spoken forms depend on surrounding context: \code{\$142.50}, \code{Nov. 12th}, \code{3:15 PM}, \code{Apt. 4B}, \code{38.5\textdegree F}, \code{K9P-42}, and \code{(555) 234-5678}. Autoregressive neural TTS models like \code{Qwen3-TTS} read most ordinary prose fluently from raw text, yet still mispronounce dates, phone digit groups, currency decimals, and mixed alphanumeric codes. Conversely, aggressive rule-based front ends regularly mangle ordinary prose by expanding surnames into months or spelling capitalized foreign words letter by letter. Spero-1 resolves that tension with two components: a fast deterministic normalizer built for production English, and an in-batch \emph{Slot-5} serving policy discovered via an audio-level ablation.

\subsection{A 39-pass write-once architecture}
\label{sec:norm-arch}

Inspired by Kestrel \citep{ebden2015kestrel} and our Turkish normalizer in Antalia-2 Mini \citep{antalia2026mini}, Spero-1's English normalizer runs \textbf{39 ordered deterministic passes} for up to 4 rounds until reaching a fixed point. Across 73,114 test inputs, fixed-point convergence failed \textbf{0 of 73,114} times, and across 50,000+ stress, fuzz (1,524 inputs), and adversarial (270 inputs up to 2,000 characters) strings it raised \textbf{0 exceptions}. Four structural guards keep the rules composable:

\begin{enumerate}
\item \textbf{Write-once frozen mask.} Every pass writes its expanded span into a frozen mask so downstream passes never re-parse already normalized tokens (preventing cascades such as turning an expanded date or street address into a phone number or fraction).
\item \textbf{Markup anchor preservation.} SSML tags, HTML elements, and Markdown links/spans are anchored outside the rewrite stream before pass~1 and re-attached cleanly at the end; on the Round~2 exam's Markdown items (4/4), Spero-1 read all four cleanly while NeMo and WeText erred stylistically on every item.
\item \textbf{Lexicon and \code{web2} ordinary-word guard.} Acronyms and abbreviations check a 717-entry pronunciation lexicon (explicitly tagged \code{reviewed\_by\_native: false} in metadata to flag pending native-linguist sign-off) guarded by the 104,930-word public-domain BSD \code{web2} dictionary so ordinary capitalized words are not spelled out letter by letter.
\item \textbf{Optional Tier-1 span arbiter.} For offline or latency-tolerant workloads, an optional \code{SelectiveSpanArbiter} hook can adjudicate high-ambiguity spans (such as homographs or score-vs.-date slashes) without changing the zero-dependency CPU core.
\end{enumerate}

\subsection{Round 2 sealed benchmark against seven open normalizers}
\label{sec:norm-exam}

To evaluate text normalization without cherry-picking, we ran a hash-sealed second examination (\code{exam-2-2026-11-21}, commit \code{ac286eb}) across three strictly decontaminated suites checked against every development corpus file (dropping any sentence repeating a corpus string, sharing a 7-word run, or drawn from a previously sampled page): \textbf{Semiotic} ($n = 353$, weighted toward clinic, customer-service, and Round-1 weak classes), \textbf{Trap Prose} ($n = 880$, including 567 \emph{must-stay} sentences that must remain unchanged), and \textbf{Real Text} ($n = 902$ public-domain/CC0 sentences; dropping 36 same-site sentences leaves all metrics identical at 3.8\% WU / 86.6\% R+A).

Outputs from all systems—Spero (\code{ac286eb}), our prior baseline (\code{c0302a2}), \code{NeMo 1.2.0} \citep{zhang2021nemo,zhang2021nemotn}, \code{WeTextProcessing 1.3.0} \citep{zhang2022wetext}, \code{Kokoro-FastAPI}, \code{gruut 2.4.0}, \code{Tacotron}, \code{Coqui v0.28}, and pass-through \code{identity}—were deduplicated and scored blind on a four-code rubric: \textbf{WU} (Wrong, Unrecoverable meaning error), \textbf{WS} (Wrong, Stylistic), \textbf{UN} (Unnormalized where a reading was needed), and \textbf{R+A} (Right or Acceptable). Verdicts were assigned by LLM judges under a style-neutral brief, audited by a second judge on a 10\% sample (384/395 severity agreement, 97.2\%), double re-judged on every unrecoverable verdict of \code{ac286eb} (77/79 confirmed by majority of three), and spot-checked by the examiner (24/24 agreement).

\begin{table}[t]
\centering
\caption{\textbf{Round 2 sealed normalizer benchmark (\code{exam-2}, $n = 2{,}135$ sentences across 3 suites) and sequential CPU latency ($n = 2{,}246$ sentences).} WU = Wrong, Unrecoverable (\% $\downarrow$); R+A = Right or Acceptable (\% $\uparrow$); Must-stay FP = wrong changes among 567 sentences that must remain untouched (target 0).}
\label{tab:normalizer}
\tabfont
\begin{tabularx}{\textwidth}{@{}L R{14mm} R{14mm} R{14mm} R{14mm} R{14mm} R{15mm}@{}}
\toprl
\thd{System} & \thd{Sem.\ WU / R+A} & \thd{Trap WU / R+A} & \thd{Real WU / R+A} & \thd{Must-stay FP} & \thd{p50 / p99 ms} & \thd{Slowest ms} \\
\midrule
\us \textbf{Spero (\code{ac286eb})} & \textbf{3.4} / \textbf{89.0} & 3.5 / \textbf{94.7} & \textbf{3.8} / \textbf{86.6} & 3.2\% (18) & 0.35 / 1.6 & 12.7 \\
Spero baseline (\code{c0302a2}) & 5.9 / 83.0 & 6.1 / 91.8 & 7.1 / 83.8 & 6.2\% (35) & 0.27 / 1.2 & 11.6 \\
NeMo 1.2.0 (TTS recipe) & 19.3 / 47.0 & 3.4 / 85.5 & 10.5 / 72.1 & 3.9\% (22) & 8.50 / 49.7 & 86.3 \\
WeTextProcessing 1.3.0 & 19.8 / 39.7 & 5.6 / 85.0 & 6.0 / 69.1 & 3.2\% (18) & 2.50 / 14.9 & 31.7 \\
Kokoro-FastAPI & 17.8 / 22.1 & \textbf{3.3} / 78.5 & 8.4 / 60.4 & 2.5\% (14) & 0.16 / 1.0 & 3.3 \\
gruut 2.4.0 & 17.6 / 22.4 & 35.6 / 50.2 & 15.6 / 47.9 & 42.0\% (238) & 76.8 / 410 & 832.0 \\
Tacotron cleaners & 31.4 / 18.7 & 7.8 / 77.0 & 29.2 / 44.0 & 5.6\% (32) & 0.03 / 0.3 & 4.9 \\
Coqui v0.28 cleaners & 33.1 / 14.7 & 13.0 / 75.5 & 33.1 / 40.1 & \textbf{0.9\%} (5) & 0.10 / 0.6 & 12.5 \\
Pass-through (\code{identity}) & 0.0 / 1.7 & 0.0 / 64.4 & 0.0 / 0.1 & 0.0\% (0) & --- & --- \\
\botrl
\end{tabularx}
\end{table}

\begin{figure}[t]
\widefig{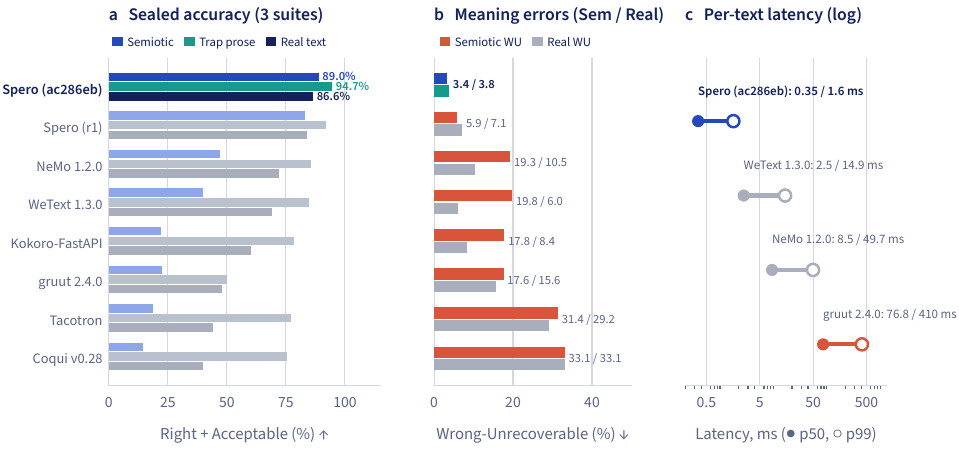}
\caption{\textbf{Spero's 39-pass normalizer leads every open English front end on semiotic and real text while running 24$\times$ faster than NeMo.} \textbf{a.} Sealed Right+Acceptable accuracy across Semiotic ($n{=}353$), Trap Prose ($n{=}880$), and Real Text ($n{=}902$). \textbf{b.} Meaning-changing Wrong-Unrecoverable (WU) error rates on Semiotic and Real text: Spero reaches 3.4\% / 3.8\% versus NeMo's 19.3\% / 10.5\% and WeText's 19.8\% / 6.0\%. \textbf{c.} Single-thread CPU latency (log scale): 0.35\,ms p50 / 1.6\,ms p99 versus NeMo's 8.5 / 49.7\,ms and gruut's 76.8 / 410\,ms.}
\label{fig:normalizer}
\end{figure}

Table~\ref{tab:normalizer} and Figure~\ref{fig:normalizer} show clear text-level gains alongside honest remaining defects:
\begin{itemize}
\item \textbf{Semiotic text (353 items):} Spero cut WU to \textbf{3.4\%} (95\% CI $[2.0, 5.8]$) and raised R+A to \textbf{89.0\%} ($[85.3, 91.8]$), beating \code{NeMo 1.2.0} (19.3\% WU, 47.0\% R+A; $+41.6$\,pp R+A vs.\ \code{nemo-default}), \code{WeText 1.3.0} (19.8\% / 39.7\%), and \code{gruut 2.4.0} (17.6\% / 22.4\%, $-14.2$\,pp WU).
\item \textbf{Real text (902 sentences):} Spero achieved \textbf{3.8\%} WU ($[2.7, 5.2]$) and \textbf{86.6\%} R+A ($[84.2, 88.7]$), improving $-2.2$\,pp WU over best competitor \code{WeText} (6.0\%) and $+14.5$\,pp R+A over \code{NeMo} (72.1\%).
\item \textbf{Trap prose and must-stay errors (880 / 567 sentences):} Spero lifted Trap R+A to \textbf{94.7\%} ($+9.2$\,pp over NeMo), yet tied conservative rivals on Trap WU (3.5\% vs.\ Kokoro 3.3\% and NeMo 3.4\%) and still misfired on \textbf{18 of 567 must-stay sentences (3.2\%)} against our target of zero—mostly capitalized ordinary/foreign words spelled out (17 trap errors) and surnames read as months or weekdays (7 trap errors). On real text, the 34 remaining WU errors cluster in footnote markers (6), phone/service digit groups (6), decimals inside model names (5), and citation dashes read as \emph{``to''} (5).
\item \textbf{Speed:} Median CPU latency is \textbf{0.35\,ms} (p99 1.6\,ms, slowest 12.7\,ms)—24$\times$ faster than NeMo (8.5\,ms p50, 49.7\,ms p99) and 7$\times$ faster than WeText (2.5 / 14.9\,ms). On 270 adversarial 2,000-character inputs, p99 rose to 54--58\,ms (slowest 68\,ms, versus 3,268\,ms for NeMo in Round~1), still safely bounded with zero crashes.
\end{itemize}

\subsection{Why default-on failed the 19,648-render audio gate—and how Slot-5 won}
\label{sec:norm-slot5}

A text exam cannot tell whether a neural TTS model actually benefits from pre-expanded strings, because the backbone itself already handles many numbers and abbreviations from context. Before turning the normalizer on globally, we ran a \textbf{19,648-render audio gate} comparing raw text against pre-normalized text across short prose, long passages, and pronunciation-heavy text (\code{dev-pron}):

\begin{itemize}
\item \textbf{Default-on failed.} Forcing normalized text onto every input degraded short \code{spero-f1} Whisper WER by \textbf{$+1.09$\,pp} and increased trailing-speech artifacts on \code{spero-m1}, because occasional normalizer misfires (such as expanding an ordinary abbreviation or altering punctuation cadence) hurt clean prose where raw \code{Qwen3-TTS} was already near 0\% WER.
\item \textbf{Opt-in ($\le 300$ chars) passed 34/34 clauses.} Enabling explicit \code{normalize=True} on short semiotic-heavy inputs gained \textbf{$+15.3\%$ to $+22.0\%$} accuracy on \code{dev-pron} without hurting prose, so we expose it as a clean API flag for fast single-take users.
\item \textbf{In-batch Slot-5 integration (shipped default).} In our default 6-stream serving batch (Section~\ref{sec:inf-sampling}), slots 0--4 decode raw user text while \textbf{Slot~5 decodes the deterministically normalized text in parallel inside the exact same CUDA graph call}—adding \textbf{0\,ms} of extra model forward time. Because \code{D-sel} checks all 6 takes against the spoken transcript and acoustic gates, clean prose naturally wins from slots 0--4 while semiotic strings like \code{\$142.50 on Nov. 12th at 3:15 PM in Apt. 4B} automatically win from Slot~5. On our Phase~1 6-stream probe (\code{probe\_1f\_hetero\_6stream}, $n = 16$), heterogeneous content-salted Slot-5 lifted clean rate from \textbf{87.5\% to 93.75\%} (15/16), cut primary-ASR WER from 0.07\% to 0.00\%, and raised minimum speaker cosine from 0.679 to 0.712 with zero voice strays ($<0.60$; secondary Parakeet WER moved from 1.64\% to 2.53\% on the 16-clip probe).
\end{itemize}

\begin{lesson}
\textbf{Lesson 5 — Let the verifier arbitrate raw versus normalized text in parallel.} Running a deterministic normalizer inside Slot~5 of an already-batched GPU decode turns a brittle binary frontend choice into a zero-latency parallel hedge: when the raw backbone misreads a currency code or phone number, Slot~5 rescues the utterance; when the normalizer over-expands a surname on trap prose, slots 0--4 win the \code{D-sel} vote.
\end{lesson}

% Section 9: Whole-passage chunking, 6-stream sampling, D-sel & identity guard, Zero-MOS Prosody Reranker, Join DSP.

\section{Defect-gated inference, physical prosody reranking, and join DSP}
\label{sec:inference}

\standfirst{Better weights alone are not enough for zero-defect production audio. Spero-1 wraps its 1.7B decoder in DP-balanced whole-passage chunking, heterogeneous six-stream sampling, a 27-check acoustic and dual-ASR gate, a closed-form physical prosody reranker, and a three-stage sealed DSP chain.}

Even after RL post-training slashes raw single-pass hard defects from 15.2\% / 13.4\% down to 9.8\% / 7.1\% (Section~\ref{sec:posttraining}), autoregressive 12.5\,Hz sampling over arbitrary user prose still carries a residual tail of skipped words, hesitations, loudness fade, or occasional speaker drift. In production, a single 7\% defect rate means one broken clip in every fourteen customer calls. Spero-1 pushes live hard defects down to \textbf{0 of 24} on our production gate through five deterministic stages executed around the GPU forward pass.

\subsection{Whole-passage DP chunking (Decision \#87)}
\label{sec:inf-chunking}

Early in development, we split long inputs at roughly 200 characters—a common heuristic borrowed from non-autoregressive TTS. That heuristic proved catastrophic for \code{Qwen3-TTS}: on 80 \code{dev-long} passages, 200-character chunking caused \textbf{21 of 80 passages} to suffer severe $\ge 16$\,dB loudness jumps across artificial joins and left \textbf{71 of 80} flagged. Raising the chunk budget to 600+ characters so whole multi-sentence blocks decode in one pass immediately eliminated \emph{all} severe steps (\textbf{0 of 80} $\ge 16$\,dB) and cut total flags from 71/80 to 24/80.

Production Spero-1 sets \code{SERVED\_SPOKEN\_BUDGET = 750} spoken characters per chunk (measured on normalized length so dense numbers do not overrun the 12.5\,Hz frame cap) and solves a two-pass dynamic program to split longer documents cleanly:
\begin{equation}
\label{eq:dp-chunk}
C_{\text{chunk}}(i, j) \;=\; \bigl(\ell_{ij} - \bar{\ell}\bigr)^2 \;+\; B(j) \;+\; 500{,}000\,\mathbb{I}[\ell_{ij} < 120],
\end{equation}
where $\ell_{ij}$ is the spoken length of candidate span $[i, j)$, $\bar{\ell}$ is the balanced target length across $K = \lceil L / 750 \rceil$ chunks, the orphan term prevents trailing micro-fragments shorter than 120 characters, and the boundary penalty $B(j)$ strictly ranks syntactic breaks: \textbf{0} at paragraph breaks, \textbf{2,000} at sentence endings, and \textbf{20,000} at clause punctuation. Every short or medium request under 750 spoken characters therefore synthesizes in a single unbroken pass with zero internal joins.

\subsection{Heterogeneous 6-stream sampling and content-salted PRNG}
\label{sec:inf-sampling}

Because a single BF16 GPU forward pass processes batch size $B = 6$ in nearly the same wall time as $B = 1$ (Section~\ref{sec:systems}), Spero-1 renders six parallel candidates per chunk in one fused pass using a heterogeneous temperature, nucleus, and repetition-penalty ladder across slots 0--5:
\begin{align}
\label{eq:6stream}
T &= (0.78,\, 0.84,\, 0.88,\, 0.90,\, 0.93,\, 0.95), \nonumber\\
\text{top-}p &= (0.94,\, 0.96,\, 0.98,\, 1.00,\, 0.98,\, 0.98), \nonumber\\
\text{rep} &= (1.06,\, 1.05,\, 1.05,\, 1.05,\, 1.05,\, 1.04), \qquad \text{top-}k = 50.
\end{align}
Slots 0--1 sample conservatively to anchor clean articulation on difficult names, slots 2--4 span natural expressive variance, and Slot~5 runs the deterministically normalized text (Section~\ref{sec:norm-slot5}). Rather than seeding every chunk from a static constant—which correlates failures across consecutive chunks—each slot draws its random seed from a \textbf{SHA-256 hash of \code{(text, voice, slot\_index)}}. Content salting preserves exact same-GPU reproducibility for identical inputs while decorrelating adjacent chunks within a document.

\subsection{Batched \code{D-sel} defect gating and \code{identity-guard-3}}
\label{sec:inf-dsel}

Each candidate waveform passes through \textbf{\code{D-sel}}, a 27-check acoustic and transcription gate comprising \textbf{22 hard-capable checks} (silence, WER/CER, skipped, inserted, and repeated words across Whisper and CTC, forced-alignment missing words, unexplained speech, long pauses, abnormal speaking rate, runaway tail speech, leading or trailing silence, clipping, digital-zero dropouts, and severe $\ge 16$\,dB level jumps) and \textbf{5 soft-only checks} (first-word mismatch, narrowband 7--12\,kHz whistles adapted from Antalia-2 Mini, low Whisper word probability, and 3-second opening or worst window loads); Appendix~\ref{app:checks} documents the full inventory. All rate and transcription bounds derive strictly from human US English speech measured on 2,000 LibriTTS-R clips (soft speaking rate $0.048$--$0.126$\,s/letter, hard $0.03$--$0.18$\,s/letter; soft WER/CER bounds $0.118$ / $0.054$ in \code{D-gate}), using \longcode{faster-whisper-large-v3} \citep{radford2022whisper,fasterwhisper} and \longcode{wav2vec2-large-960h-lv60-self} \citep{baevski2020wav2vec2} forced alignment.

Two serving optimizations make \code{D-sel} fast and safe in production:
\begin{itemize}
\item \textbf{Stop-at-first-clean equivalence (when prosody reranking is off) vs.\ batched Whisper.} Under earliest-clean mode, checking takes sequentially and halting at the first zero-flag candidate produced \textbf{350/350 identical reports} and \textbf{50/50 byte-identical WAVs} while cutting short-prompt check time from 2.15\,s to 0.67\,s. In Spero-1's default \code{quality="best"} pipeline, we batch all 6 candidates through CTranslate2 Whisper in parallel so the physical prosody reranker can pick the most natural clean take among all survivors.
\item \textbf{\code{identity-guard-3} speaker-stray blocker.} Rare autoregressive glitches can emit a completely different speaker's voice mid-batch. On every candidate with duration $\ge 4.0$\,s, we extract its 192-d \code{ECAPA-TDNN} embedding (8.7\,ms/take) and reject any clip whose cosine to the voice's reference centroid falls below \textbf{0.60}. Figure~\ref{fig:join-dsp}d shows the wide separation margin: across 2,012 ordinary house clips, the lowest clean cosine was \textbf{0.6073} (medians 0.918 on \code{f1}, 0.878 on \code{m1}), yielding \textbf{0/2,012 false positives}, whereas all 39 logged stray clips peaked at \textbf{0.4907}. Across our full stress suite (including internal synthetic voices), the guard caught 92 stray takes, passed 494/494 gate clauses, and left \textbf{0 strays} in served output.
\end{itemize}

\subsection{Closed-form Zero-MOS Physical Prosody Reranker ($S_{\text{nat}}$)}
\label{sec:inf-prosody}

When multiple takes in the 6-stream batch pass \code{D-sel} with zero hard defects, Spero-1 ranks all clean survivors with a deterministic, zero-MOS physical naturalness score $S_{\text{nat}} \in [0, 1]$ built strictly from forced word alignment (\code{wav2vec2}), 10\,ms \code{pyworld} $F_0$ contours \citep{morise2016world}, word-duration \code{nPVI} \citep{grabe2002npvi}, and voiced-RMS dynamics:
\begin{equation}
\label{eq:snat}
S_{\text{nat}}(y, x) \;=\; 0.30\,S_{\text{pause}} \;+\; 0.30\,S_{\text{int}} \;+\; 0.25\,S_{\text{rhythm}} \;+\; 0.15\,S_{\text{dyn}}.
\end{equation}
Define the flat-top band score $\beta(v; a, b, m) = \max\!\bigl(0,\, 1 - m\,\max(0, a - v, v - b)\bigr)$, which equals $1$ inside the natural human range $[a, b]$ and decays linearly outside at slope $m$. Each component is fully specified:

\begin{enumerate}
\item \textbf{Punctuation-aligned pause cadence ($S_{\text{pause}}$).} For aligned words with boundaries $t^{\text{start}}_k$ and $t^{\text{end}}_k$, we sort inter-word gaps $g_k = \max(0, t^{\text{start}}_{k+1} - t^{\text{end}}_k)$ into sentence breaks (\code{.?!}), clause breaks (comma, semicolon, colon, dash, ellipsis), and unpunctuated mid-phrase transitions. A mid-phrase gap $> 0.22$\,s counts as a stall ($N_{\text{stall}}$, max gap $g_{\max}$); sentence gaps outside $[0.14, 0.95]$\,s or clause gaps outside $[0.045, 0.65]$\,s count as rushed or overlong fractions $f_{\text{sent}}, f_{\text{clause}}$:
\begin{align}
\label{eq:spause}
S_{\text{pause}} \;=\; \operatorname{clip}_{[0,1]}\!\Bigl(1
  &- \min\!\bigl(0.55,\; 0.22\,N_{\text{stall}} + 0.45\max(0, g_{\max} - 0.28)\bigr) \nonumber\\
  &- 0.35\,f_{\text{sent}} - 0.20\bigl(1 - \beta(\tilde{g}_{\text{sent}}; 0.22, 0.70, 2.5)\bigr) \nonumber\\
  &- 0.25\,f_{\text{clause}} - 0.15\bigl(1 - \beta(\tilde{g}_{\text{clause}}; 0.09, 0.42, 3.0)\bigr)\Bigr).
\end{align}
\item \textbf{Toning and terminal intonation ($S_{\text{int}}$).} From voiced $F_0$ quantiles $p_5, p_{25}, p_{75}$, and $p_{95}$, we compute semitone range $F_{0,\text{rng}} = 12\log_2(p_{95}/p_5)$, interquartile span $F_{0,\text{iqr}} = 12\log_2(p_{75}/p_{25})$, and the terminal contour over the final 280\,ms of voiced speech:
\begin{align}
\label{eq:sint}
\Delta F_{0,\text{term}} &\;=\; 12\log_2\!\frac{\operatorname{med}(F_{0,\text{end}})}{\operatorname{med}(F_{0,\text{body}})}, \nonumber\\
S_{\text{expr}} &\;=\; 0.55\,\beta(F_{0,\text{iqr}}; 1.8, 6.2, 0.45) + 0.45\,\beta(F_{0,\text{rng}}; 4.8, 17.5, 0.18).
\end{align}
Then $S_{\text{int}} = 0.65\,S_{\text{expr}} + 0.35\,S_{\text{term}}$, where $S_{\text{term}}$ matches punctuation: yes/no auxiliary-led \code{?} questions reward rising pitch $\beta(\Delta F_{0,\text{term}}; +0.8, +7.5, 0.25)$, wh-questions accept $[-3.5, +6.0]$\,st ($m{=}0.20$), exclamations $[-2.5, +5.5]$\,st ($m{=}0.22$), and declarative periods $[-5.0, +1.2]$\,st ($m{=}0.28$, penalizing robotic uptalk).
\item \textbf{Stress-timed rhythm ($S_{\text{rhythm}}$).} Combines word-duration \code{nPVI} \citep{grabe2002npvi} $\frac{100}{M-1}\sum_{k=1}^{M-1} \frac{|d_k - d_{k+1}|}{(d_k + d_{k+1})/2}$ (natural English $[40, 82]$, $m{=}0.03$), speaking rate ($[0.055, 0.088]$\,s/char, $m{=}28$), and voiced ratio ($[0.50, 0.84]$, $m{=}4.0$) with weights $(0.40, 0.35, 0.25)$.
\item \textbf{Energy arc ($S_{\text{dyn}}$).} Combines loudness fade $\beta(\text{fall}_{\text{dB}}; -3.5, 2.8, 0.14)$ and max seam step $\beta(\text{step}_{\max}; 0.0, 9.5, 0.10)$ with weights $(0.65, 0.35)$.
\end{enumerate}

In our Phase~3e ablation on \code{spero-m1} GRPO ($n = 15$, \code{phase3\_report.json}), turning on prosody reranking over the exact same clean 6-stream survivors lifted mean $S_{\text{nat}}$ from \textbf{0.9212 to 0.9767}, raised pause score from 0.8620 to 0.9705, raised intonation score from 0.9124 to 0.9897, and drove both mid-phrase stalls (0.133 $\to$ \textbf{0.000}) and rushed breaks (0.067 $\to$ \textbf{0.000}) to zero while holding 100\% clean rate and 0.00\% dual-ASR WER. On the accompanying 10-pair listening pack (Stage~3f), mean $S_{\text{nat}}$ rose from 0.8545 to 0.9482 (pause score 0.6798 to 0.8995).

\subsection{Sealed three-stage Join DSP chain and telephony outputs}
\label{sec:inf-dsp}

\begin{figure}[t]
\widefig{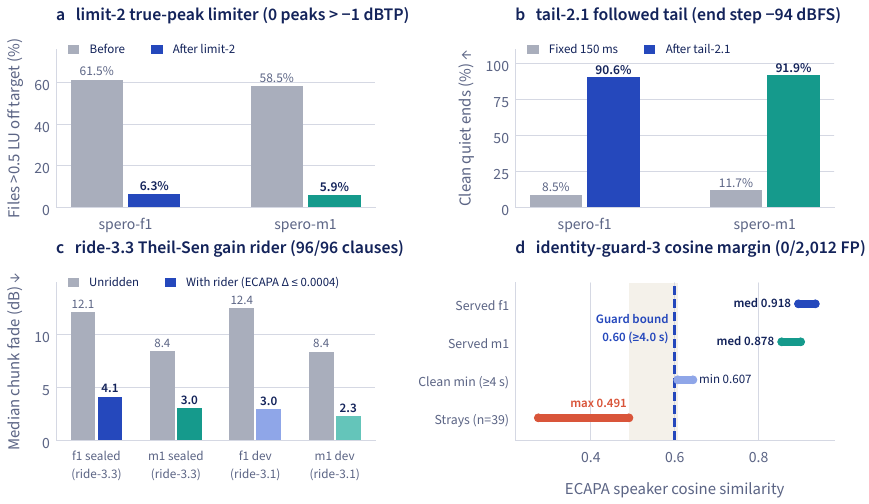}
\caption{\textbf{Sealed DSP gates eliminate clipping, abrupt clip endings, residual fade, and speaker strays without perturbing timbre.} \textbf{a.} \code{limit-2} cuts loudness overshoot ($>0.5$\,LU from $-20$\,LUFS) tenfold with zero peaks above $-1$\,dBTP. \textbf{b.} \code{tail-2.1} lifts clean quiet endings from 8.5--11.7\% to 90.6--91.9\% ($-94$\,dBFS end step). \textbf{c.} \code{ride-3.3} Theil-Sen gain riding cuts sealed long-chunk fade from 12.1 to 4.1\,dB (\code{f1}) and 8.4 to 3.0\,dB (\code{m1}) with ECAPA drift $\le 0.0004$. \textbf{d.} \code{identity-guard-3} separates all 39 stray clips ($\le 0.491$) from all 2,012 clean clips ($\ge 0.607$) at threshold 0.60.}
\label{fig:join-dsp}
\end{figure}

Every accepted chunk finishes with a deterministic signal-processing chain gated by five sealed suites (270 files per voice, totaling 450/450 passed clauses across \code{limit-2}, \code{tail-2.1}, \code{ride-3.3}, and \code{output-options-r3}, plus 494/494 on \code{identity-guard-3}). Table~\ref{tab:join} and Figure~\ref{fig:join-dsp} summarize the measured before-and-after effect of every stage:

\begin{table}[t]
\centering
\caption{\textbf{Sealed DSP and identity-guard gate outcomes across 270 files per voice (\code{spero-f1} / \code{spero-m1}).} Every stage cleared 100\% of its pre-registered clauses with zero degradation to speaker identity or intelligibility.}
\label{tab:join}
\tabfont
\begin{tabularx}{\textwidth}{@{}>{\raggedright\arraybackslash}p{30mm} R{14mm} L L@{}}
\toprl
\thd{Stage / Gate} & \thd{Clauses} & \thd{Before} & \thd{After (sealed gate)} \\
\midrule
\code{limit-2} (true-peak limiter) & 58 / 58 & 61.5\% / 58.5\% $>0.5$\,LU off $-20$\,LUFS & \textbf{6.3\% / 5.9\%}; 0 peaks $>-1.00$\,dBTP; 0\% release errors \\
\code{tail-2.1} (followed tail) & 82 / 82 & 8.5\% / 11.7\% clean quiet ends; $-66.2 / -75.0$\,dBFS step & \textbf{90.6\% / 91.9\%} quiet ends; \textbf{$-94.8 / -94.3$\,dBFS} median step \\
\code{ride-3.3} (Theil-Sen rider) & 96 / 96 & 12.07 / 8.40\,dB fade; 80\% / 40\% passage hard; 22 / 7 steps & \textbf{4.12 / 3.03\,dB} fade; \textbf{15\% / 20\%} hard; \textbf{3 / 3} steps; ECAPA $\Delta \le 0.0004$ \\
\code{identity-guard-3} & 494 / 494 & 92 stray takes across stress suite ($\le 0.491$ cos) & \textbf{0 strays} served; \textbf{0/2,012} house FP (min clean 0.607) \\
\code{output-options-r3} & 214 / 214 & Fixed 24\,kHz WAV only & \code{speed} 0.9--1.1, 8/16/24\,kHz \code{libsoxr}, PCM16, 14-bit $\mu$-law (0.2--0.6\,ms p99) \\
\botrl
\end{tabularx}
\end{table}

\begin{enumerate}
\item \textbf{\code{ride-3.3} Theil-Sen gain rider.} Even after RL cuts raw fade by 24--39\%, residual declination across 30--50\,s chunks can still create audible volume resets at chunk seams. Instead of an aggressive dynamic-range compressor that pumps breaths, \code{ride-3.3} fits a robust median slope across voiced syllable RMS windows using the Theil-Sen estimator \citep{sen1968estimates}, applies a smooth gain ramp bounded to $[+6, -9]$\,dB at at most $2$\,dB/s slew rate while preserving a natural $1.5$\,dB terminal residual declination (setting residual to 0\,dB in dev \code{ride-3.1} pushed fade even lower to 2.98 / 2.31\,dB, though 1.5\,dB sounded more natural on sentence endings). On the sealed gate, median fade fell from \textbf{12.07 to 4.12\,dB} (\code{f1}) and \textbf{8.40 to 3.03\,dB} (\code{m1}), severe $\ge 16$\,dB steps fell from 22 to 3 (\code{f1}) and 7 to 3 (\code{m1}), and ECAPA cosine changed by at most $0.0004$ (0.9190 $\to$ 0.9188 on \code{f1}, 0.8769 $\to$ 0.8765 on \code{m1}).
\item \textbf{\code{tail-2.1} followed tail and punctuation pauses.} Fixed 150\,ms clip trims clipped soft final fricatives and left abrupt energy steps ($-66.2$ / $-75.0$\,dBFS). Following trailing audio up to 0.50\,s past final speech with a 100\,ms raised-cosine fade lifted clean quiet endings from 8.5\% / 11.7\% to \textbf{90.6\% / 91.9\%} and dropped median end steps to \textbf{$-94.8$ / $-94.3$\,dBFS}. Multi-chunk joins insert punctuation-scaled pauses (0.18--0.78\,s $\pm$ 22\,ms jitter) filled with a gentle low-pass warm comfort floor ($\le -58$\,dBFS) so listeners never hear digital zero drop-outs.
\item \textbf{\code{limit-2} ITU-R BS.1770-5 loudness and true-peak limiter.} Integrated loudness normalizes to $-20$\,LUFS \citep{itu2023bs1770,steinmetz2021pyloudnorm}, guarded by a 5\,ms lookahead, 50\,ms release true-peak limiter capped at 6\,dB gain reduction—slashing files $>0.5$\,LU off target from 61.5\% / 58.5\% to \textbf{6.3\% / 5.9\%} with \textbf{0 peaks $>-1.00$\,dBTP}.
\item \textbf{Output options and telephony transcoding.} \code{output-options-r3} verified 214/214 clauses for speaking-speed adjustment (0.9--1.1$\times$), high-order \code{libsoxr} resampling to 24 / 16 / 8\,kHz, raw PCM16, and a 14-bit G.711 $\mu$-law lookup table adding just 0.2--0.6\,ms p99 gateway overhead.
\end{enumerate}

\begin{figure}[t]
\widefig{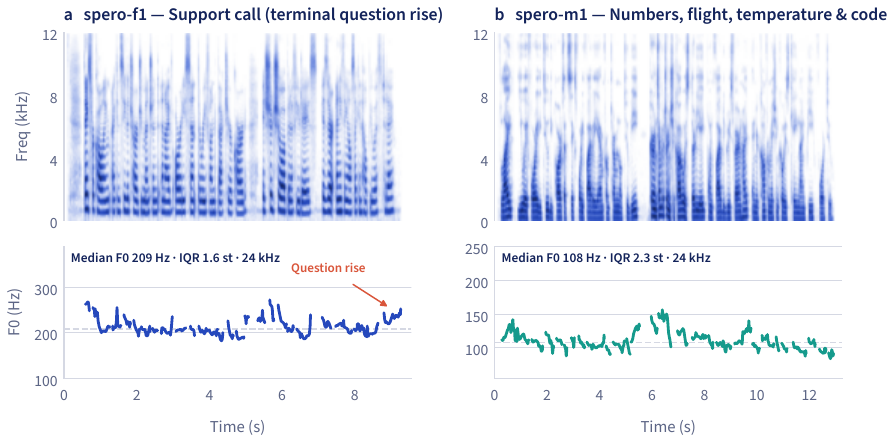}
\caption{\textbf{Measured 24\,kHz spectral acoustics and pitch contours of unedited Spero-1 release samples.} Top: \code{spero-f1} support-call sample (\code{01-support-refund-f1.wav}) showing clean wideband harmonics up to 12\,kHz, zero high-frequency whistles, natural clause breath gaps, and a clear rising yes/no question contour at the end. Bottom: \code{spero-m1} numbers-and-dates sample (\code{08-numbers-dates-m1.wav}) rendering flight code, time, terminal, temperature, and confirmation code cleanly with steady spectral energy and zero fade.}
\label{fig:acoustics}
\end{figure}

Figure~\ref{fig:acoustics} inspects two unedited 24\,kHz WAV samples directly from the public Spero-1 release (\code{01-support-refund-f1.wav} and \code{08-numbers-dates-m1.wav}), confirming clean wideband harmonics up to Nyquist, absence of narrowband whistling, natural breath pauses, rising terminal pitch on yes/no questions, and level spectral energy across complex alphanumeric tokens.

% Section 10: Systems & Serving — 3-stage Triton engine, determinism audit, causal streaming, 6x H200 CUDA MPS, 1-take paradox.

\section{Lossless Triton serving, causal streaming, and concurrency}
\label{sec:systems}

\standfirst{Eager PyTorch ran \code{Qwen3-TTS} at 0.33$\times$ real time because Python dispatched 6,300 CUDA kernels per 80\,ms frame. Nine custom BF16 Triton kernels collapse 640 CUDA graphs into 2, reaching 2.85--3.74$\times$ real time on 6-take synthesis, 152\,ms streaming TTFA on Blackwell, and 91.7$\times$ real time across 36 MPS workers on 6$\times$H200.}

In the November base comparison (Section~\ref{sec:bakeoff-nov}), stock \code{Qwen3-TTS-12Hz-1.7B-Base} had the cleanest acoustics and the slowest eager inference (1.588 RTF on L40S; 0.33$\times$ real time for 6-take batch synthesis on A100). Closing that gap without quantizing weights or altering output acoustics took three distinct serving generations, plus an unexpected discovery about GPU determinism and single-take economics.

\subsection{Three serving stages: eager Python $\to$ 640 CUDA graphs $\to$ 2 Triton graphs}
\label{sec:sys-engine}

\paragraph{Stage 1 (Eager PyTorch baseline): CPU dispatch bound.}
CUDA event profiling on A100 revealed why eager 6-take synthesis took 28.36\,s on short prompts and 79.02\,s on long prompts: out of 30.98\,s of wall time on a typical batch, the GPU waited only \textbf{0.21\,s} on compute. Every single 80\,ms audio frame runs 1 Talker step plus 15 sequential Code Predictor steps across 33 Transformer layers, issuing roughly \textbf{6,300 small CUDA kernels per frame} through Python dispatch overhead.

\begin{figure}[t]
\widefig{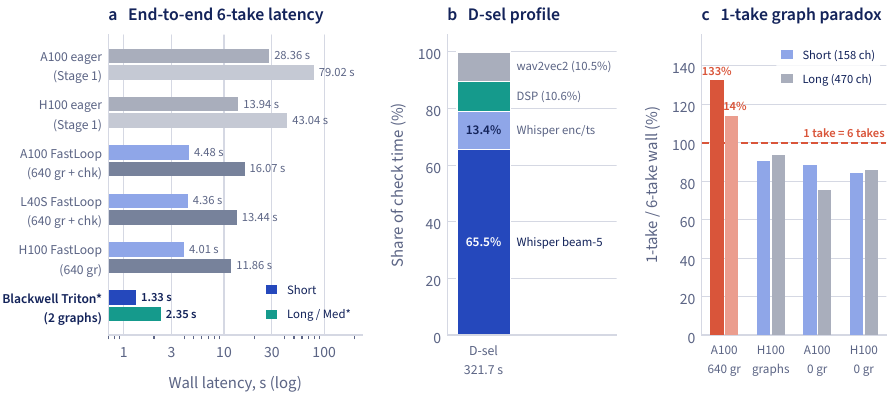}
\caption{\textbf{Three-stage serving evolution, \code{D-sel} latency profile, and the 1-take CUDA-graph paradox.} \textbf{a.} End-to-end 6-take wall latency drops from 28.36 / 79.02\,s on eager A100 to 1.33 / 2.35\,s on Stage~3 two-graph BF16 Triton on Blackwell ($*$ live deployment benchmark). \textbf{b.} Inside \code{D-sel}, Whisper beam-5 transcription consumes 65.5\% of total check wall time (motivation for batched CTranslate2). \textbf{c.} On 640-graph A100 servers, 1-take synthesis ran at 132.6\% (short) and 114.0\% (long) of 6-take wall time because $B{=}1$ fell off the $B{=}6$ graph path—resolved by Stage~3's dedicated $B{=}1$ Triton graph.}
\label{fig:engine-speed}
\end{figure}

\paragraph{Stage 2 (\code{FastLoop}, 640 bucketed CUDA graphs).}
Replacing the eager frame loop with static-shape CUDA graphs bucketed across sequence lengths (640 captured graphs covering decode positions up to 640 frames, paired with a NaN logit guard and eager fallback above 640 frames) cut A100 live API wall latency ($n = 50$ prompts) from \textbf{28.36\,s to 4.48\,s} on \code{dev-short} and \textbf{79.02\,s to 16.07\,s} on \code{dev-long}, raising throughput from 0.33$\times$ to \textbf{1.85$\times$ RT} (4.62$\times$ RT before \code{fast-checks}; 6.1$\times$ speedup live with \code{fast-checks}). On L40S, Stage~2 reached 4.36\,s / 13.44\,s (1.93$\times$ RT), and on H100 it reached 4.01\,s / 11.86\,s (2.33$\times$ RT). However, 640 bucketed graphs carried heavy operational tax: \textbf{180--196\,s cold startup} on A100 (86\,s on Blackwell) and 55.2\,GB peak VRAM footprint, while \code{D-sel} profiling (Figure~\ref{fig:engine-speed}b) showed Whisper beam-5 decoding now dominated 65.5\% of post-decode check time (plus 13.4\% Whisper encode/timestamps, 10.6\% DSP, and 10.5\% \code{wav2vec2}).

\paragraph{Stage 3 (Lossless BF16 Triton single-graph decode + batched CTranslate2 Whisper).}
To eliminate graph-count bloat without quantizing a single weight, we wrote \textbf{9 custom \code{@triton.jit} kernels} \citep{tillet2019triton} (fused RMSNorm + QKV projection, M-RoPE + QK-Norm, paged/ring KV-cache write, FlashDecoding attention, fused SwiGLU, and fused Code Predictor steps) that read the current step index from a \textbf{GPU-resident \code{int32} pointer} rather than baking position constants into the graph. That single indirection collapsed \textbf{640 CUDA graphs down to 2 graphs} (one for $B = 6$ best-of-6 synthesis, one for $B = 1$ streaming and fast single-take mode), cutting cold load from \textbf{86\,s to 21\,s} and freeing \textbf{2.65\,GiB of VRAM}. Pairing the two-graph Triton engine with batched CTranslate2 Whisper inside \code{D-sel} delivered a \textbf{2.42$\times$ end-to-end speedup} on our 24-prompt production gate on an RTX PRO 6000 Blackwell GPU (reported live deployment benchmarks from \code{release/spero-1/README.md}, marked $*$ in Table~\ref{tab:speed} and Figure~\ref{fig:engine-speed}): short prompts dropped from 2.44 to \textbf{1.33\,s} (2.85$\times$ RT), medium prompts from 4.15 to \textbf{2.35\,s} (3.74$\times$ RT), and Slot-5 numbers prompts from 7.14 to \textbf{2.21\,s} (3.05$\times$ RT), with \textbf{0/24 hard defects}, 2.18\% WER, and 0.9346 prosody naturalness. Both optimizations carry exact runtime escape hatches (\code{SPERO\_FAST\_TRITON=0}, \code{SPERO\_DSEL\_BATCH\_WHISPER=0}).

\begin{table}[t]
\centering
\caption{\textbf{End-to-end 6-take serving latency across three engine generations and four GPU architectures.} Stage~1 and Stage~2 rows come from committed 50-prompt API benchmarks (\code{reports/fast-engine/}); Stage~3 Blackwell rows ($*$) come from live 24-prompt deployment benchmarks (\code{release/spero-1/README.md}).}
\label{tab:speed}
\tabfont
\begin{tabularx}{\textwidth}{@{}L R{14mm} R{16mm} R{16mm} R{14mm} R{14mm}@{}}
\toprl
\thd{Engine / GPU} & \thd{Graphs} & \thd{Short wall} & \thd{Long / Med} & \thd{Throughput} & \thd{Cold load} \\
\midrule
Stage 1: A100 eager & 0 & 28.36\,s & 79.02\,s & 0.33$\times$ RT & --- \\
Stage 1: H100 eager & 0 & 13.94\,s & 43.04\,s & --- & --- \\
Stage 2: A100 \code{FastLoop} + chk & 640 & 4.48\,s & 16.07\,s & 1.85$\times$ RT & 180--196\,s \\
Stage 2: L40S \code{FastLoop} + chk & 640 & 4.36\,s & 13.44\,s & 1.93$\times$ RT & --- \\
Stage 2: H100 \code{FastLoop} & 640 & 4.01\,s & 11.86\,s & 2.33$\times$ RT & --- \\
\us \textbf{Stage 3: Blackwell Triton*} & \textbf{2} & \textbf{1.33\,s} & \textbf{2.35\,s}$^\dagger$ & \textbf{2.85--3.74$\times$} & \textbf{21\,s} \\
\botrl
\end{tabularx}
\par\vspace{0.3em}{\sffamily\scriptsize\color{muted}$^\dagger$Blackwell Stage~3 reports 2.35\,s on medium prompts (3.74$\times$ RT) and 2.21\,s on Slot-5 numbers prompts (3.05$\times$ RT, vs.\ 7.14\,s pre-Triton); Stage~1/2 report \code{dev-long}.}
\end{table}

\subsection{Bit-parity versus cross-GPU and codec nondeterminism}
\label{sec:sys-parity}

Before promoting Stage~2 CUDA graphs to production, we ran an exhaustive bit-parity audit against the eager PyTorch reference (\code{reports/fast-engine/}):
\begin{itemize}
\item \textbf{Same-GPU parity is exact:} On A100, \code{FastLoop} matched eager token-for-token on \textbf{1,200/1,200} single-seed takes, \textbf{576/576} multi-seed takes, \textbf{624/624} handover checks, \textbf{36/36} sequences crossing the 640-frame eager fallback boundary, and \textbf{50/50} byte-identical WAV files; H100 matched \textbf{600/600}.
\item \textbf{Cross-GPU parity is zero:} Running the \emph{exact same eager loop and random seed} on A100 versus H100 produced \textbf{0/600 identical token sequences}, and A100 versus L40S produced \textbf{0/50 identical sequences}, because BF16 GEMM reduction order differs across Ampere, Ada, and Hopper tensor cores and discrete sampling amplifies a 1-ULP logit flip into a divergent token trajectory.
\item \textbf{Codec repeat decode:} Decoding the exact same discrete token grid repeatedly through the 12\,Hz neural vocoder differed on \textbf{1 of 540} runs on A100 ($\max |\Delta| = 0.001953$, inaudible) and \textbf{0 of 540} on H100.
\end{itemize}

\subsection{Stateful $O(1)$ causal codec, streaming gate, and 6$\times$H200 CUDA MPS}
\label{sec:sys-stream}

\paragraph{Constant-time \code{StatefulCausalDecoder} and streaming cadence.}
Naive streaming re-decodes the entire growing codec prefix on every emitted chunk, causing decode latency to grow linearly to \textbf{95.56\,ms} at 600 frames. Maintaining the causal convolution and 72-frame sliding-window attention caches inside \code{StatefulCausalDecoder} (\code{probe\_1b\_stateful\_12hz}) holds median chunk decode flat at \textbf{17.4--18.0\,ms} from 16 through 600 frames while matching full-sequence waveform decode to \textbf{$-39.7$ to $-41.8$\,dB RMS error} (SNR 39.7--41.8\,dB; in contrast, naive 72-frame windowed slicing degrades to $-12.9$ to $-28.1$\,dB RMS error).

\begin{figure}[t]
\widefig{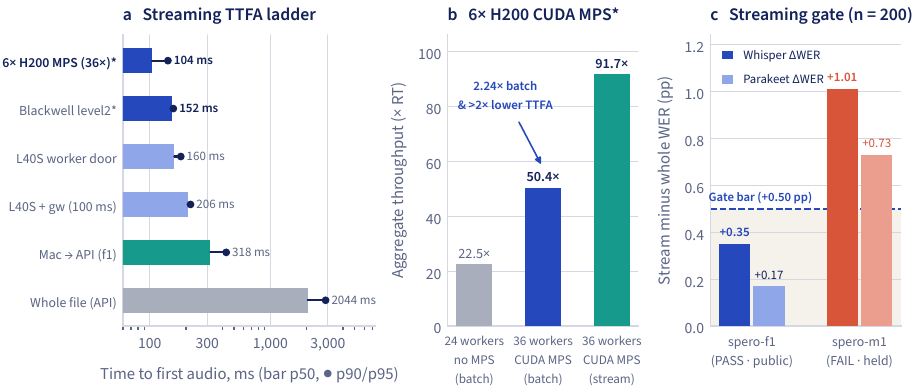}
\caption{\textbf{Causal streaming TTFA across network hops, 6$\times$H200 CUDA MPS concurrency, and per-voice streaming gate.} \textbf{a.} Median and p90/p95 TTFA from 6$\times$H200 MPS (104\,ms) and Blackwell (152\,ms) out to a public-internet client (318\,ms) versus whole-file synthesis (2,044\,ms). \textbf{b.} Enabling per-GPU CUDA MPS on 6$\times$H200 packs 36 concurrent workers (6/GPU) at 50.4$\times$ RT batch (2.24$\times$ over 24 non-MPS workers) and 91.7$\times$ RT streaming. \textbf{c.} On 200 replies/voice, \code{spero-f1} clears the $+0.50$\,pp WER bar ($+0.35 / +0.17$\,pp) while \code{spero-m1} misses ($+1.01 / +0.73$\,pp) and was held back.}
\label{fig:stream-mps}
\end{figure}

Our causal \code{level2} streaming path emits audio on a piecewise frame schedule—\textbf{2 frames} (160\,ms of speech) for the first packet, then \textbf{+1, +2, +3 frames} as playback drains—cutting time-to-first-audio (TTFA) by an order of magnitude (Figure~\ref{fig:stream-mps}a): \textbf{152--157\,ms} on Blackwell (live benchmark), \textbf{160\,ms} p50 (181\,ms p90) at the L40S worker door, \textbf{206\,ms} p50 (218\,ms p90) through the gateway (100\,ms jitter buffer), and \textbf{318\,ms} p50 (431\,ms p90) from a client laptop to our public API versus \textbf{2,044\,ms} p50 (2,874\,ms p90) for whole-file synthesis.

\paragraph{Why \code{spero-f1} streams publicly while \code{spero-m1} was held back.}
Streaming commits to the first autoregressive draw before \code{D-sel} can inspect or retry the sentence, so we gated each voice separately over 200 live customer-service replies (\code{cand3-path}, maximum allowed stream-minus-whole WER penalty $+0.50$\,pp). Table~\ref{tab:stream} and Figure~\ref{fig:stream-mps}c show the split verdict:
\begin{itemize}
\item \textbf{\code{spero-f1} passed all 5 clauses:} 80/80 prefix token parity, 1/200 hard defects (0.5\%), $+0.35$\,pp Whisper WER and $+0.17$\,pp Parakeet WER delta over whole-file best-of-6, and 94.5\% of clips within $\pm 3$\,dB loudness.
\item \textbf{\code{spero-m1} failed Clause~3a and was held back:} stream-minus-whole WER degraded by \textbf{$+1.01$\,pp} Whisper and \textbf{$+0.73$\,pp} Parakeet. Testing whether first-draw token log-probability could predict bad \code{spero-m1} starts yielded AUC \textbf{0.476--0.588}—essentially random—so we kept \code{spero-m1} on batch synthesis until post-RL streaming re-gating completes.
\end{itemize}

\begin{table}[t]
\centering
\caption{\textbf{Causal streaming gate (\code{level2}, $n = 200$ replies/voice, committed \code{cand3-path}) and 6$\times$H200 CUDA MPS launch stress test ($*$ live deployment benchmark).}}
\label{tab:stream}
\tabfont
\begin{tabularx}{\textwidth}{@{}L@{\hspace{5pt}} R{16mm}@{\hspace{5pt}} R{17mm}@{\hspace{5pt}} R{18mm}@{\hspace{5pt}} R{23mm}@{}}
\toprl
\thd{Streaming / concurrency test} & \thd{TTFA p50} & \thd{TTFA p90/p95} & \thd{Throughput / Hard} & \thd{Gate / WER $\Delta$} \\
\midrule
\us \code{spero-f1} stream gate ($n{=}200$) & 160\,ms (L40S) & 181\,ms (L40S) & 1 / 200 hard (0.5\%) & \textbf{PASS} ($+0.35 / +0.17$\,pp) \\
\code{spero-m1} stream gate ($n{=}200$) & 160\,ms (L40S) & 181\,ms (L40S) & --- & \textbf{FAIL} ($+1.01 / +0.73$\,pp) \\
Mac $\to$ Public API (\code{spero-f1}) & 318\,ms & 431\,ms & vs.\ 2,044\,ms whole & Public streaming \\
\midrule
6$\times$H200: 24 workers, no MPS* & 218--245\,ms & --- & 22.5$\times$ RT batch & Baseline fleet \\
\us 6$\times$H200: 36 workers, CUDA MPS batch* & --- & 4.86\,s p50 & \textbf{50.4$\times$ RT} (0/133) & \textbf{2.24$\times$} batch gain \\
\us 6$\times$H200: 36 workers, CUDA MPS stream* & \textbf{104.3\,ms} & \textbf{141.6\,ms} (p95) & \textbf{91.7$\times$ RT} & max 152.9\,ms TTFA \\
\botrl
\end{tabularx}
\end{table}

\paragraph{6$\times$H200 per-GPU CUDA MPS concurrency (live deployment stress test).}
Because a single autoregressive TTS worker underutilizes an H200's SMs during memory-bandwidth-bound decode, running 24 uncoordinated workers (4/GPU) without CUDA Multi-Process Service (MPS) saturated at 22.5$\times$ RT aggregate batch throughput and 218--245\,ms TTFA due to context-switch contention. Enabling per-GPU CUDA MPS packed \textbf{36 concurrent workers (6/GPU)} cleanly inside 104--105\,GiB of each GPU's 140.4\,GiB HBM3e (holding 38--42\,$^\circ$C), delivering \textbf{50.4$\times$ RT aggregate batch throughput} (270.9\,s of audio in 5.38\,s, p50 4.86\,s, 0/133 hard defects—a 2.24$\times$ speedup over non-MPS) and \textbf{91.7$\times$ RT aggregate streaming throughput} at \textbf{104.3\,ms p50 TTFA} (141.6\,ms p95, 152.9\,ms max; Figure~\ref{fig:stream-mps}b).

\subsection{First-take economics and the 1-take CUDA-graph paradox}
\label{sec:sys-firsttake}

An obvious cost question is whether production serving even needs 6 parallel takes if most take-0 renders are already clean. Auditing 200 saved production-style requests (444 chunks) in our workload simulator (\code{spero-rl}) showed that \textbf{359 of 444 chunks (80.9\%)} passed \code{D-sel} cleanly on take~0, so adaptive first-take-then-retry cuts total generated takes by \textbf{67.4\%} (869 vs.\ 2,664 takes), though 65 of 200 requests still experienced at least one chunk refusal.

Surprisingly, benchmarking single-take mode on our Stage~2 640-graph A100 servers produced the opposite of a speedup (Figure~\ref{fig:engine-speed}c): 1-take wall time ran at \textbf{132.6\%} of 6-take wall time on short prompts (158 chars) and \textbf{114.0\%} on long prompts (470 chars)! Because Stage~2 only captured CUDA graphs for $B = 6$, requesting $B = 1$ fell back to eager Python dispatch—making 1 take slower than 6 fused takes (with graphs disabled, 1 take ran at 88.4\% / 75.3\% of 6-take on A100 and 84.5\% / 86.0\% on H100). Stage~3's two-graph Triton engine solves this directly by maintaining a dedicated $B = 1$ graph alongside $B = 6$, powering both 152\,ms streaming and \code{quality="fast"} (8--12\,GB VRAM).

% Section 11: External blind evaluation (Design Arena #1, AA onboarding), 24-prompt production gate, internal listening audit.

\section{External benchmarks, production gates, and listening audit}
\label{sec:eval}

\standfirst{On Design Arena's Audio Realism benchmark (December 4, 2026), \code{Spero v1} ranks \#1 among TTS models at 1,437 Elo, 32 points below human speech. We report that result alongside its exact timing and statistical caveats, our pending Artificial Analysis status, and a complete audit of internal listening checks.}

Evaluating an open-weight English TTS system honestly requires separating four distinct tiers of evidence: external blind crowdsourced leaderboards, our held-out single-pass RL verification (Section~\ref{sec:post-eval}), our end-to-end production serving gate, and internal human listening tests (including those stopped unfinished).

\subsection{Design Arena Audio Realism (\#1 TTS model, December 4, 2026)}
\label{sec:eval-designarena}

\begin{figure}[t]
\widefig{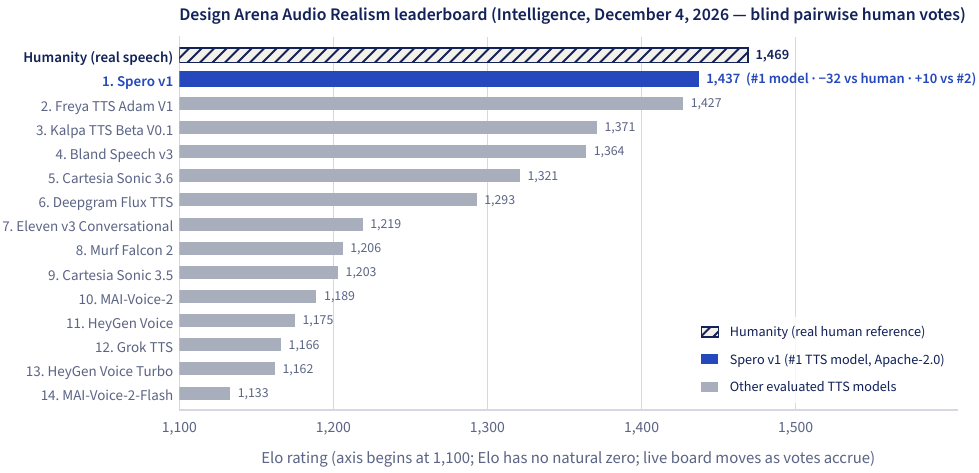}
\caption{\textbf{Design Arena Audio Realism leaderboard (December 4, 2026): \code{Spero v1} leads all listed TTS models at 1,437 Elo, 32 points below human speech.} Horizontal bars show published point Elo across all 15 board entries (\code{Humanity} plus 14 TTS models). Caveats: Intelligence publishes point scores without vote counts or confidence intervals, the board remains live, and Design Arena rendered its \code{Spero v1} API clips primarily on November 11--20, 2026 prior to our November 30 RL weight rollout.}
\label{fig:design-arena}
\end{figure}

Intelligence's \textbf{Design Arena Audio Realism} benchmark \citep{designarena2026audiorealism} runs blind pairwise human listening across live TTS systems and recorded human speech (\code{Humanity}), reporting Bradley-Terry Elo scores. On the snapshot dated \textbf{December 4, 2026} (Table~\ref{tab:design_arena} and Figure~\ref{fig:design-arena}), \textbf{\code{Spero v1}} ranks \textbf{\#1 among all 14 listed TTS models at 1,437 Elo}: 32 points behind \code{Humanity} (1,469), 10 points ahead of second-place \code{Freya TTS Adam V1} (1,427), 66 points ahead of \code{Kalpa TTS Beta V0.1} (1,371), 73 points ahead of \code{Bland Speech v3} (1,364), and 116 to 304 points ahead of commercial streaming APIs including \code{Cartesia Sonic 3.6} (1,321), \code{Deepgram Flux TTS} (1,293), \code{Eleven v3 Conversational} (1,219), \code{Murf Falcon 2} (1,206), \code{MAI-Voice-2} (1,189), \code{HeyGen Voice} (1,175), and \code{Grok TTS} (1,166).

\begin{table}[t]
\centering
\caption{\textbf{Design Arena Audio Realism leaderboard (Intelligence, snapshot dated December 4, 2026).} Point ratings only; Intelligence's chart does not publish vote counts or confidence intervals. See text for exact snapshot-timing caveats regarding API rollout dates.}
\label{tab:design_arena}
\tabfont
\begin{tabularx}{\textwidth}{@{}R{10mm} L R{16mm} R{22mm} R{24mm}@{}}
\toprl
\thd{Rank} & \thd{System} & \thd{Elo} & \thd{$\Delta$ vs.\ Humanity} & \thd{$\Delta$ vs.\ Spero v1} \\
\midrule
--- & Humanity (recorded human speech) & 1,469 & 0 & $+32$ \\
\us \textbf{1} & \textbf{Spero v1 (ours)} & \textbf{1,437} & \textbf{$-32$} & \textbf{0} \\
2 & Freya TTS Adam V1 & 1,427 & $-42$ & $-10$ \\
3 & Kalpa TTS Beta V0.1 & 1,371 & $-98$ & $-66$ \\
4 & Bland Speech v3 & 1,364 & $-105$ & $-73$ \\
5 & Cartesia Sonic 3.6 & 1,321 & $-148$ & $-116$ \\
6 & Deepgram Flux TTS & 1,293 & $-176$ & $-144$ \\
7 & Eleven v3 Conversational & 1,219 & $-250$ & $-218$ \\
8 & Murf Falcon 2 & 1,206 & $-263$ & $-231$ \\
9 & Cartesia Sonic 3.5 & 1,203 & $-266$ & $-234$ \\
10 & MAI-Voice-2 & 1,189 & $-280$ & $-248$ \\
11 & HeyGen Voice & 1,175 & $-294$ & $-262$ \\
12 & Grok TTS & 1,166 & $-303$ & $-271$ \\
13 & HeyGen Voice Turbo & 1,162 & $-307$ & $-275$ \\
14 & MAI-Voice-2-Flash & 1,133 & $-336$ & $-304$ \\
\botrl
\end{tabularx}
\end{table}

Three explicit caveats qualify this result and should be read directly alongside the 1,437 rating:
\begin{enumerate}
\item \textbf{No published vote counts or confidence intervals.} Intelligence's published leaderboard displays point Elo estimates without pairwise match counts or bootstrap intervals. In particular, the 10-point margin between \code{Spero v1} (1,437) and \code{Freya TTS Adam V1} (1,427) may lie inside pairwise sampling uncertainty.
\item \textbf{Live moving leaderboard.} Design Arena continuously ingests new user votes and new model entries, so any single-date snapshot can shift after December 4, 2026.
\item \textbf{API render timing relative to RL rollout.} Server logs confirm that Design Arena generated its evaluation clips through our live \code{spero-v1} API primarily between \textbf{November 11 and November 20, 2026}—\emph{before} our November 30 rollout of the DPO/GRPO post-trained weights. The 1,437 rating therefore reflects the full live \code{spero-v1} serving stack (Voice-Lock \code{v0}, whole-passage DP chunking, 6-stream \code{D-sel}, identity guard, and sealed join DSP), while the incremental gains of the released post-RL weights are established on our 112-prompt held-out evaluation (Table~\ref{tab:rl112}) and 24-prompt production gate below.
\end{enumerate}

\subsection{Artificial Analysis onboarding status and 24-prompt production gate}
\label{sec:eval-aa-gate}

\paragraph{Artificial Analysis TTS Arena (pending, no Elo yet).}
On November 6, 2026, Artificial Analysis accepted our two US English voices (\code{spero-f1} and \code{spero-m1}) under a two-voice exception, and on November 16, 2026 completed live API onboarding (14 verification renders). As of December 5, 2026, \textbf{no Artificial Analysis Elo has been published for Spero-1}; we report this status plainly rather than projecting an AA score from Design Arena.

\paragraph{24-prompt full production serving gate.}
When the post-RL weights, Stage~3 two-graph BF16 Triton engine, in-batch Slot-5 normalizer, batched CTranslate2 \code{D-sel}, and zero-MOS physical prosody reranker run together on our 24-prompt production gate (RTX PRO 6000 Blackwell, \code{release/spero-1/README.md}), the combined system achieves \textbf{0 of 24 hard defects (0.0\%)}, \textbf{2.18\% WER} (improving on 2.29\% pre-RL served baseline), and \textbf{0.9346 physical prosody naturalness} (up from 0.9266) at \textbf{2.42$\times$ faster wall latency} (1.33\,s short, 2.35\,s medium, 2.21\,s Slot-5 numbers).

\subsection{Complete audit of internal human listening checks}
\label{sec:eval-listening}

To avoid survivorship bias in reporting subjective checks, we account for every internal human listening test executed during the project—both completed and incomplete:
\begin{itemize}
\item \textbf{Completed — Emilia-YODAS contamination blind audit ($n = 44$):} Pre-registered blind listening confirmed \textbf{25 of 25 (100.0\%)} decidable flagged clips as synthetic TTS (Wilson 95\% CI $[86.7\%, 100.0\%]$) and \textbf{0 of 13} decidable unflagged clips as TTS (5 undecided; CI $[0.0\%, 22.8\%]$; Section~\ref{sec:data-detector}).
\item \textbf{Completed — November 17 base-comparison listening ($n = 8$):} Informal comparison across 8 texts preferred \code{Qwen3-TTS-1.7B-Base} on \textbf{6 of 8} prompts with zero broken clips (Section~\ref{sec:bakeoff-nov}).
\item \textbf{Completed — T1 read-first and D2 liveliness ear checks:} T1 scored \textbf{17 of 32}; D2 measured Spearman $\rho = \mathbf{0.009}$ ($n = 16$) between acoustic liveliness heuristics and human perception, immediately blocking delivery-tag pretraining (Section~\ref{sec:pretrain-direction}).
\item \textbf{Incomplete / unread internal studies (disclosed, not claimed):} Two planned internal preference boards—\code{quick-user-1} (stopped unread at 10 of 100 votes) and \code{blind-rank-1} (zero tallied votes)—were never completed and contribute no claims to this paper.
\end{itemize}

% Section 12: Related work positioning across architectures, MOS limits, RL/WiSE-FT, synthetic audits, normalization, serving.

\section{Related work}
\label{sec:related}

\standfirst{Spero-1 sits at the intersection of discrete neural-codec language models, zero-MOS preference optimization, large-scale speech-corpus auditing, deterministic text normalization, and CUDA-graph LLM serving.}

\paragraph{Neural codec and flow-matching TTS.}
Early neural TTS moved from autoregressive mel prediction \citep{shen2018tacotron2} and fast non-autoregressive acoustic models \citep{ren2021fastspeech2,kim2020glowtts,kim2021vits} paired with neural vocoders \citep{kong2020hifigan,siuzdak2024vocos} into two modern open-weight families: continuous flow-matching models \citep{lipman2023flow,liu2023rectified,mehta2024matcha,chen2024f5tts,pamuk2026freyatts,antalia2026mini} and discrete neural-codec language models \citep{chen2025valle,casanova2024xtts,du2024cosyvoice,du2025cosyvoice3,siuzdak2024snac,kumar2023dac,zhou2025voxcpm,zhou2026voxcpm2,hu2026qwen3tts}. Our own earlier Turkish models spanned both families: \textbf{Antalia-2 Mini} \citep{antalia2026mini} runs a 7.6M-parameter 48\,kHz phoneme flow model on CPU, while \textbf{Alania-2} \citep{saygili2026alania2} scales bilingual voice cloning. For frontier English realism, our two-wave selection (Section~\ref{sec:bakeoff}) chose the 12.5\,Hz 16-codebook autoregressive \code{Qwen3-TTS-12Hz-1.7B-Base} backbone \citep{hu2026qwen3tts} because its discrete multi-codebook architecture held the lowest long-passage defect rate and avoided the narrowband whistling we measured in 48\,kHz continuous/hybrid challengers.

\paragraph{Limits of MOS and reference-free speech quality predictors.}
Human Mean Opinion Scores suffer from scale drift, domain-appropriateness confounds, and poor cross-study transfer \citep{kirkland2023mospit,lemaguer2024limits,woszczyk2026natural}, while ASR-based WER requires careful confidence intervals \citep{taylor2021confidence}. Automatic VoiceMOS predictors—including \code{DNSMOS} \citep{reddy2021dnsmos}, \code{UTMOS} and \code{UTMOSv2} \citep{saeki2022utmos,baba2024utmosv2}, \code{SCOREQ} \citep{ragano2024scoreq}, \code{Audiobox Aesthetics} \citep{tjandra2025audiobox}, \code{DeEAR} \citep{lin2025deear}, and \code{SpeechJudge} \citep{zhang2026speechjudge}—excel on historical VoiceMOS benchmarks \citep{huang2022voicemos,cooper2023voicemos,huang2024voicemos}, yet recent studies show sharp discrepancies under prosodic perturbations, adversarial probes, and modern high-fidelity TTS \citep{minixhofer2024ttsds,minixhofer2026ttsds2,asonitis2026limits,takagi2026discrepancies,huang2026attacking}. Our Section~\ref{sec:ruler} findings extend that literature directly onto commercial same-voice preference ladders: when speaker identity is held constant, a five-judge reference-free panel scored 1 of 13 against blind human Elo, motivating Spero-1's strict zero-MOS contract.

\paragraph{Weight-space interpolation and RL post-training for TTS.}
Weight-space ensembling (\textbf{WiSE-FT}, \citealp{wortsman2022wiseft}; \textbf{Model Soups}, \citealp{wortsman2022soups}) mitigates fine-tuning distribution shift in vision and language models without extra inference latency. Direct Preference Optimization (\textbf{DPO}, \citealp{rafailov2023dpo}) and Group Relative Policy Optimization (\textbf{GRPO} / \textbf{Dr.\ GRPO}, \citealp{shao2024deepseekmath,liu2025drgrpo}) have recently entered speech synthesis (e.g.\ \citealp{du2025cosyvoice3}), typically paired with learned preference or MOS reward models. Spero-1 differs in combining a zero-training WiSE-FT LoRA anchor ($\alpha = 0.50$, which also serves as a zero-VRAM KL reference) with purely physical, dual-ASR, and forensic rewards—eliminating reward hacking against neural MOS heads while running in 6.65 H100-hours.

\paragraph{Synthetic speech detection and web-corpus audits.}
Proactive watermarking such as \code{AudioSeal} \citep{sanroman2024audioseal} protects newly generated audio but cannot detect unwatermarked TTS already uploaded to YouTube before crawling. Web-scale corpora like \code{YODAS} \citep{li2024yodas}, \code{Emilia} \citep{he2024emilia}, and \code{People's Speech} \citep{galvez2021peoplesspeech} power most open speech foundation models alongside audiobook sets \citep{pratap2020mls,koizumi2023librittsr,kang2024libriheavy,langman2025hifitts2}. Earlier work studied intentional TTS-by-TTS augmentation \citep{hwang2021ttsbytts,song2022ttsbytts2}, whereas our \code{synthdetect-v1} audit (Section~\ref{sec:data-detector}) quantifies \emph{unintentional} synthetic contamination inside Emilia-YODAS English (20.05\%, 4,251.2\,h, 25/25 blind precision) using a lightweight frozen \code{HuBERT-Large} \citep{hsu2021hubert} linear probe resilient to 64\,kbps Opus compression.

\paragraph{English text normalization.}
Non-standard word expansion has evolved from classic finite-state transducers \citep{sproat2001normalization,ebden2015kestrel,zhang2021nemo,zhang2021nemotn,zhang2022wetext} to neural seq2seq and hybrid LLM normalizers \citep{sproat2016rnn,zhang2019neural,bakhturina2022shallow,wong2025polynorm}. Spero-1 keeps a pure CPU deterministic architecture (0.35\,ms median, 24$\times$ faster than NeMo) using a write-once frozen mask and \code{web2} ordinary-word guard, and introduces \emph{Slot-5 in-batch normalization} so a downstream verifier picks raw text on clean prose and normalized text on semiotic strings at zero extra forward-pass latency.

\paragraph{Low-latency Transformer and LoRA serving.}
Paged attention \citep{kwon2023vllm}, multi-adapter LoRA serving \citep{chen2023punica,sheng2023slora}, FlashAttention-2 \citep{dao2024flashattention2}, and Triton \citep{tillet2019triton} established the toolkit for high-throughput text LLMs. Multi-codebook speech decoding adds a distinct bottleneck: 16 sequential Transformer passes per 80\,ms frame generate thousands of tiny CUDA kernels per step. Spero-1 collapses 640 bucketed CUDA graphs into 2 Triton graphs via GPU-resident step pointers, preserves graph pointers across voice switches via CPU-premerged FP32 $\to$ BF16 in-place copies (0.00\,GB extra VRAM), and packs 36 concurrent workers on 6$\times$H200 via per-GPU CUDA MPS.

% Section 13: Candid limitations, evaluation boundaries, reproducibility, and responsible use.

\section{Limitations and responsible release}
\label{sec:limits}

\standfirst{Spero-1 ships two US English voices, trades a small margin of speaker cosine for long-passage stability, still leaves 3.2\% must-stay errors in text normalization, and carries explicit boundaries around external benchmarks and training-data release.}

We list the real limits of Spero-1 in plain terms rather than burying them in footnotes:

\paragraph{Voice, dialect, and language scope.}
The public Apache-2.0 release ships exactly two US English house voices (\code{spero-f1} and \code{spero-m1}). Although the underlying \code{Qwen3-TTS-12Hz-1.7B-Base} checkpoint is multilingual, our LoRA adapters, speaker tags, text normalizer, and RL rewards were built and gated solely for US English. Our Phase~3 UK English VCTK LoRA degraded pristine base quality (57.8\% to 15.6\% clean) and was withheld; similarly, eleven internal synthetic voices tested during decoupling experiments are not part of the public release. Explicit natural-language prosody direction (\emph{``speak much faster''}, \emph{``whisper''}) remains unsolved on locked voices after all four direction routes failed (Section~\ref{sec:pretrain-direction}).

\paragraph{Streaming asymmetry.}
Only \code{spero-f1} cleared the causal \code{level2} streaming quality gate ($+0.35$\,pp Whisper / $+0.17$\,pp Parakeet WER delta over whole-file synthesis). Because \code{spero-m1} missed the $+0.50$\,pp gate bar ($+1.01$ / $+0.73$\,pp) and first-draw log-probabilities did not predict bad starts (AUC 0.476--0.588), streaming on \code{spero-m1} remains experimental until post-RL streaming re-gating passes.

\paragraph{Evaluation gaps and snapshot timing.}
Three evaluation boundaries remain open as of December 5, 2026:
\begin{itemize}
\item Design Arena's \#1 Audio Realism rating (1,437 Elo, December 4, 2026) carries no published vote count or confidence interval, reflects a live board, and evaluated API renders generated mostly on November 11--20, 2026 prior to our November 30 RL weight rollout (Section~\ref{sec:eval-designarena}).
\item Artificial Analysis completed API onboarding on November 16, 2026, but has not yet published an AA Elo rating for Spero-1 (Section~\ref{sec:eval-aa-gate}).
\item Post-RL improvements are verified by deterministic 112-prompt held-out objective suites (Table~\ref{tab:rl112}) and the 24-prompt production gate, not yet by a fresh large-scale blind human preference study specifically pitting post-RL weights head-to-head against \code{v0} (internal listening boards \code{quick-user-1} and \code{blind-rank-1} stopped unfinished).
\end{itemize}

\paragraph{Speaker cosine versus fade trade-off.}
Starting RL from the $\alpha = 0.50$ WiSE-FT anchor cut long-passage fade by 24--39\% and severe seam steps by 54--62\%, while lowering mean single-pass ECAPA cosine by 0.033 on \code{spero-f1} (0.830 $\to$ 0.797) and 0.037 on \code{spero-m1} (0.773 $\to$ 0.736). Every single clip remained well above the 0.60 speaker-stray floor (minima 0.688 and 0.611), yet listeners comparing side by side against the studio source may notice slightly looser lock on very long passages than at $\alpha = 1.00$.

\paragraph{Text normalizer residual errors and native review.}
Despite leading seven open English front ends on the Round~2 sealed exam, Spero's normalizer still commits unrecoverable errors on 3.8\% of real sentences (roughly 1 in 26) and alters 18 of 567 must-stay sentences (3.2\%, target 0), mostly capitalized words spelled letter by letter and names misread as months. Its 717-entry lexicon is flagged \code{reviewed\_by\_native: false} pending native English linguist review, and its adversarial 2,000-character p99 latency sits at 54--58\,ms (above our $<50$\,ms target). Routing normalization through Slot~5 prevents these misfires from harming default prose, but callers using \code{normalize=True} in single-take mode should keep that 3.2\% false-positive rate in mind.

\paragraph{Reproducibility and compute boundaries.}
Every shipped inference component (weights, Triton kernels, normalizer, \code{D-sel}, prosody reranker, join DSP, and \longcode{synthdetect-v1}) is open under Apache-2.0. Two reproducibility limits apply: first, our licensed contributor voice recordings and internal training orchestration code are withheld for voice-talent privacy and licensing compliance; second, cross-GPU BF16 sampling is strictly nondeterministic across hardware generations (0/600 identical token sequences between A100 and H100, Section~\ref{sec:sys-parity}), so exact WAV hashes match only on the same GPU family, while aggregate suite metrics reproduce across architectures. Finally, Stage~3 Blackwell and 6$\times$H200 MPS throughput figures come from live deployment benchmarks rather than committed per-prompt JSONL logs and are marked $*$ wherever they appear.

\paragraph{Consent and responsible use.}
Both \code{spero-f1} and \code{spero-m1} were created from licensed studio recordings with explicit consent for commercial and open-weight speech synthesis; raw donor recordings and internal contributor identifiers are withheld to protect voice actors. Releasing two fixed house voices in x-vector mode—rather than exposing an unrestricted zero-shot cloner tuned on private individuals—limits impersonation risk while still enabling transparent academic auditing and Apache-2.0 commercial deployment. Because Spero-1 audio can be indistinguishable from human speech in short telephone exchanges, downstream deployers should disclose synthetic speech clearly to end users where required by law or platform policy, and may pair Spero-1 outputs with our open \code{synthdetect-v1} detector or watermarking tools such as \code{AudioSeal} \citep{sanroman2024audioseal}.

% Section 14: Concrete open work + Availability, Credits, and Competing interests.

\section{What comes next}
\label{sec:next}

\standfirst{Five concrete engineering gaps remain open after Spero-1: re-gating post-RL \code{spero-m1} streaming, pushing the normalizer under 0.5\% must-stay errors, finishing 0.6B lossless distillation, closing the human post-RL listening gap, and adding rights-clean regional English voices.}

\begin{enumerate}
\item \textbf{Post-RL streaming re-gate for \code{spero-m1}.} Because online Dr.\ GRPO cut raw single-pass \code{spero-m1} Whisper WER from 1.51\% to 0.96\% and hard defects by 46.7\% (Section~\ref{sec:post-eval}), re-running the 200-reply \code{level2} causal streaming gate on the new \code{spero-m1} weights is our highest-priority serving step.
\item \textbf{Zero-must-stay text normalization.} Cutting trap-prose must-stay false positives from 3.2\% (18/567) to below 0.5\% requires fixing capitalized ordinary/foreign words spelled as letters, surname-versus-month collisions, footnote markers, and identifier dashes, followed by a native English linguist audit of the 717-entry lexicon and bringing 2,000-character adversarial p99 back under 50\,ms.
\item \textbf{0.6B lossless codec distillation (\code{Spero-1 Mini}).} An early Phase~3d prototype (\code{phase3\_report.json}) distilled 57 lossless 12\,Hz trajectories from Spero-1 onto \code{Qwen3-TTS-12Hz-0.6B-Base} in 100 steps, raising 0.6B clean rate from 66.7\% to 83.3\%, cutting hard defects from 4.17\% to 0.00\%, and lifting ECAPA from 0.682 to 0.701 at 3.12$\times$ RT (\code{FastLoop})—though WER rose from 0.65\% to 1.20\% and yes/no rise flattened ($+4.23 \to -0.06$\,st). Scaling trajectory harvesting and applying our zero-MOS RL loop directly to 0.6B is a clean path to sub-100\,ms single-GPU serving.
\item \textbf{Post-RL blind human evaluation.} Completing a fresh head-to-head blind human preference study pitting the released post-RL Spero-1 weights against \code{v0} (and verifying Artificial Analysis ratings once AA publishes scores) will close the subjective validation loop alongside Design Arena.
\item \textbf{Rights-clean UK and regional voices.} Now that non-house voices are decoupled onto the pristine base and our Phase~3b VCTK LoRA showed why small multi-speaker adapters fail, expanding to licensed single-speaker British and international English voices will follow the same voice-specific WiSE-FT + zero-MOS RL recipe rather than shared accent adapters.
\end{enumerate}

\section*{Availability}
\addcontentsline{toc}{section}{Availability}

All released Spero-1 weights, standalone inference code, demo audio, contamination detector weights, and the full Emilia-YODAS synthetic-speech audit are publicly accessible as of December 5, 2026:

\begin{table}[h!]
\centering
\tabfont
\begin{tabularx}{\textwidth}{@{}p{36mm} p{20mm} L@{}}
\toprl
\thd{Artifact} & \thd{License} & \thd{Public URL and scope} \\
\midrule
Spero-1 weights \& demos & Apache-2.0 & \url{https://huggingface.co/cloud0day3/spero-1} (81 files, 471.6\,MB; 461.8\,MB FP32 safetensors, 658.9\,KiB wheel, 8 lossless 24\,kHz WAV samples) \\
Spero-1 inference stack & Apache-2.0 & \url{https://github.com/0daycloud/spero-1} (68 files, 4.94\,MB; \code{spero\_tts}, BF16 Triton kernels, OpenAI-compatible server, CI) \\
Contamination detector & Apache-2.0 & \url{https://huggingface.co/cloud0day3/tts-contamination-detector} (197\,kB head + standalone \code{detector.py}) \\
Emilia-YODAS audit & CC-BY-4.0 & \url{https://huggingface.co/datasets/cloud0day3/emilia-yodas-tts-contamination} (8,091,785 clip scores, 448,394 video scores) \\
Hosted playground \& API & Commercial & \url{https://spero.audio} (OpenAI SDK compatible) \\
\botrl
\end{tabularx}
\end{table}

\section*{Credits}
\addcontentsline{toc}{section}{Credits}

Spero-1 builds on \longcode{Qwen/Qwen3-TTS-12Hz-1.7B-Base} (Apache-2.0; \citealp{hu2026qwen3tts}), \longcode{faster-whisper-large-v3} (MIT; \citealp{radford2022whisper,fasterwhisper}), \code{Parakeet TDT 0.6B-v2} \citep{xu2023tdt,rekesh2023fastconformer}, \longcode{wav2vec2-large-960h-lv60-self} (Apache-2.0; \citealp{baevski2020wav2vec2}), \code{HuBERT-Large} \citep{hsu2021hubert}, \code{ECAPA-TDNN} via SpeechBrain (Apache-2.0; \citealp{desplanques2020ecapa,ravanelli2021speechbrain}), \code{pyworld} \citep{morise2016world}, \code{pyloudnorm} \citep{steinmetz2021pyloudnorm}, \code{libsoxr}, OpenAI Whisper text tables (MIT), the BSD \code{web2} word list (public domain), and whistle detection from \code{Antalia-2 Mini} (Apache-2.0; \citealp{antalia2026mini}). We thank the voice actors who licensed their recordings for \code{spero-f1} and \code{spero-m1}, and the maintainers of the eight permissive speech corpora listed in Table~\ref{tab:corpora}.

\section*{Competing interests}
\addcontentsline{toc}{section}{Competing interests}

All authors are affiliated with PatientDesk AI, which operates the commercial Spero TTS API (\url{https://spero.audio}) alongside the Apache-2.0 open-weight release described in this report.

\bibliographystyle{plainnat}
\bibliography{refs}

\begin{thebibliography}{95}
\providecommand{\natexlab}[1]{#1}
\providecommand{\url}[1]{\texttt{#1}}
\expandafter\ifx\csname urlstyle\endcsname\relax
  \providecommand{\doi}[1]{doi: #1}\else
  \providecommand{\doi}{doi: \begingroup \urlstyle{rm}\Url}\fi

\bibitem[{Artificial Analysis}(2026)]{artificialanalysis2026tts}
{Artificial Analysis}.
\newblock Artificial analysis text-to-speech arena leaderboard and methodology.
\newblock Online leaderboard, snapshots taken October 9--10 and November 16, 2026, 2026.
\newblock URL \url{https://artificialanalysis.ai/text-to-speech/leaderboard}.

\bibitem[Asonitis et~al.(2026)Asonitis, {Zuluaga Gomez}, Verdini, Farhadipour, Razavi, Honnet, and Avijeet]{asonitis2026limits}
Antonis Asonitis, Juan~Pablo {Zuluaga Gomez}, Francesco Verdini, Aref Farhadipour, Marzieh Razavi, Pierre-Edouard Honnet, and Vijeta Avijeet.
\newblock The limits of reference-free speech quality metrics as evaluators and rewards on modern text-to-speech.
\newblock arXiv:2609.13150, 2026.

\bibitem[Baba et~al.(2024)Baba, Nakata, Saito, and Saruwatari]{baba2024utmosv2}
Kaito Baba, Wataru Nakata, Yuki Saito, and Hiroshi Saruwatari.
\newblock The {T05} system for the {VoiceMOS} challenge 2024: Transfer learning from deep image classifier to naturalness {MOS} prediction of high-quality synthetic speech.
\newblock In \emph{2024 IEEE Spoken Language Technology Workshop (SLT)}, pages 818--824, 2024.
\newblock \doi{10.1109/SLT61566.2024.10832315}.

\bibitem[Baevski et~al.(2020)Baevski, Zhou, Mohamed, and Auli]{baevski2020wav2vec2}
Alexei Baevski, Yuhao Zhou, Abdelrahman Mohamed, and Michael Auli.
\newblock wav2vec 2.0: A framework for self-supervised learning of speech representations.
\newblock In \emph{Advances in Neural Information Processing Systems (NeurIPS)}, volume~33, pages 12449--12460, 2020.

\bibitem[Bakhturina et~al.(2022)Bakhturina, Zhang, and Ginsburg]{bakhturina2022shallow}
Evelina Bakhturina, Yang Zhang, and Boris Ginsburg.
\newblock Shallow fusion of weighted finite-state transducer and language model for text normalization.
\newblock In \emph{Interspeech 2022}, pages 491--495, 2022.
\newblock \doi{10.21437/Interspeech.2022-11074}.

\bibitem[Bradley and Terry(1952)]{bradley1952rank}
Ralph~Allan Bradley and Milton~E. Terry.
\newblock Rank analysis of incomplete block designs: {I}. the method of paired comparisons.
\newblock \emph{Biometrika}, 39\penalty0 (3/4):\penalty0 324--345, 1952.
\newblock \doi{10.2307/2334029}.

\bibitem[Casanova et~al.(2024)Casanova, Davis, G{\"o}lge, G{\"o}knar, Gulea, Hart, Aljafari, Meyer, Morais, Olayemi, and Weber]{casanova2024xtts}
Edresson Casanova, Kelly Davis, Eren G{\"o}lge, G{\"o}rkem G{\"o}knar, Iulian Gulea, Logan Hart, Aya Aljafari, Joshua Meyer, Reuben Morais, Samuel Olayemi, and Julian Weber.
\newblock {XTTS}: a massively multilingual zero-shot text-to-speech model.
\newblock In \emph{Interspeech 2024}, pages 4978--4982, 2024.
\newblock \doi{10.21437/Interspeech.2024-2016}.

\bibitem[Chen et~al.(2024)Chen, Ye, Wu, Zhuo, Ceze, and Krishnamurthy]{chen2023punica}
Lequn Chen, Zihao Ye, Yongji Wu, Danyang Zhuo, Luis Ceze, and Arvind Krishnamurthy.
\newblock {Punica}: Multi-tenant {LoRA} serving.
\newblock In \emph{Proceedings of Machine Learning and Systems (MLSys)}, volume~6, pages 1--13, 2024.

\bibitem[Chen et~al.(2025{\natexlab{a}})Chen, Wang, Wu, Zhang, Zhou, Liu, Chen, Liu, Wang, Li, He, Zhao, and Wei]{chen2025valle}
Sanyuan Chen, Chengyi Wang, Yu~Wu, Ziqiang Zhang, Long Zhou, Shujie Liu, Zhuo Chen, Yanqing Liu, Huaming Wang, Jinyu Li, Lei He, Sheng Zhao, and Furu Wei.
\newblock Neural codec language models are zero-shot text to speech synthesizers.
\newblock \emph{IEEE Transactions on Audio, Speech and Language Processing}, 33:\penalty0 705--718, 2025{\natexlab{a}}.
\newblock \doi{10.1109/TASLPRO.2025.3530270}.

\bibitem[Chen et~al.(2025{\natexlab{b}})Chen, Niu, Ma, Deng, Wang, Zhao, Yu, and Chen]{chen2024f5tts}
Yushen Chen, Zhikang Niu, Ziyang Ma, Keqi Deng, Chunhui Wang, Jian Zhao, Kai Yu, and Xie Chen.
\newblock {F5-TTS}: A fairytaler that fakes fluent and faithful speech with flow matching.
\newblock In \emph{Proceedings of the 63rd Annual Meeting of the Association for Computational Linguistics (Volume 1: Long Papers)}, pages 6255--6271, 2025{\natexlab{b}}.
\newblock \doi{10.18653/v1/2025.acl-long.313}.

\bibitem[Cooper et~al.(2023)Cooper, Huang, Tsao, Wang, Toda, and Yamagishi]{cooper2023voicemos}
Erica Cooper, Wen-Chin Huang, Yu~Tsao, Hsin-Min Wang, Tomoki Toda, and Junichi Yamagishi.
\newblock The {VoiceMOS} challenge 2023: Zero-shot subjective speech quality prediction for multiple domains.
\newblock In \emph{2023 IEEE Automatic Speech Recognition and Understanding Workshop (ASRU)}, pages 1--7, 2023.
\newblock \doi{10.1109/ASRU57964.2023.10389763}.

\bibitem[Dao(2024)]{dao2024flashattention2}
Tri Dao.
\newblock {FlashAttention-2}: Faster attention with better parallelism and work partitioning.
\newblock In \emph{International Conference on Learning Representations (ICLR)}, 2024.
\newblock URL \url{https://arxiv.org/abs/2307.08691}.

\bibitem[Desplanques et~al.(2020)Desplanques, Thienpondt, and Demuynck]{desplanques2020ecapa}
Brecht Desplanques, Jenthe Thienpondt, and Kris Demuynck.
\newblock {ECAPA-TDNN}: Emphasized channel attention, propagation and aggregation in {TDNN} based speaker verification.
\newblock In \emph{Interspeech 2020}, pages 3830--3834, 2020.
\newblock \doi{10.21437/Interspeech.2020-2650}.

\bibitem[Du et~al.(2024)Du, Chen, Zhang, Hu, Lu, Yang, Hu, Zheng, Gu, Ma, Gao, and Yan]{du2024cosyvoice}
Zhihao Du, Qian Chen, Shiliang Zhang, Kai Hu, Heng Lu, Yexin Yang, Hangrui Hu, Siqi Zheng, Yue Gu, Ziyang Ma, Zhifu Gao, and Zhijie Yan.
\newblock {CosyVoice}: A scalable multilingual zero-shot text-to-speech synthesizer based on supervised semantic tokens.
\newblock arXiv:2407.05407, 2024.

\bibitem[Du et~al.(2025)Du, Gao, Wang, Yu, Zhao, Wang, Lv, Wang, Shi, An, Yang, Gao, and Zhang]{du2025cosyvoice3}
Zhihao Du, Changfeng Gao, Yuxuan Wang, Fan Yu, Tianyu Zhao, Hao Wang, Xiang Lv, Hui Wang, Chongjia Shi, Keyu An, Guanrou Yang, Zhifu Gao, and Shiliang Zhang.
\newblock {CosyVoice} 3: Towards in-the-wild speech generation via scaling-up and post-training.
\newblock \emph{arXiv preprint arXiv:2505.17589}, 2025.
\newblock URL \url{https://arxiv.org/abs/2505.17589}.

\bibitem[Ebden and Sproat(2015)]{ebden2015kestrel}
Peter Ebden and Richard Sproat.
\newblock The {K}estrel {TTS} text normalization system.
\newblock \emph{Natural Language Engineering}, 21\penalty0 (3):\penalty0 333--353, 2015.
\newblock \doi{10.1017/S1351324914000175}.

\bibitem[Galvez et~al.(2021)Galvez, Diamos, Ciro, Cer{\'o}n, Achorn, Gopi, Kanter, Lam, Mazumder, and Reddi]{galvez2021peoplesspeech}
Daniel Galvez, Greg Diamos, Juan Ciro, Juan~Felipe Cer{\'o}n, Keith Achorn, Anjali Gopi, David Kanter, Maximilian Lam, Mark Mazumder, and Vijay~Janapa Reddi.
\newblock The people's speech: A large-scale diverse {English} speech recognition dataset for commercial usage.
\newblock In \emph{Advances in Neural Information Processing Systems (NeurIPS) Datasets and Benchmarks Track}, 2021.
\newblock URL \url{https://arxiv.org/abs/2111.09344}.

\bibitem[Grabe and Low(2002)]{grabe2002npvi}
Esther Grabe and Ee~Ling Low.
\newblock Durational variability in speech and the rhythm class hypothesis.
\newblock In Carlos Gussenhoven and Natasha Warner, editors, \emph{Laboratory Phonology 7}, pages 515--546. Mouton de Gruyter, 2002.

\bibitem[He et~al.(2024)He, Shang, Wang, Li, Gu, Hua, Liu, Yang, Li, Shi, Wang, Chen, Zhang, and Wu]{he2024emilia}
Haorui He, Zengqiang Shang, Chaoren Wang, Xuyuan Li, Yicheng Gu, Hua Hua, Liwei Liu, Chen Yang, Jiaqi Li, Peiyang Shi, Yuancheng Wang, Kai Chen, Pengyuan Zhang, and Zhizheng Wu.
\newblock Emilia: An extensive, multilingual, and diverse speech dataset for large-scale speech generation.
\newblock In \emph{IEEE Spoken Language Technology Workshop (SLT)}, 2024.
\newblock URL \url{https://arxiv.org/abs/2407.05361}.

\bibitem[Hsu et~al.(2021)Hsu, Bolte, Tsai, Lakhotia, Salakhutdinov, and Mohamed]{hsu2021hubert}
Wei-Ning Hsu, Benjamin Bolte, Yao-Hung~Hubert Tsai, Kushal Lakhotia, Ruslan Salakhutdinov, and Abdelrahman Mohamed.
\newblock {HuBERT}: Self-supervised speech representation learning by masked prediction of hidden units.
\newblock \emph{IEEE/ACM Transactions on Audio, Speech, and Language Processing}, 29:\penalty0 3451--3460, 2021.
\newblock \doi{10.1109/TASLP.2021.3122291}.

\bibitem[Hu et~al.(2022)Hu, Shen, Wallis, Allen-Zhu, Li, Wang, Wang, and Chen]{hu2021lora}
Edward~J. Hu, Yelong Shen, Phillip Wallis, Zeyuan Allen-Zhu, Yuanzhi Li, Shean Wang, Lu~Wang, and Weizhu Chen.
\newblock {LoRA}: Low-rank adaptation of large language models.
\newblock In \emph{International Conference on Learning Representations (ICLR)}, 2022.

\bibitem[Hu et~al.(2026)Hu, Zhu, Lin, and {Qwen Team}]{hu2026qwen3tts}
Hang-Rui Hu, Xin-Fa Zhu, Jun-Yang Lin, and {Qwen Team}.
\newblock Qwen3-tts technical report.
\newblock \emph{arXiv preprint arXiv:2601.15621}, 2026.
\newblock URL \url{https://arxiv.org/abs/2601.15621}.

\bibitem[Huang and Toda(2026)]{huang2026attacking}
Wen-Chin Huang and Tomoki Toda.
\newblock Attacking {UTMOS}: Probing the robustness of a speech quality assessment model.
\newblock arXiv:2606.31105, 2026.
\newblock Accepted to IEEE SLT 2026.

\bibitem[Huang et~al.(2022)Huang, Cooper, Tsao, Wang, Toda, and Yamagishi]{huang2022voicemos}
Wen-Chin Huang, Erica Cooper, Yu~Tsao, Hsin-Min Wang, Tomoki Toda, and Junichi Yamagishi.
\newblock The {VoiceMOS} challenge 2022.
\newblock In \emph{Interspeech 2022}, pages 4536--4540, 2022.
\newblock \doi{10.21437/Interspeech.2022-970}.

\bibitem[Huang et~al.(2024)Huang, Fu, Cooper, Zezario, Toda, Wang, Yamagishi, and Tsao]{huang2024voicemos}
Wen-Chin Huang, Szu-Wei Fu, Erica Cooper, Ryandhimas~E. Zezario, Tomoki Toda, Hsin-Min Wang, Junichi Yamagishi, and Yu~Tsao.
\newblock The {VoiceMOS} challenge 2024: Beyond speech quality prediction.
\newblock In \emph{2024 IEEE Spoken Language Technology Workshop (SLT)}, pages 803--810, 2024.
\newblock \doi{10.1109/SLT61566.2024.10832295}.

\bibitem[Hwang et~al.(2021)Hwang, Yamamoto, Song, and Kim]{hwang2021ttsbytts}
Min-Jae Hwang, Ryuichi Yamamoto, Eunwoo Song, and Jae-Min Kim.
\newblock {TTS-by-TTS}: {TTS}-driven data augmentation for fast and high-quality speech synthesis.
\newblock In \emph{ICASSP 2021 -- 2021 IEEE International Conference on Acoustics, Speech and Signal Processing}, pages 6598--6602, 2021.
\newblock \doi{10.1109/ICASSP39728.2021.9414408}.

\bibitem[{Intelligence}(2026)]{designarena2026audiorealism}
{Intelligence}.
\newblock Audio realism benchmark ({Design Arena}).
\newblock Online blind pairwise human-preference leaderboard, snapshot dated December 4, 2026, 2026.
\newblock URL \url{https://www.designarena.ai/leaderboard?board=audiorealismbench&section=tts&tab=audio}.

\bibitem[{ITU-R}(2023)]{itu2023bs1770}
{ITU-R}.
\newblock Algorithms to measure audio programme loudness and true-peak audio level.
\newblock Recommendation ITU-R BS.1770-5, International Telecommunication Union, November 2023.
\newblock URL \url{https://www.itu.int/rec/R-REC-BS.1770}.

\bibitem[Kang et~al.(2024)Kang, Yang, Yao, Kuang, Yang, Guo, Lin, and Povey]{kang2024libriheavy}
Wei Kang, Xiaoyu Yang, Zengwei Yao, Fangjun Kuang, Yifan Yang, Liyong Guo, Long Lin, and Daniel Povey.
\newblock {LibriHeavy}: A 50,000 hours {ASR} corpus with punctuation casing and context.
\newblock In \emph{IEEE International Conference on Acoustics, Speech and Signal Processing (ICASSP)}, pages 10991--10995, 2024.
\newblock \doi{10.1109/ICASSP48485.2024.10446493}.

\bibitem[Kim et~al.(2020)Kim, Kim, Kong, and Yoon]{kim2020glowtts}
Jaehyeon Kim, Sungwon Kim, Jungil Kong, and Sungroh Yoon.
\newblock {Glow-TTS}: A generative flow for text-to-speech via monotonic alignment search.
\newblock In \emph{Advances in Neural Information Processing Systems}, volume~33, pages 8067--8077, 2020.

\bibitem[Kim et~al.(2021)Kim, Kong, and Son]{kim2021vits}
Jaehyeon Kim, Jungil Kong, and Juhee Son.
\newblock Conditional variational autoencoder with adversarial learning for end-to-end text-to-speech.
\newblock In \emph{Proceedings of the 38th International Conference on Machine Learning (ICML)}, volume 139 of \emph{Proceedings of Machine Learning Research}, pages 5530--5540, 2021.

\bibitem[Kirkland et~al.(2023)Kirkland, Mehta, Lameris, Henter, Sz{\'e}kely, and Gustafson]{kirkland2023mospit}
Ambika Kirkland, Shivam Mehta, Harm Lameris, Gustav~Eje Henter, {\'E}va Sz{\'e}kely, and Joakim Gustafson.
\newblock Stuck in the {MOS} pit: A critical analysis of {MOS} test methodology in {TTS} evaluation.
\newblock In \emph{12th ISCA Speech Synthesis Workshop (SSW 2023)}, pages 41--47, 2023.
\newblock \doi{10.21437/SSW.2023-7}.

\bibitem[Klein and {SYSTRAN}(2023)]{fasterwhisper}
Guillaume Klein and {SYSTRAN}.
\newblock {faster-whisper}: Faster {Whisper} transcription with {CTranslate2}.
\newblock \url{https://github.com/SYSTRAN/faster-whisper}, 2023.

\bibitem[Koizumi et~al.(2023)Koizumi, Zen, Karita, Ding, Yatabe, Morioka, Bacchiani, Zhang, Han, and Bapna]{koizumi2023librittsr}
Yuma Koizumi, Heiga Zen, Shigeki Karita, Yifan Ding, Kohei Yatabe, Nobuyuki Morioka, Michiel Bacchiani, Yu~Zhang, Wei Han, and Ankur Bapna.
\newblock {LibriTTS-R}: A restored multi-speaker text-to-speech corpus.
\newblock In \emph{Proceedings of Interspeech}, pages 5496--5500, 2023.
\newblock \doi{10.21437/Interspeech.2023-1584}.

\bibitem[Kong et~al.(2020)Kong, Kim, and Bae]{kong2020hifigan}
Jungil Kong, Jaehyeon Kim, and Jaekyoung Bae.
\newblock {HiFi-GAN}: Generative adversarial networks for efficient and high fidelity speech synthesis.
\newblock In \emph{Advances in Neural Information Processing Systems}, volume~33, pages 17022--17033, 2020.

\bibitem[Kumar et~al.(2023)Kumar, Seetharaman, Luebs, Kumar, and Kumar]{kumar2023dac}
Rithesh Kumar, Prem Seetharaman, Alejandro Luebs, Ishaan Kumar, and Kundan Kumar.
\newblock High-fidelity audio compression with improved {RVQGAN}.
\newblock In \emph{Advances in Neural Information Processing Systems (NeurIPS)}, volume~36, pages 27980--27993, 2023.

\bibitem[Kwon et~al.(2023)Kwon, Li, Zhuang, Sheng, Zheng, Yu, Gonzalez, Zhang, and Stoica]{kwon2023vllm}
Woosuk Kwon, Zhuohan Li, Siyuan Zhuang, Ying Sheng, Lianmin Zheng, Cody~Hao Yu, Joseph~E. Gonzalez, Hao Zhang, and Ion Stoica.
\newblock Efficient memory management for large language model serving with {PagedAttention}.
\newblock In \emph{Proceedings of the 29th Symposium on Operating Systems Principles (SOSP)}, pages 611--626, 2023.
\newblock \doi{10.1145/3600006.3613165}.

\bibitem[Langman et~al.(2025)Langman, Yang, Li, and Ginsburg]{langman2025hifitts2}
Ryan Langman, Xuesong Yang, Jason Li, and Boris Ginsburg.
\newblock {HiFiTTS}-2: A large-scale high bandwidth speech dataset.
\newblock In \emph{Proceedings of Interspeech}, 2025.
\newblock URL \url{https://arxiv.org/abs/2506.04152}.

\bibitem[{Le Maguer} et~al.(2024){Le Maguer}, King, and Harte]{lemaguer2024limits}
S{\'e}bastien {Le Maguer}, Simon King, and Naomi Harte.
\newblock The limits of the mean opinion score for speech synthesis evaluation.
\newblock \emph{Computer Speech \& Language}, 84:\penalty0 101577, 2024.
\newblock \doi{10.1016/j.csl.2023.101577}.

\bibitem[Li et~al.(2023{\natexlab{a}})Li, Takamichi, Saeki, Chen, Shiota, and Watanabe]{li2024yodas}
Xinjian Li, Shinnosuke Takamichi, Takaaki Saeki, William Chen, Sayaka Shiota, and Shinji Watanabe.
\newblock {YODAS}: {Y}outube-oriented dataset for audio and speech.
\newblock In \emph{2023 IEEE Automatic Speech Recognition and Understanding Workshop (ASRU)}, pages 1--8, 2023{\natexlab{a}}.
\newblock \doi{10.1109/ASRU57964.2023.10389689}.

\bibitem[Li et~al.(2023{\natexlab{b}})Li, Han, Raghavan, Mischler, and Mesgarani]{li2023styletts2}
Yinghao~Aaron Li, Cong Han, Vinay~S. Raghavan, Gavin Mischler, and Nima Mesgarani.
\newblock {StyleTTS 2}: Towards human-level text-to-speech through style diffusion and adversarial training with large speech language models.
\newblock In \emph{Advances in Neural Information Processing Systems}, volume~36, pages 19594--19621, 2023{\natexlab{b}}.

\bibitem[Lin et~al.(2025)Lin, Wang, and {FreedomIntelligence Team}]{lin2025deear}
Zhiyu Lin, Benyou Wang, and {FreedomIntelligence Team}.
\newblock Decoding the ear: A framework for objectifying expressiveness from human preference through efficient alignment.
\newblock \emph{arXiv preprint arXiv:2510.20513}, 2025.
\newblock URL \url{https://arxiv.org/abs/2510.20513}.

\bibitem[Lipman et~al.(2023)Lipman, Chen, Ben-Hamu, Nickel, and Le]{lipman2023flow}
Yaron Lipman, Ricky T.~Q. Chen, Heli Ben-Hamu, Maximilian Nickel, and Matt Le.
\newblock Flow matching for generative modeling.
\newblock In \emph{International Conference on Learning Representations (ICLR)}, 2023.

\bibitem[Liu et~al.(2023)Liu, Gong, and Liu]{liu2023rectified}
Xingchao Liu, Chengyue Gong, and Qiang Liu.
\newblock Flow straight and fast: Learning to generate and transfer data with rectified flow.
\newblock In \emph{International Conference on Learning Representations (ICLR)}, 2023.

\bibitem[Liu et~al.(2025)Liu, Chen, Li, Qi, Pang, Du, Lee, and Lin]{liu2025drgrpo}
Zichen Liu, Changyu Chen, Wenjun Li, Penghui Qi, Tianyu Pang, Chao Du, Wee~Sun Lee, and Min Lin.
\newblock Understanding {R1}-zero-like training: A critical perspective.
\newblock \emph{arXiv preprint arXiv:2503.20783}, 2025.
\newblock URL \url{https://arxiv.org/abs/2503.20783}.

\bibitem[Loshchilov and Hutter(2019)]{loshchilov2019adamw}
Ilya Loshchilov and Frank Hutter.
\newblock Decoupled weight decay regularization.
\newblock In \emph{International Conference on Learning Representations (ICLR)}, 2019.

\bibitem[Mehta et~al.(2024)Mehta, Tu, Beskow, Sz{\'e}kely, and Henter]{mehta2024matcha}
Shivam Mehta, Ruibo Tu, Jonas Beskow, {\'E}va Sz{\'e}kely, and Gustav~Eje Henter.
\newblock {Matcha-TTS}: A fast {TTS} architecture with conditional flow matching.
\newblock In \emph{ICASSP 2024 -- 2024 IEEE International Conference on Acoustics, Speech and Signal Processing}, pages 11341--11345, 2024.
\newblock \doi{10.1109/ICASSP48485.2024.10448291}.

\bibitem[Minixhofer et~al.(2024)Minixhofer, Klejch, and Bell]{minixhofer2024ttsds}
Christoph Minixhofer, Ond{\v{r}}ej Klejch, and Peter Bell.
\newblock {TTSDS} -- text-to-speech distribution score.
\newblock In \emph{2024 IEEE Spoken Language Technology Workshop (SLT)}, pages 766--773, 2024.
\newblock \doi{10.1109/SLT61566.2024.10832178}.

\bibitem[Minixhofer et~al.(2026)Minixhofer, Klejch, and Bell]{minixhofer2026ttsds2}
Christoph Minixhofer, Ond{\v{r}}ej Klejch, and Peter Bell.
\newblock {TTSDS2}: Resources and benchmark for evaluating human-quality text to speech systems.
\newblock In \emph{International Conference on Learning Representations (ICLR)}, pages 29228--29247, 2026.

\bibitem[Morise et~al.(2016)Morise, Yokomori, and Ozawa]{morise2016world}
Masanori Morise, Fumiya Yokomori, and Kenji Ozawa.
\newblock {WORLD}: A vocoder-based high-quality speech synthesis system for real-time applications.
\newblock \emph{IEICE Transactions on Information and Systems}, E99.D\penalty0 (7):\penalty0 1877--1884, 2016.
\newblock \doi{10.1587/transinf.2015EDP7457}.

\bibitem[Pamuk et~al.(2026)Pamuk, Yent{\"u}r, Bayrak, {\"O}zt{\"u}rk, and Yavuz]{pamuk2026freyatts}
Ahmet~Erdem Pamuk, {\"O}mer Yent{\"u}r, Ahmet~Tunga Bayrak, Yavuz Alp~Sencer {\"O}zt{\"u}rk, and Mustafa Yavuz.
\newblock {FreyaTTS}: A compact tokenizer-free flow-matching transformer for {T}urkish-first speech synthesis.
\newblock \href{https://arxiv.org/abs/2607.09530}{arXiv:2607.09530}, 2026.

\bibitem[{PatientDesk AI}(2026)]{antalia2026mini}
{PatientDesk AI}.
\newblock {Antalia-2 Mini}: A small {T}urkish text-to-speech model.
\newblock \url{https://huggingface.co/cloud0day3/antalia-mini}, 2026.
\newblock Version 1.0.1.

\bibitem[Pratap et~al.(2020)Pratap, Xu, Sriram, Synnaeve, and Collobert]{pratap2020mls}
Vineel Pratap, Qiantong Xu, Anuroop Sriram, Gabriel Synnaeve, and Ronan Collobert.
\newblock {MLS}: A large-scale multilingual dataset for speech research.
\newblock In \emph{Proceedings of Interspeech}, pages 2757--2761, 2020.
\newblock \doi{10.21437/Interspeech.2020-2826}.

\bibitem[Radford et~al.(2023)Radford, Kim, Xu, Brockman, McLeavey, and Sutskever]{radford2022whisper}
Alec Radford, Jong~Wook Kim, Tao Xu, Greg Brockman, Christine McLeavey, and Ilya Sutskever.
\newblock Robust speech recognition via large-scale weak supervision.
\newblock In \emph{Proceedings of the 40th International Conference on Machine Learning (ICML)}, volume 202 of \emph{Proceedings of Machine Learning Research}, pages 28492--28518, 2023.

\bibitem[Rafailov et~al.(2023)Rafailov, Sharma, Mitchell, Manning, Ermon, and Finn]{rafailov2023dpo}
Rafael Rafailov, Archit Sharma, Eric Mitchell, Christopher~D. Manning, Stefano Ermon, and Chelsea Finn.
\newblock Direct preference optimization: Your language model is secretly a reward model.
\newblock In \emph{Advances in Neural Information Processing Systems (NeurIPS)}, volume~36, pages 53728--53741, 2023.

\bibitem[Ragano et~al.(2024)Ragano, Skoglund, and Hines]{ragano2024scoreq}
Alessandro Ragano, Jan Skoglund, and Andrew Hines.
\newblock {SCOREQ}: Speech quality assessment with contrastive regression.
\newblock In \emph{Advances in Neural Information Processing Systems (NeurIPS)}, volume~37, 2024.
\newblock URL \url{https://arxiv.org/abs/2410.06675}.

\bibitem[Ravanelli et~al.(2021)Ravanelli, Parcollet, Plantinga, Rouhe, Cornell, Lugosch, Subakan, Dawalatabad, Heba, Zhong, Chou, Yeh, Fu, Liao, Rastorgueva, Grondin, Aris, Na, Gao, Mori, and Bengio]{ravanelli2021speechbrain}
Mirco Ravanelli, Titouan Parcollet, Peter Plantinga, Aku Rouhe, Samuele Cornell, Loren Lugosch, Cem Subakan, Nauman Dawalatabad, Abdelwahab Heba, Jianyuan Zhong, Ju-Chieh Chou, Sung-Lin Yeh, Szu-Wei Fu, Chien-Feng Liao, Elena Rastorgueva, Fran{\c{c}}ois Grondin, William Aris, Hwidong Na, Yan Gao, Renato~De Mori, and Yoshua Bengio.
\newblock {SpeechBrain}: A general-purpose speech toolkit.
\newblock arXiv:2106.04624, 2021.

\bibitem[Reddy et~al.(2021)Reddy, Gopal, and Cutler]{reddy2021dnsmos}
Chandan K.~A. Reddy, Vishak Gopal, and Ross Cutler.
\newblock {DNSMOS}: A non-intrusive perceptual objective speech quality metric to evaluate noise suppressors.
\newblock In \emph{ICASSP 2021 -- 2021 IEEE International Conference on Acoustics, Speech and Signal Processing}, pages 6493--6497, 2021.
\newblock \doi{10.1109/ICASSP39728.2021.9414878}.

\bibitem[Rekesh et~al.(2023)Rekesh, Koluguri, Kriman, Majumdar, Noroozi, Huang, Hrinchuk, Puvvada, Kumar, Balam, and Ginsburg]{rekesh2023fastconformer}
Dima Rekesh, Nithin~Rao Koluguri, Samuel Kriman, Somshubra Majumdar, Vahid Noroozi, He~Huang, Oleksii Hrinchuk, Krishna Puvvada, Ankur Kumar, Jagadeesh Balam, and Boris Ginsburg.
\newblock Fast conformer with linearly scalable attention for efficient speech recognition.
\newblock In \emph{IEEE Automatic Speech Recognition and Understanding Workshop (ASRU)}, 2023.
\newblock URL \url{https://arxiv.org/abs/2305.05084}.

\bibitem[Ren et~al.(2021)Ren, Hu, Tan, Qin, Zhao, Zhao, and Liu]{ren2021fastspeech2}
Yi~Ren, Chenxu Hu, Xu~Tan, Tao Qin, Sheng Zhao, Zhou Zhao, and Tie-Yan Liu.
\newblock {FastSpeech 2}: Fast and high-quality end-to-end text to speech.
\newblock In \emph{International Conference on Learning Representations (ICLR)}, 2021.

\bibitem[Saeki et~al.(2022)Saeki, Xin, Nakata, Koriyama, Takamichi, and Saruwatari]{saeki2022utmos}
Takaaki Saeki, Detai Xin, Wataru Nakata, Tomoki Koriyama, Shinnosuke Takamichi, and Hiroshi Saruwatari.
\newblock {UTMOS}: {UTokyo-SaruLab} system for {VoiceMOS} challenge 2022.
\newblock In \emph{Interspeech 2022}, pages 4521--4525, 2022.
\newblock \doi{10.21437/Interspeech.2022-439}.

\bibitem[{San Roman} et~al.(2024){San Roman}, Fernandez, D{\'e}fossez, Furon, Tran, and Elsahar]{sanroman2024audioseal}
Robin {San Roman}, Pierre Fernandez, Alexandre D{\'e}fossez, Teddy Furon, Tuan Tran, and Hady Elsahar.
\newblock Proactive detection of voice cloning with localized watermarking.
\newblock In \emph{Proceedings of the 41st International Conference on Machine Learning (ICML)}, volume 235 of \emph{Proceedings of Machine Learning Research}, pages 43180--43196, 2024.

\bibitem[Saygili et~al.(2026{\natexlab{a}})Saygili, Kaplaner, Ozgul, and Koktas]{saygili2026alania2}
Sezgin Saygili, Emre Kaplaner, Oncel Ozgul, and Fikri~San Koktas.
\newblock Alania-2: Turkish text-to-speech with instant and fine-tuned voice cloning.
\newblock PatientDesk AI Technical Report, 2026{\natexlab{a}}.
\newblock URL \url{https://speech.patientdesk.ai}.

\bibitem[Saygili et~al.(2026{\natexlab{b}})Saygili, Kaplaner, Ozgul, and Koktas]{saygili2026detector}
Sezgin Saygili, Emre Kaplaner, Oncel Ozgul, and Fikri~San Koktas.
\newblock {TTS} contamination detector and {Emilia-YODAS} synthetic speech audit.
\newblock Hugging Face model \texttt{cloud0day3/tts-contamination-detector} and dataset \texttt{cloud0day3/emilia-yodas-tts-contamination}, 2026{\natexlab{b}}.
\newblock URL \url{https://huggingface.co/cloud0day3/tts-contamination-detector}.

\bibitem[Sen(1968)]{sen1968estimates}
Pranab~Kumar Sen.
\newblock Estimates of the regression coefficient based on {Kendall}'s tau.
\newblock \emph{Journal of the American Statistical Association}, 63\penalty0 (324):\penalty0 1379--1389, 1968.
\newblock \doi{10.1080/01621459.1968.10480934}.

\bibitem[Shao et~al.(2024)Shao, Wang, Zhu, Xu, Song, Bi, Zhang, Zhang, Li, Wu, and Guo]{shao2024deepseekmath}
Zhihong Shao, Peiyi Wang, Qihao Zhu, Runxin Xu, Junxiao Song, Xiao Bi, Haowei Zhang, Mingchuan Zhang, Y.~K. Li, Y.~Wu, and Daya Guo.
\newblock {DeepSeekMath}: Pushing the limits of mathematical reasoning in open language models.
\newblock \emph{arXiv preprint arXiv:2402.03300}, 2024.
\newblock URL \url{https://arxiv.org/abs/2402.03300}.

\bibitem[Shazeer(2020)]{shazeer2020glu}
Noam Shazeer.
\newblock {GLU} variants improve transformer.
\newblock arXiv:2002.05202, 2020.

\bibitem[Shen et~al.(2018)Shen, Pang, Weiss, Schuster, Jaitly, Yang, Chen, Zhang, Wang, Skerry-Ryan, Saurous, Agiomyrgiannakis, and Wu]{shen2018tacotron2}
Jonathan Shen, Ruoming Pang, Ron~J. Weiss, Mike Schuster, Navdeep Jaitly, Zongheng Yang, Zhifeng Chen, Yu~Zhang, Yuxuan Wang, R.~J. Skerry-Ryan, Rif~A. Saurous, Yannis Agiomyrgiannakis, and Yonghui Wu.
\newblock Natural {TTS} synthesis by conditioning {WaveNet} on mel spectrogram predictions.
\newblock In \emph{2018 IEEE International Conference on Acoustics, Speech and Signal Processing (ICASSP)}, pages 4779--4783, 2018.
\newblock \doi{10.1109/ICASSP.2018.8461368}.

\bibitem[Sheng et~al.(2024)Sheng, Cao, Li, Hooper, Lee, Yang, Chou, Zhu, Zheng, Keutzer, Gonzalez, and Stoica]{sheng2023slora}
Ying Sheng, Shiyi Cao, Dacheng Li, Coleman Hooper, Nicholas Lee, Shuo Yang, Christopher Chou, Banghua Zhu, Lianmin Zheng, Kurt Keutzer, Joseph~E. Gonzalez, and Ion Stoica.
\newblock {SLoRA}: Scalable serving of thousands of {LoRA} adapters.
\newblock In \emph{Proceedings of Machine Learning and Systems (MLSys)}, volume~6, pages 296--311, 2024.

\bibitem[Siuzdak(2024)]{siuzdak2024vocos}
Hubert Siuzdak.
\newblock {Vocos}: Closing the gap between time-domain and {F}ourier-based neural vocoders for high-quality audio synthesis.
\newblock In \emph{International Conference on Learning Representations (ICLR)}, pages 25719--25733, 2024.

\bibitem[Siuzdak et~al.(2024)Siuzdak, Gr{\"o}tschla, and Lanzend{\"o}rfer]{siuzdak2024snac}
Hubert Siuzdak, Florian Gr{\"o}tschla, and Luca~A. Lanzend{\"o}rfer.
\newblock {SNAC}: Multi-scale neural audio codec.
\newblock arXiv:2410.14411, 2024.

\bibitem[Song et~al.(2022)Song, Yamamoto, Kwon, Song, Hwang, Oh, Yoon, Kim, and Kim]{song2022ttsbytts2}
Eunwoo Song, Ryuichi Yamamoto, Ohsung Kwon, Chan-Ho Song, Min-Jae Hwang, Suhyeon Oh, Hyun-Wook Yoon, Jin-Seob Kim, and Jae-Min Kim.
\newblock {TTS-by-TTS 2}: Data-selective augmentation for neural speech synthesis using ranking support vector machine with variational autoencoder.
\newblock In \emph{Interspeech 2022}, pages 1941--1945, 2022.
\newblock \doi{10.21437/Interspeech.2022-10134}.

\bibitem[Sproat and Jaitly(2016)]{sproat2016rnn}
Richard Sproat and Navdeep Jaitly.
\newblock {RNN} approaches to text normalization: A challenge.
\newblock \href{https://arxiv.org/abs/1611.00068}{arXiv:1611.00068}, 2016.

\bibitem[Sproat et~al.(2001)Sproat, Black, Chen, Kumar, Ostendorf, and Richards]{sproat2001normalization}
Richard Sproat, Alan~W. Black, Stanley Chen, Shankar Kumar, Mari Ostendorf, and Christopher Richards.
\newblock Normalization of non-standard words.
\newblock \emph{Computer Speech \& Language}, 15\penalty0 (3):\penalty0 287--333, 2001.
\newblock \doi{10.1006/csla.2001.0169}.

\bibitem[Steinmetz and Reiss(2021)]{steinmetz2021pyloudnorm}
Christian~J. Steinmetz and Joshua~D. Reiss.
\newblock pyloudnorm: A simple yet flexible loudness meter in {Python}.
\newblock In \emph{150th Audio Engineering Society Convention}, 2021.

\bibitem[Su et~al.(2024)Su, Ahmed, Lu, Pan, Bo, and Liu]{su2024roformer}
Jianlin Su, Murtadha Ahmed, Yu~Lu, Shengfeng Pan, Wen Bo, and Yunfeng Liu.
\newblock {RoFormer}: Enhanced transformer with rotary position embedding.
\newblock \emph{Neurocomputing}, 568:\penalty0 127063, 2024.
\newblock \doi{10.1016/j.neucom.2023.127063}.

\bibitem[Takagi et~al.(2026)Takagi, Kawamura, Shimizu, and Shirahata]{takagi2026discrepancies}
Masato Takagi, Masaya Kawamura, Reo Shimizu, and Yuma Shirahata.
\newblock Investigating human-model discrepancies in speech quality assessment via acoustic and prosodic perturbations.
\newblock In \emph{Interspeech 2026}, pages 3528--3532, 2026.
\newblock \doi{10.21437/Interspeech.2026-1478}.

\bibitem[Taylor and Richmond(2021)]{taylor2021confidence}
Jason Taylor and Korin Richmond.
\newblock Confidence intervals for {ASR}-based {TTS} evaluation.
\newblock In \emph{Interspeech 2021}, pages 2791--2795, 2021.
\newblock \doi{10.21437/Interspeech.2021-2203}.

\bibitem[Tillet et~al.(2019)Tillet, Kung, and Cox]{tillet2019triton}
Philippe Tillet, H.~T. Kung, and David Cox.
\newblock Triton: An intermediate language and compiler for tiled neural network computations.
\newblock In \emph{Proceedings of the 3rd ACM SIGPLAN International Workshop on Machine Learning and Programming Languages (MAPL)}, pages 10--19, 2019.
\newblock \doi{10.1145/3315508.3329973}.

\bibitem[Tjandra et~al.(2025)Tjandra, Wu, Guo, Hoffman, Ellis, Vyas, Shi, Chen, Le, Zacharov, Wood, Lee, and Hsu]{tjandra2025audiobox}
Andros Tjandra, Yi-Chiao Wu, Baishan Guo, John Hoffman, Brian Ellis, Apoorv Vyas, Bowen Shi, Sanyuan Chen, Matt Le, Nick Zacharov, Carleigh Wood, Ann Lee, and Wei-Ning Hsu.
\newblock Meta audiobox aesthetics: Unified automatic quality assessment for speech, music, and sound.
\newblock \emph{arXiv preprint arXiv:2502.05139}, 2025.
\newblock URL \url{https://arxiv.org/abs/2502.05139}.

\bibitem[Wilson(1927)]{wilson1927probable}
Edwin~B. Wilson.
\newblock Probable inference, the law of succession, and statistical inference.
\newblock \emph{Journal of the American Statistical Association}, 22\penalty0 (158):\penalty0 209--212, 1927.
\newblock \doi{10.1080/01621459.1927.10502953}.

\bibitem[Wong et~al.(2025)Wong, Alshehri, Kao, and He]{wong2025polynorm}
Michel Wong, Ali Alshehri, Sophia Kao, and Haotian He.
\newblock {PolyNorm}: Few-shot {LLM}-based text normalization for text-to-speech.
\newblock In \emph{Proceedings of the 2025 Conference on Empirical Methods in Natural Language Processing: Industry Track}, pages 77--85, 2025.
\newblock \doi{10.18653/v1/2025.emnlp-industry.6}.

\bibitem[Wortsman et~al.(2022{\natexlab{a}})Wortsman, Ilharco, Gadre, Roelofs, Gontijo-Lopes, Morcos, Namkoong, Farhadi, Carmon, Kornblith, and Schmidt]{wortsman2022soups}
Mitchell Wortsman, Gabriel Ilharco, Samir~Ya Gadre, Rebecca Roelofs, Raphael Gontijo-Lopes, Ari~S. Morcos, Hongseok Namkoong, Ali Farhadi, Yair Carmon, Simon Kornblith, and Ludwig Schmidt.
\newblock Model soups: Averaging weights of multiple fine-tuned models improves accuracy without increasing inference time.
\newblock In \emph{Proceedings of the 39th International Conference on Machine Learning (ICML)}, volume 162, pages 23965--23998, 2022{\natexlab{a}}.

\bibitem[Wortsman et~al.(2022{\natexlab{b}})Wortsman, Ilharco, Kim, Li, Kornblith, Roelofs, Lopes, Hajishirzi, Farhadi, Namkoong, and Schmidt]{wortsman2022wiseft}
Mitchell Wortsman, Gabriel Ilharco, Jong~Wook Kim, Mike Li, Simon Kornblith, Rebecca Roelofs, Raphael~Gontijo Lopes, Hannaneh Hajishirzi, Ali Farhadi, Hongseok Namkoong, and Ludwig Schmidt.
\newblock Robust fine-tuning of zero-shot models.
\newblock In \emph{Proceedings of the IEEE/CVF Conference on Computer Vision and Pattern Recognition (CVPR)}, pages 7959--7971, 2022{\natexlab{b}}.
\newblock \doi{10.1109/CVPR52688.2022.00780}.

\bibitem[Woszczyk et~al.(2026)Woszczyk, Triantafyllopoulos, Miniota, Sz{\'e}kely, and Schuller]{woszczyk2026natural}
Dominika Woszczyk, Andreas Triantafyllopoulos, Jura Miniota, {\'E}va Sz{\'e}kely, and Bjoern Schuller.
\newblock Is natural always appropriate? {I}nvestigating naturalness and appropriateness across different domains for {TTS} evaluation.
\newblock In \emph{Interspeech 2026}, pages 2510--2514, 2026.
\newblock \doi{10.21437/Interspeech.2026-3392}.

\bibitem[Xu et~al.(2023)Xu, Jia, Majumdar, Watanabe, and Ginsburg]{xu2023tdt}
Hainan Xu, Fei Jia, Somshubra Majumdar, Shinji Watanabe, and Boris Ginsburg.
\newblock Efficient sequence transduction by jointly predicting tokens and durations.
\newblock In \emph{Proceedings of the 40th International Conference on Machine Learning (ICML)}, volume 202, pages 38462--38477, 2023.
\newblock URL \url{https://arxiv.org/abs/2304.06795}.

\bibitem[Yamagishi et~al.(2019)Yamagishi, Veaux, and MacDonald]{yamagishi2019vctk}
Junichi Yamagishi, Christophe Veaux, and Kirsten MacDonald.
\newblock {CSTR VCTK} corpus: English multi-speaker corpus for {CSTR} voice cloning toolkit (version 0.92).
\newblock University of Edinburgh, Centre for Speech Technology Research, 2019.

\bibitem[Yang et~al.(2025)Yang, Li, Yang, Zhang, Hui, Zheng, Yu, Gao, Huang, Lv, Zheng, Liu, Zhou, Huang, Hu, Ge, Wei, Lin, Tang, Yang, Tu, Zhang, Yang, Yang, Zhou, Zhou, Lin, Dang, Bao, Yang, Yu, Deng, Li, Xue, Li, Zhang, Wang, Zhu, Men, Gao, Liu, Luo, Li, Tang, Yin, Ren, Wang, Zhang, Ren, Fan, Su, Zhang, Zhang, Wan, Liu, Wang, Cui, Zhang, Zhou, and Qiu]{yang2025qwen3}
An~Yang, Anfeng Li, Baosong Yang, Beichen Zhang, Binyuan Hui, Bo~Zheng, Bowen Yu, Chang Gao, Chengen Huang, Chenxu Lv, Chujie Zheng, Dayiheng Liu, Fan Zhou, Fei Huang, Feng Hu, Hao Ge, Haoran Wei, Huan Lin, Jialong Tang, Jian Yang, Jianhong Tu, Jianwei Zhang, Jianxin Yang, Jiaxi Yang, Jing Zhou, Jingren Zhou, Junyang Lin, Kai Dang, Keqin Bao, Kexin Yang, Le~Yu, Lianghao Deng, Mei Li, Mingfeng Xue, Mingze Li, Pei Zhang, Peng Wang, Qin Zhu, Rui Men, Ruize Gao, Shixuan Liu, Shuang Luo, Tianhao Li, Tianyi Tang, Wenbiao Yin, Xingzhang Ren, Xinyu Wang, Xinyu Zhang, Xuancheng Ren, Yang Fan, Yang Su, Yichang Zhang, Yinger Zhang, Yu~Wan, Yuqiong Liu, Zekun Wang, Zeyu Cui, Zhenru Zhang, Zhipeng Zhou, and Zihan Qiu.
\newblock {Qwen3} technical report.
\newblock arXiv:2505.09388, 2025.

\bibitem[Zhang et~al.(2022)Zhang, Wu, Peng, Song, Yao, Lv, Xie, Yang, Pan, and Niu]{zhang2022wetext}
Binbin Zhang, Di~Wu, Zhendong Peng, Xingchen Song, Zhuoyuan Yao, Hang Lv, Lei Xie, Chao Yang, Fuping Pan, and Jianwei Niu.
\newblock {WeNet} 2.0: More productive end-to-end speech recognition toolkit.
\newblock In \emph{Proceedings of Interspeech}, pages 1661--1665, 2022.
\newblock \doi{10.21437/Interspeech.2022-10899}.

\bibitem[Zhang et~al.(2019)Zhang, Sproat, Ng, Stahlberg, Peng, Gorman, and Roark]{zhang2019neural}
Hao Zhang, Richard Sproat, Axel~H. Ng, Felix Stahlberg, Xiaochang Peng, Kyle Gorman, and Brian Roark.
\newblock Neural models of text normalization for speech applications.
\newblock \emph{Computational Linguistics}, 45\penalty0 (2):\penalty0 293--337, 2019.
\newblock \doi{10.1162/coli_a_00349}.

\bibitem[Zhang et~al.(2026)Zhang, Wang, Liao, Li, Wang, Wang, Jia, Chen, Li, Chen, and Wu]{zhang2026speechjudge}
Xueyao Zhang, Chaoren Wang, Huan Liao, Ziniu Li, Yuancheng Wang, Li~Wang, Dongya Jia, Yuanzhe Chen, Xiulin Li, Zhuo Chen, and Zhizheng Wu.
\newblock {SpeechJudge}: Towards human-level judgment for speech naturalness.
\newblock In \emph{International Conference on Learning Representations (ICLR)}, pages 86261--86292, 2026.

\bibitem[Zhang et~al.(2021{\natexlab{a}})Zhang, Bakhturina, and Ginsburg]{zhang2021nemotn}
Yang Zhang, Evelina Bakhturina, and Boris Ginsburg.
\newblock {NeMo} ({I}nverse) text normalization: From development to production.
\newblock In \emph{Interspeech 2021}, pages 4857--4859, 2021{\natexlab{a}}.
\newblock \url{https://www.isca-archive.org/interspeech_2021/zhang21ja_interspeech.html}.

\bibitem[Zhang et~al.(2021{\natexlab{b}})Zhang, Bakhturina, Gorman, and Ginsburg]{zhang2021nemo}
Yang Zhang, Evelina Bakhturina, Kyle Gorman, and Boris Ginsburg.
\newblock {NeMo} inverse text normalization: From development to production.
\newblock In \emph{Interspeech 2021}, pages 4468--4472, 2021{\natexlab{b}}.
\newblock \doi{10.21437/Interspeech.2021-1571}.

\bibitem[Zhou et~al.(2025)Zhou, Zeng, Liu, Li, Yu, Wang, Ye, Sun, Gui, Li, Wu, and Liu]{zhou2025voxcpm}
Yixuan Zhou, Guoyang Zeng, Xin Liu, Xiang Li, Renjie Yu, Ziyang Wang, Runchuan Ye, Weiyue Sun, Jiancheng Gui, Kehan Li, Zhiyong Wu, and Zhiyuan Liu.
\newblock {VoxCPM}: Tokenizer-free {TTS} for context-aware speech generation and true-to-life voice cloning.
\newblock \href{https://arxiv.org/abs/2509.24650}{arXiv:2509.24650}, 2025.
\newblock Published as ``Hierarchical Semantic-Acoustic Modeling via Semi-Discrete Residual Representations for Expressive End-to-End Speech Synthesis'' at ICLR 2026.

\bibitem[Zhou et~al.(2026)Zhou, Zeng, Liu, Li, Yu, Gui, Wu, Wang, Shen, Ye, Zhang, Zhou, Bai, Sun, Deng, Shi, Wu, and Liu]{zhou2026voxcpm2}
Yixuan Zhou, Guoyang Zeng, Xin Liu, Xiang Li, Renjie Yu, Jiancheng Gui, Jiaheng Wu, Ziyang Wang, Xudong Shen, Runchuan Ye, Zhisheng Zhang, Jiuyang Zhou, Bingsong Bai, Weiyue Sun, Mengyuan Deng, Qundong Shi, Zhiyong Wu, and Zhiyuan Liu.
\newblock {VoxCPM2} technical report.
\newblock \href{https://arxiv.org/abs/2606.06928}{arXiv:2606.06928}, 2026.

\end{thebibliography}
\clearpage
\appendix
% Appendix A: Release artifact manifest (exact SHA-256 and byte sizes) and quickstart snippets.

\section{Release manifest and quickstart}
\label{app:artifacts}

\standfirst{Every weight tensor in Spero-1 ships as SHA-256 verified FP32 \code{.safetensors} on top of pinned base revision \code{fd4b254389122332181a7c3db7f27e918eec64e3}.}

Table~\ref{tab:manifest} lists the exact file sizes, tensor counts, parameter counts, and SHA-256 digests published in \code{weights/manifest.json} inside \url{https://huggingface.co/cloud0day3/spero-1} (version \code{spero-1.0}, Apache-2.0). At load time, \code{spero\_tts} verifies every digest before pre-merging the requested voice onto \code{Qwen/Qwen3-TTS-12Hz-1.7B-Base} in FP32 on CPU and caching BF16 snapshots for zero-VRAM CUDA-graph switching.

\begin{table}[h!]
\centering
\caption{\textbf{Published weight manifest (\code{weights/manifest.json}) for \code{cloud0day3/spero-1}.} Total weight payload across the four FP32 \code{.safetensors} files is 461,818,976 bytes (461.82\,MB; 1,388 tensors; 115,412,992 parameters).}
\label{tab:manifest}
\tabfont
\begin{tabularx}{\textwidth}{@{}p{33mm} R{19mm} R{12mm} L@{}}
\toprl
\thd{File} & \thd{Size (bytes)} & \thd{Tensors} & \thd{SHA-256} \\
\midrule
\code{anchor.safetensors} & 153,934,056 & 462 & {\ttfamily\scriptsize\nolinkurl{b8bec071181460e814fe22a7d9d65182ca31cf0aff036248cce496c75c40358d}} \\
\code{spero-f1.safetensors} & 153,934,104 & 462 & {\ttfamily\scriptsize\nolinkurl{3ec623611c2fb82f7e395a9b4fbd952271085e2a2c87ccaecb3a97ea6e8f99e7}} \\
\code{spero-m1.safetensors} & 153,934,104 & 462 & {\ttfamily\scriptsize\nolinkurl{ff84cba5ccb588ec25ee7eb38015b5a9a3517946ebb409d1e8f505fd7b80fe60}} \\
\code{voices.safetensors} & 16,712 & 2 & {\ttfamily\scriptsize\nolinkurl{227959506e6dd39062087bc2050f54f07b6c66c17fe922934ec5c471d56121c2}} \\
\code{manifest.json} & 1,329 & --- & Schema v1, pinned base {\ttfamily\scriptsize\nolinkurl{fd4b254389122332181a7c3db7f27e918eec64e3}} \\
\botrl
\end{tabularx}
\end{table}

\subsection{Installation and minimal Python usage}

The standalone Apache-2.0 inference package (\code{spero\_tts}, Python~3.10+, CUDA GPU recommended; 24\,GB+ VRAM for default \code{quality="best"} with batched \code{D-sel}, or 8--12\,GB VRAM for single-take \code{quality="fast"}) installs directly from GitHub or from the pre-built wheel on Hugging Face:

\begin{codeblock}
\begin{alltt}
pip install git+https://github.com/0daycloud/spero-1.git
# or install the pre-built wheel directly from Hugging Face:
HF="https://huggingface.co/cloud0day3/spero-1/resolve/main"
pip install "\$HF/spero_tts-1.0.0-py3-none-any.whl"
\end{alltt}
\end{codeblock}

The default \code{SperoTTS()} context loads both voices with the exact BF16 Triton two-graph decoder, heterogeneous 6-stream sampling, Slot-5 in-batch normalization, batched CTranslate2 \code{D-sel}, zero-MOS physical prosody reranking, and sealed join DSP chain:

\begin{codeblock}
\begin{alltt}
from spero_tts import SperoTTS

with SperoTTS() as tts:
    # Default quality="best": 6-stream Triton + Slot-5 + D-sel + prosody
    speech = tts.say(
        "Your total is \$142.50, scheduled for Nov. 12th at 3:15 PM.",
        voice="spero-f1",
        path="appointment.wav",
    )

    # Zero-VRAM CUDA-graph-safe voice switch
    male = tts.say(
        "We can move your delivery to Thursday morning.",
        voice="spero-m1",
    )
    male.save("delivery.wav")

    # Low-latency causal streaming (~152 ms TTFA on Blackwell)
    for chunk in tts.stream("Let me pull up your reservation.", voice="spero-f1"):
        play(chunk)  # float32 numpy array @ 24,000 Hz

    # Telephony output (8 kHz G.711 mu-law and PCM16)
    tel = tts.say("Your code is K9P-42.", voice="spero-f1", sample_rate=8000)
    ulaw_bytes = tel.ulaw_bytes()
\end{alltt}
\end{codeblock}

Two environment variables provide deterministic fallback paths for debugging or non-Triton environments: \code{SPERO\_FAST\_TRITON=0} disables the nine custom Triton kernels in favor of standard PyTorch CUDA graphs, and \code{SPERO\_DSEL\_BATCH\_WHISPER=0} disables batched CTranslate2 Whisper execution inside \code{D-sel}.

% Appendix B: Complete training, post-training, prosody, and serving hyperparameters.
\clearpage
\section{Training, post-training, and serving hyperparameters}
\label{app:hyperparams}

\standfirst{Consolidated reference of all verified constants across Voice-Lock, zero-MOS post-training, physical prosody scoring, six-stream sampling, and sealed join DSP.}

Table~\ref{tab:hparams-train} summarizes the exact optimization settings used in Voice-Lock \code{v0}, WiSE-FT anchoring, anchored DPO (\code{spero-f1}), and online Dr.\ GRPO with Twist-1 (\code{spero-m1}). Table~\ref{tab:hparams-serve} consolidates the inference-time constants for DP chunking, 6-stream sampling, the closed-form zero-MOS prosody reranker, and the sealed join DSP chain.

\begin{table}[h!]
\centering
\caption{\textbf{Voice-Lock and zero-MOS post-training hyperparameters.} Every adapter targets all 231 linear projections (196 Talker + 35 Code Predictor) with rank $r = 32$, $\alpha = 32.0$, and zero dropout.}
\label{tab:hparams-train}
\tabfont
\begin{tabularx}{\textwidth}{@{}p{34mm} p{36mm} L@{}}
\toprl
\thd{Stage} & \thd{Compute / Data} & \thd{Exact hyperparameters} \\
\midrule
Voice-Lock \code{v0} (SFT) & $\approx 6$ A100-h; 37.1/34.1\,min real + 8.97/7.03\,h ICL teacher & Rank-32 LoRA ($\alpha{=}32$, dropout 0.0) + two 2,048-d speaker tags; x-vector mode (\code{PROMPT\_LENGTH=10}); EMA checkpoint at step~1,000 \\
WiSE-FT Anchor & 0 GPU-h (weight-space) & $W_{\text{anchor}} = W_0 + 0.50\,\Delta W_{\text{v0}}$ (\code{lora\_B} $\times 0.50$, speaker tags unscaled); zero-VRAM KL reference via \code{model.base\_policy()} \\
Rollout mining & 64 decontaminated prompts $\times G{=}6$ & 384 rollouts/voice $\to$ 46 pairs/voice with margin $R^+ - R^- \ge 0.35$ \\
\us \code{spero-f1} Anchored DPO & Part of 6.65 H100-h; 46 pairs & 5 steps, AdamW \citep{loshchilov2019adamw}, lr $1.5 \times 10^{-5}$, $\beta_{\text{dpo}} = 2.0$, $\lambda_{\text{pos}} = 0.02$, $\beta_{\text{kl}} = 0.05$, $\lambda_{L2} = 0.05$ \\
\us \code{spero-m1} Dr.\ GRPO & Part of 6.65 H100-h; 64 prompts & 60 online steps, $G = 6$, lr $1.0 \times 10^{-5}$, $\varepsilon = 0.20$, $\beta_{\text{kl}} = 0.05$, $\lambda_{L2} = 0.05$, Twist-1 bank (75 winners, $A_{\text{win}} = 0.40 \min(\max(A_{\text{raw}}, 0), 2.0)$) \\
RL Forensic Reward & Zero-MOS (\code{assert\_zero\_mos}) & Catastrophe $-4.0$; hard $-(1.5 + 0.4\sum s_k)$; stray ($<0.60$) $-2.5$; dual WER $-2.0$; ECAPA hinge $-2.5\max(0, \tau_v - c)$ ($\tau_v = 0.81 / 0.75$); timbre $-0.45$; fade $-0.18\max(0, \text{fall} - 2.0/2.5)$; step $\ge 16$\,dB $-0.60$; clean $+0.40$; $R_{\text{prosody}} = \operatorname{clip}((S_{\text{nat}} - 0.75)\cdot 0.70, -0.35, +0.35)$ \\
\botrl
\end{tabularx}
\end{table}

\begin{table}[h!]
\centering
\caption{\textbf{Inference, Zero-MOS Prosody Reranker, and Join DSP constants in \code{spero\_tts}.} Every value traces directly to \code{src/spero/judges/prosody.py} and our sealed gate configurations.}
\label{tab:hparams-serve}
\tabfont
\begin{tabularx}{\textwidth}{@{}p{34mm} L@{}}
\toprl
\thd{Subsystem} & \thd{Exact production constants} \\
\midrule
DP whole-passage chunking & \code{SERVED\_SPOKEN\_BUDGET = 750} spoken chars; orphan penalty $500{,}000$ for $<120$ chars; boundary costs: paragraph 0, sentence 2,000, clause 20,000 \\
Heterogeneous 6-stream & $T = (0.78, 0.84, 0.88, 0.90, 0.93, 0.95)$; $\text{top-}p = (0.94, 0.96, 0.98, 1.00, 0.98, 0.98)$; $\text{rep} = (1.06, 1.05, 1.05, 1.05, 1.05, 1.04)$; $\text{top-}k = 50$; Slot~5 = normalized text; SHA-256 salt \code{(text, voice, slot)} \\
Identity guard & Active on clips $\ge 4.0$\,s; 192-d \code{ECAPA-TDNN}; reject if cosine $< 0.60$ \\
$S_{\text{nat}}$ weights & $0.30\,S_{\text{pause}} + 0.30\,S_{\text{int}} + 0.25\,S_{\text{rhythm}} + 0.15\,S_{\text{dyn}}$ \\
\quad $S_{\text{pause}}$ bands & Mid-phrase stall $>0.22$\,s (penalty cap 0.55); sentence break $[0.14, 0.95]$\,s (median band $[0.22, 0.70]$\,s, $m{=}2.5$); clause break $[0.045, 0.65]$\,s (median band $[0.09, 0.42]$\,s, $m{=}3.0$) \\
\quad $S_{\text{int}}$ bands & $0.65\,S_{\text{expr}} + 0.35\,S_{\text{term}}$; $F_{0,\text{iqr}} \in [1.8, 6.2]$\,st ($m{=}0.45$); $F_{0,\text{rng}} \in [4.8, 17.5]$\,st ($m{=}0.18$); final 280\,ms $\Delta F_0$: yes/no $[+0.8, +7.5]$\,st, wh $[-3.5, +6.0]$\,st, \code{!} $[-2.5, +5.5]$\,st, \code{.} $[-5.0, +1.2]$\,st \\
\quad $S_{\text{rhythm}}$ \& $S_{\text{dyn}}$ & Word \code{nPVI} $[40, 82]$ ($m{=}0.03$); pace $[0.055, 0.088]$\,s/char ($m{=}28$); voiced ratio $[0.50, 0.84]$ ($m{=}4.0$); fade $[-3.5, 2.8]$\,dB ($m{=}0.14$); max step $[0.0, 9.5]$\,dB ($m{=}0.10$) \\
Join DSP chain & \code{ride-3.3}: Theil-Sen slope, 1.5\,dB residual, $[+6, -9]$\,dB clamp, $\le 2$\,dB/s slew; \code{tail-2.1}: $\le 0.50$\,s follow + 100\,ms fade; punctuation pauses $0.18$--$0.78$\,s $\pm 22$\,ms; warm floor $\le -58$\,dBFS; \code{limit-2}: $-20$\,LUFS, $-1.00$\,dBTP ceiling, 5\,ms lookahead, 50\,ms release, 6\,dB max reduction \\
Causal streaming & \code{level2} schedule: 2 frames initial, then $+1, +2, +3$ frames; \code{StatefulCausalDecoder} (72-frame sliding attention window, 17.4--18.0\,ms/chunk) \\
\botrl
\end{tabularx}
\end{table}

% Appendix C: Complete 27-check D-sel / D-gate defect inventory (Decision #94 compliant).
\clearpage
\section{Complete 27-check \code{D-sel} defect inventory}
\label{app:checks}

\standfirst{Spero-1 runs 27 deterministic defect checks (22 hard-capable and 5 soft-only) on native-rate waveforms before post-processing, pairing Whisper \code{large-v3} with lexicon-free \code{wav2vec2} CTC forced alignment and a second \code{D-gate} copy fed Parakeet TDT \code{0.6B-v2}.}

Table~\ref{tab:checks} catalogs all 27 checks defined in \code{src/spero/judges/defects.py} in exact report order. Every check returns a continuous measurement, a severity level (\code{ok}, \code{soft}, or \code{hard}), and a normalized excess severity (0 at the soft boundary, 1 at the hard boundary). A clip is flagged \emph{hard} whenever any of the 22 hard-capable checks crosses its hard boundary; it is \emph{clean} only when all 27 checks report \code{ok}.

\paragraph{Threshold provenance note.}
To honor third-party commercial terms (consistent with Section~\ref{sec:ruler}), Table~\ref{tab:checks} reports only physical definitions, structural parameters, and numeric bounds derived strictly from human LibriTTS-R US English speech ($n = 2{,}000$ clips): speaking-rate bounds of \textbf{0.048--0.126\,s/letter} (soft) and \textbf{0.03--0.18\,s/letter} (hard), plus the \code{D-gate} Parakeet human-calibrated soft WER/CER bounds of \textbf{0.118 / 0.054}. In \code{D-gate}, \code{low\_confidence} (Whisper word probability) is switched off so Whisper-scale probabilities do not leak into the Parakeet verification pass.

\begin{table}[h!]
\centering
\caption{\textbf{All 27 checks in \code{D-sel} (\code{src/spero/judges/defects.py}): 22 hard-capable and 5 soft-only.} Checks run on native 24\,kHz output before loudness normalization so clipping plateaus and digital-zero dropouts remain intact.}
\label{tab:checks}
\tabfont
\begin{tabularx}{\textwidth}{@{}R{5mm}@{\hspace{5pt}} p{39mm}@{\hspace{5pt}} p{15mm}@{\hspace{5pt}} p{16mm}@{\hspace{5pt}} L@{}}
\toprl
\thd{\#} & \thd{Check name} & \thd{Family} & \thd{Class} & \thd{Physical / ASR quantity measured} \\
\midrule
1 & \code{no\_speech} & ASR / Sig & Hard-cap. & Peak amplitude below $-80$\,dBFS ($10^{-4}$) or empty transcript \\
2 & \code{cer} & ASR & Hard-cap. & Character error rate vs.\ best spoken reading (\code{D-gate} soft 0.054) \\
3 & \code{wer} & ASR & Hard-cap. & Word error rate vs.\ best spoken reading (\code{D-gate} soft 0.118) \\
4 & \code{skipped\_words} & ASR & Hard-cap. & Omitted content words (excluding 99 English function words) \\
5 & \code{skip\_run} & ASR & Hard-cap. & Longest contiguous span of omitted words \\
6 & \code{inserted\_words} & ASR & Hard-cap. & Hallucinated words absent from prompt reading \\
7 & \code{repeated\_words} & ASR & Hard-cap. & Stuttered or duplicated words / short phrases \\
8 & \code{verbatim\_skipped\_words} & CTC & Hard-cap. & Content words missed by lexicon-free \code{wav2vec2} CTC pass \\
9 & \code{verbatim\_repeated\_words} & CTC & Hard-cap. & Repeated spans caught by CTC (immune to Whisper LM smoothing) \\
10 & \code{aligned\_missing\_words} & CTC align & Hard-cap. & Prompt content words with forced-alignment mean log-posterior $\le -4.0$ \\
11 & \code{unexplained\_speech} & CTC align & Hard-cap. & Extra CTC-decoded letters unaccounted for by prompt text \\
12 & \code{first\_word} & ASR & Soft-only & Opening word mismatch at clip start \\
13 & \code{pause} & Timing & Hard-cap. & Longest internal pause (VAD $\cup$ word gap; $-0.3$\,s punct.\ allowance) \\
14 & \code{pause\_count} & Timing & Hard-cap. & Count of internal pauses exceeding \code{pause\_min\_s} ($1.0$\,s) \\
15 & \code{rate\_slow} & Timing & Hard-cap. & Slow speaking rate (human LibriTTS-R: soft $>0.126$, hard $>0.18$\,s/letter) \\
16 & \code{rate\_fast} & Timing & Hard-cap. & Fast speaking rate (human LibriTTS-R: soft $<0.048$, hard $<0.03$\,s/letter) \\
17 & \code{runaway\_words} & Timing & Hard-cap. & Extra decoded words spoken after the final prompt word \\
18 & \code{runaway\_speech} & Timing & Hard-cap. & Trailing voiced energy continuing after final aligned word \\
19 & \code{leading\_silence} & Timing & Hard-cap. & Excessive dead silence before speech onset \\
20 & \code{trailing\_silence} & Timing & Hard-cap. & Excessive dead silence after speech offset \\
21 & \code{clipping} & Signal & Hard-cap. & Hard-clipped sample plateaus at full-scale amplitude \\
22 & \code{dropouts} & Signal & Hard-cap. & Digital-zero runs inside speech (excusing $\ge 30$\,ms boundary gates) \\
23 & \code{level\_jump} & Signal & Hard-cap. & Abrupt intra-clip RMS discontinuity (hard steps $\ge 16$\,dB) \\
24 & \code{whistle} & Signal & Soft-only & Narrowband 7--12\,kHz tonal peakiness (adapted from Antalia-2 Mini) \\
25 & \code{low\_confidence} & ASR & Soft-only & Low Whisper word probability ($p < 0.4$; disabled in \code{D-gate}) \\
26 & \code{opening\_window} & Window & Soft-only & Exponential error load $\exp(-\text{load})$ in the first 3.0\,s window \\
27 & \code{worst\_window} & Window & Soft-only & Minimum $\exp(-\text{load})$ over sliding 3.0\,s windows (0.25\,s hop) \\
\botrl
\end{tabularx}
\end{table}

\end{document}